\documentclass[final,3p,times]{elsarticle}

\usepackage{amssymb}
\usepackage{amsmath} 
\usepackage{xcolor}
\usepackage{caption}
\usepackage{subcaption}
\usepackage{multirow}
\usepackage{siunitx}
\usepackage{booktabs}
\usepackage{makecell}
\usepackage{graphicx,import}
\usepackage{lipsum} 
\usepackage{lineno} 
\usepackage{float} 
\usepackage{siunitx} 
\usepackage[capitalize]{cleveref} 
\usepackage{subcaption} 

\usepackage{dsfont}
\usepackage{threeparttable}
\biboptions{sort&compress}

\usepackage{amsmath,amssymb}
\usepackage{algorithm}
\usepackage{algpseudocode}
\usepackage{graphicx}
\usepackage{amsmath}
\usepackage{chngcntr}
\usepackage{tabularx}
\newcolumntype{Y}{>{\centering\arraybackslash}X}

\setcitestyle{numbers}
\journal{Elsevier}

\begin{document}
\begin{frontmatter}


\title{Predictive-reactive digital twin for thermal-aware scheduling in multi-part wire arc additive manufacturing}

\author[label1]{Xiaohan Li\corref{cor1}}
\author[label1]{Thomas Denoréaz}
\author[label1]{Markus Bambach}
\author[label1]{Mohamadreza Afrasiabi}

\affiliation[label1]{organization={Advanced Manufacturing Lab, ETH Zürich},
            addressline={Leonhardstrasse 21}, 
            city={8092 Zurich},
            country={Switzerland}}


\cortext[cor1]{Corresponding author}
\fntext[label2]{E-mail address: xiaohli@ethz.ch }

\begin{abstract}
Heat accumulation limits productivity in wire arc additive manufacturing (WAAM): interpass cooling required for deposition quality leaves the machine idle for substantial periods. Interleaving deposition across parts can convert these intervals into productive operation, but requires multi-part thermal simulation to determine effective part groupings and adaptive plan execution with real-time thermal feedback. This study presents a predictive-reactive digital twin that addresses both. Offline, a multi-part finite element thermal model incorporating lumped build-platform coupling and accelerated by balanced truncation predicts job durations while accounting for robot travel and nozzle cleaning. These durations inform a set-partitioning optimization for part batching that minimizes order completion time. Online, a queue-based scheduler reacts to in-situ thermal measurements by selecting the next eligible track across parts while preserving each part's toolpath order. Evaluation on a high-mix order of 12 parts across three geometries demonstrates productivity gains. The optimal plan is predicted as 881 min, close to the experimental 897 min and 55\% shorter than predicted individual fabrication. Although batching accounts for most of the improvement, offline optimization delivers further savings of 8\% and 14\% over the type-wise duration and full-capacity average, respectively. Model reduction cuts overall simulation time by 65\%, with job-duration prediction errors within 10\%. In one job execution, closed-loop scheduling adjusts track decisions while maintaining broad agreement with the simulated plan. The framework combines efficient simulations and multi-sensor monitoring for thermal-aware WAAM production planning, offering a transferable architecture to coordinate physics-based planning and real-time control in additive manufacturing processes with evolving process constraints.

\end{abstract}

\begin{keyword}
Digital twin \sep thermal management \sep reduced order modeling  \sep production planning \sep wire arc additive manufacturing
\end{keyword}

\end{frontmatter}


\section{Introduction}
Wire-arc additive manufacturing (WAAM) is a wire-fed directed energy deposition (DED) process that uses an electric arc to build metal components layer by layer, typically with robotic manipulation. Its high deposition rate and manufacturing flexibility make it particularly attractive for industrial production of large-scale metal components \cite{tomar2022review, molla2026ded, pant2023applications,baier2020towards}. However, maintaining deposition quality at high production rates requires effective thermal management. During WAAM, each deposited track introduces substantial heat into the workpiece, while increasing build height lengthens the conduction path to the substrate, promoting heat accumulation. Excessive temperatures can destabilize the molten pool and compromise bead geometry and dimensional accuracy \cite{dong2021effects, brenner2026structural, wu2018effects}. Cooling intervals are therefore required between successive passes to maintain the prescribed interpass temperature limit and ensure deposition quality.

Existing studies commonly address this thermal constraint by interrupting deposition until the workpiece cools below a prescribed temperature threshold. Zhang et al. \cite{zhang2021effect} cooled WAAM-fabricated Inconel 625 walls to $100\,^\circ\mathrm{C}$ between tracks, reporting more homogeneous microstructures and reduced mechanical anisotropy, but did not examine different cooling thresholds. Zhai et al. \cite{zhai2022effect} reported no obvious microstructural changes between interpass temperatures of 150 and $350\,^\circ\mathrm{C}$ in WAAM-fabricated low-alloy high-strength steel. Their study evaluated prescribed interpass temperatures without integrating cooling waits into deposition-sequence optimization. Extending thermal management to path planning, Sideris et al. \cite{sideris2025scalable} optimized deposition sequences to improve temperature uniformity and prevent wall collapse. Their framework accommodates travel time and optional cooling breaks, but does not systematically convert cooling waits into productive operations. Cooling pauses are also widely applied between layers \cite{montevecchi2018idle,dong2021effects,sun2024effect}. However, such interlayer cooling alone cannot prevent localized heat accumulation during successive deposition of adjacent tracks within a layer. This limitation highlights the need to coordinate deposition sequences and cooling intervals to control local overheating while reducing idle time.

WAAM orders often comprise parts with diverse geometries and thermal characteristics, produced on a shared system with limited batch capacity. Interleaving deposition across parts can convert otherwise idle cooling intervals into productive time, but realizing this benefit requires coordinated part grouping, track scheduling, and robotic execution. Digital twins (DTs) provide a promising foundation by linking predictive process models with physical production, although challenges in modeling, visualization, computational scalability, and system integration still hinder their practical adoption \cite{fu2025simulation,li2024wire,mahdi2025digital}. For thermal-aware WAAM production planning, the central challenge is to integrate thermal physics and inter-part interactions into computationally efficient scheduling while using monitoring and execution feedback to adapt plans to actual process conditions.

Advanced decision-making methods have been widely investigated for manufacturing production planning and control. A hybrid deep learning framework integrating machine health prediction with rolling-horizon optimization was proposed for data-driven planning in a multi-CNC-machine system \cite{shoorkand2024hybrid}. Schäfer et al. \cite{schaefer2025assisted} formulated robotic assembly line balancing as a mixed-integer linear programming problem, jointly optimizing task assignment, robot allocation, and workstation configuration subject to precedence and industrial planning constraints. Li et al. \cite{li2017production} developed an adapted best-fit heuristic optimization model to group parts into jobs and allocate them to heterogeneous selective laser melting machines, minimizing the average production cost per unit volume of material, including material, machine operation, and setup costs. In polymer extrusion AM, Sun et al. \cite{sun2025out} developed an out-of-order-enabled deep reinforcement learning approach to dynamically form batches and assign them to eligible machines, aiming to minimize total order tardiness. Ouelhadj et al. \cite{ouelhadj2009survey} reviewed predictive–reactive scheduling approaches that generate an initial production schedule and subsequently repair or regenerate it in response to real-time disruptions, such as machine failures and urgent job arrivals, highlighting the need to balance production efficiency with schedule stability. Vieira et al. \cite{vieira2003rescheduling} established a predictive–reactive framework for manufacturing rescheduling as the generation and subsequent revision of production schedules through periodic, event-driven, or hybrid policies to accommodate disruptions while limiting their impact on production performance. These studies demonstrate how optimization, data-driven methods, and predictive–reactive scheduling can improve manufacturing resource coordination. However, existing production planning studies have largely focused on build-space utilization and multi-machine scheduling, often treating job costs or processing times as predefined or additive inputs rather than outcomes of process physics. This limitation is particularly consequential for multi-part WAAM, where job duration is determined by coupled thermal dynamics rather than a simple sum of individual fabrication times. Effective production planning therefore requires predicting how these thermal interactions affect the duration of different part groupings to identify combinations that optimize equipment utilization and production throughput.

A major barrier to incorporating thermal constraints into production planning is the computational cost of evaluating thermal evolution. Numerical methods such as the finite element method (FEM) can become prohibitively expensive for part-scale simulations, particularly when planning requires repeated evaluation of different part combinations and deposition schedules. To speed up thermal simulations, numerous physics-informed machine learning approaches have been developed for predicting temperature fields and thermally dependent process characteristics in AM \cite{guo2022machine}. Peng et al. \cite{peng2025multi} developed an extended physics-informed neural network framework that combines domain decomposition with heat transfer equations to predict multi-layer DED temperature histories, including interpass cooling and scanning interruptions, with rapid evaluation after training. Wang et al. \cite{wang2023prediction} proposed a physics-driven temporal convolutional network that incorporates analytically derived melt-pool peak temperatures and flow features to efficiently predict melt-pool width and layer height. However, rapid inference alone does not ensure suitability for production planning. Data-driven surrogates depend on representative training datasets and may still require substantial training when the geometry, boundary conditions, or deposition scenario changes. Multi-part WAAM adds further complexity, as each part’s thermal history is shaped not only by its own deposition sequence but also by heat transferred from other parts through the shared build platform. A practical thermal surrogate therefore needs to support different geometries and part combinations while capturing these interactions with sufficient accuracy to predict cooling intervals and job completion times. Model order reduction (MOR) offers an alternative route to computational acceleration by constructing lower-dimensional representations of the governing thermal model. In \cite{li2022time, li2023fast}, efficient thermal surrogates for laser powder bed fusion were developed using local projection bases to reduce model dimension and randomized data sketching to accelerate nonlinear evaluations. However, their validation was limited to single tracks, leaving their applicability to part-scale thermal simulation unverified. Sideris et al. \cite{sideris2025scalable} applied balanced truncation (BT) to accelerate thermal simulation for scalable WAAM toolpath planning, but their framework was limited to single-part fabrication and did not capture the thermal coupling through the shared build platform that influences cooling behavior and scheduling in multi-part production. Although MOR enables rapid prediction without a training dataset, accurate predictions still require calibration of geometry-specific parameters and multi-part thermal interactions. The associated experimental effort remains a limitation. Nevertheless, MOR still offers a promising approach by reducing reliance on large training datasets while preserving the physical interpretability of predictions.

These gaps raise three research questions (RQs) that have not been addressed together for WAAM. (RQ1) Prediction: Can a physics-based, training-free model predict the cooling-induced waiting times required during part fabrication? (RQ2) Planning: Can these predictions support job formation by determining how many and which parts to fabricate together so that one part’s cooling intervals are used as effectively as possible for deposition on others? (RQ3) Execution: Can real-time thermal feedback enable adaptive execution of the production plan in response to deviations between predicted and measured thermal conditions? To address these research questions, this paper presents a predictive–reactive DT framework for multi-part WAAM production planning. Offline, the scheduler groups parts into jobs to minimize predicted order completion time; online, it adapts the timing of individual track depositions to measured thermal conditions. This integration of predictive planning and reactive execution underpins three main contributions: (i) a thermally informed order-batching formulation that evaluates candidate jobs by simulating deposition, thermally required waiting, robot travel, and nozzle cleaning on a common timeline to identify part groupings that minimize predicted order completion time; (ii) a linearized multi-part thermal model reduced by balanced truncation, retaining top- and bottom-surface temperature outputs and capturing inter-part thermal coupling through the bottom surfaces via a shared lumped build-platform model; and (iii) a queue-based online scheduler that translates offline batching decisions into adaptive robotic execution, using in-situ thermal measurements to select successive tracks while preserving per-part toolpath order and enforcing thermal eligibility. The framework enables scalable, thermal-aware WAAM scheduling and offers a predictive–reactive architecture for integrating physics-based planning with real-time execution across a broader range of additive manufacturing techniques.

\section{Methods}

\subsection{Offline predictive scheduler}
\begin{figure}[htbp]
    \centering
        \includegraphics[width=\textwidth]{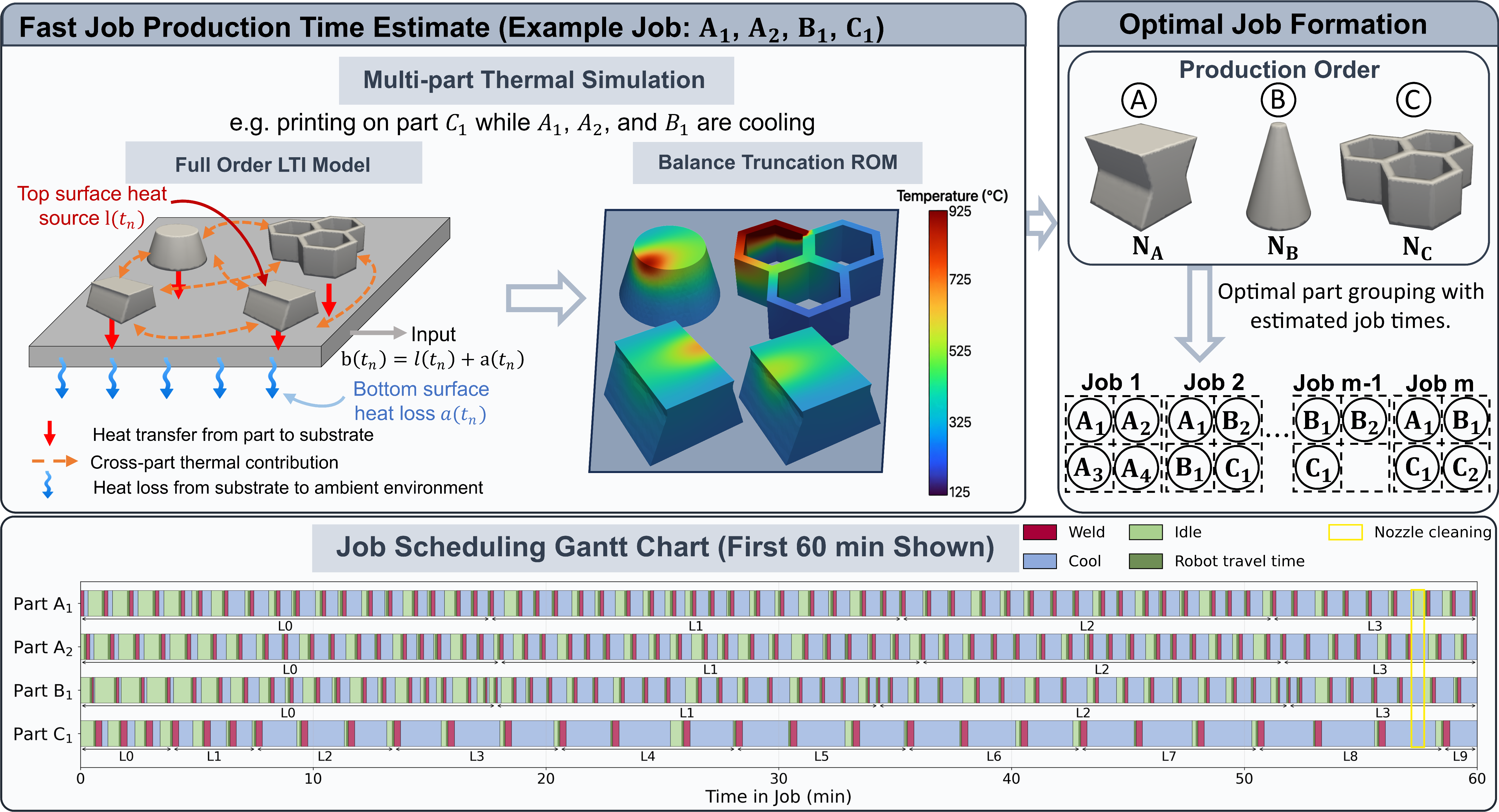}
    \caption{Offline predictive scheduler with fast multi-part thermal simulation.}
    \label{fig:job_production_time_sim}
\end{figure}
The offline predictive scheduler is formulated as a thermally informed order batching optimization problem to minimize the overall production time. A linearized full-order FEM thermal model tailored to the WAAM process is first established to simulate track-wise deposition under prescribed temperature constraints. Its reduced-order counterpart is subsequently constructed to preserve production time prediction accuracy while accelerating job-level thermal simulation. The complete workflow for the offline predictive scheduler is illustrated in Figure \ref{fig:job_production_time_sim}.

\subsubsection{Thermal-aware order batching optimization}\label{Thermally-informed order batching optimization}
Consider a production order represented by the part set $P$, comprising $N_A$, $N_B$, and $N_C$ instances of part types $A$, $B$, and $C$, respectively. The offline scheduler determines how these part instances should be grouped into manufacturing jobs to minimize the order completion time, defined as the sum of all job durations for sequential execution on a single cell. Substrate plate changeover time is excluded from the production time reported in this paper, yielding a conservative estimate of the benefits of batching. Individual fabrication requires one changeover per part, whereas batching reduces this requirement to one per job. The resulting reduction in changeover time would provide additional savings in the total time required to complete the order. Different part groupings create different opportunities to overlap deposition on one part with cooling of others. A grouping with complementary deposition and cooling durations can keep the machine occupied, whereas a less favorable grouping can leave all parts cooling simultaneously, forcing the machine to wait. Job composition therefore determines how effectively cooling intervals are utilized and, consequently, the production time of each job and the entire order. 

Identifying the optimal grouping requires both a formulation of the order batching optimization problem and an accurate estimate of each candidate job’s production time. Let $J$ denote the set of candidate jobs, each comprising at most $\lambda$ part instances, where $\lambda$ denotes the job capacity. For the experimental setup used in this study, $\lambda=4$ is selected to accommodate the limited substrate area while ensuring that each part has a sufficiently large, non-overlapping region of interest (ROI) for top-surface temperature monitoring in the thermal image. For each candidate job, a thermal simulation predicts its execution under prescribed scheduling and machine-operation rules to estimate its production time $\ell_j$. The batching optimization then selects the combination of jobs with the smallest total production time, subject to every required part instance belonging to exactly one selected job. Defining the binary variable $x_j$ to equal one if job $j$ is selected and zero otherwise, this set-partitioning problem is formulated as
\begin{equation}\label{eq:cp-sat_objective}
\min_x \sum_{j\in J} \ell_j x_j,
\end{equation}
subject to
\begin{equation}\label{eq:constraints1}
\sum_{\substack{j\in J,\; p\in j}} x_j = 1,
\; \forall p\in P,
\end{equation}
\begin{equation}\label{eq:constraints2}
x_j\in\{0,1\},
\; \forall j\in J.
\end{equation}
Equation~\eqref{eq:constraints1} ensures that the selected jobs collectively fulfill the production order without omitting or duplicating any part instance. The optimization therefore determines the composition of the manufacturing jobs, while the job simulation determines the cost of executing each candidate job.

\begin{figure}[htbp]
    \centering

        \includegraphics[width=0.7\textwidth]{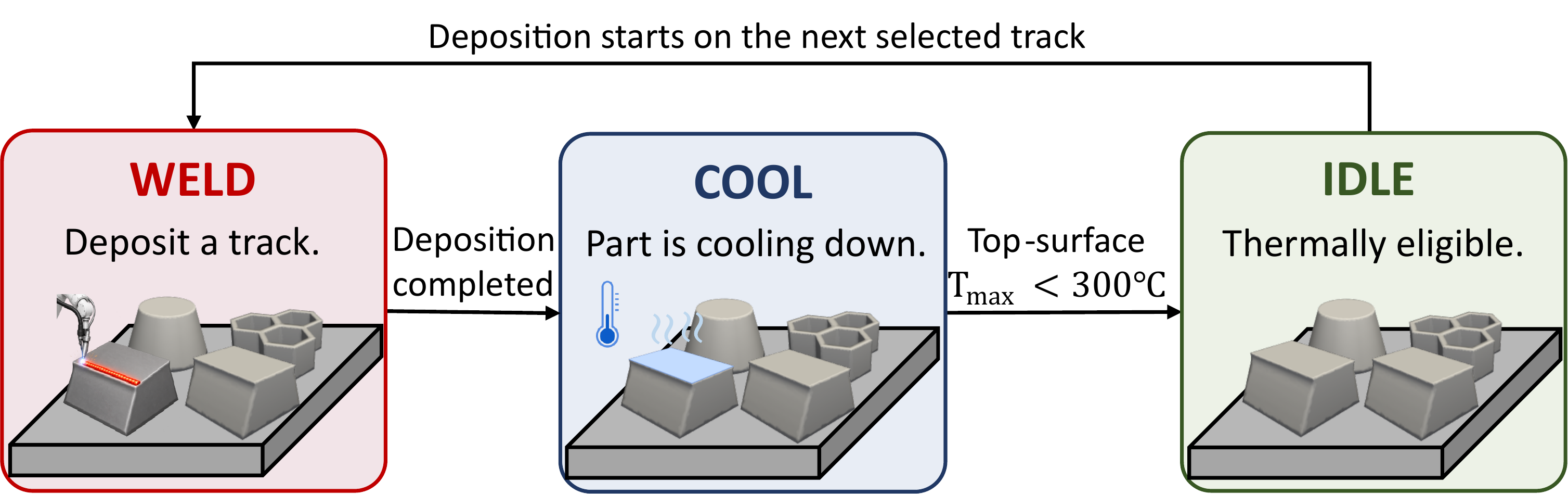}

    \caption{State transitions of a part among weld, cool, and idle.}
    \label{fig:partstate}
\end{figure}

In one job, the simulation couples the thermal evolution of its constituent parts with track selection and machine operations. Deposition proceeds one track at a time, preserving the prescribed toolpath order within each part. A part is eligible for its next deposition only when its maximum top-surface temperature falls below 300 $^\circ$C. This threshold is consistent with previous WAAM studies \cite{brenner2026structural,rosado2026path}, which employed the same temperature limit to mitigate excessive heat accumulation, maintain stable bead geometry, and reduce the risk of distortion and collapse, particularly in overhanging regions. As illustrated in Figure~\ref{fig:partstate}, each part transitions among welding, cooling, and idle states. After a track is deposited, the part cools and enters the idle state once the temperature criterion is satisfied. Meanwhile, the robot returns to the standby position, where the scheduler applies a first-in, first-out (FIFO) rule to select the part that has been idle the longest for the next deposition. If no part is eligible, the robot remains at standby while the parts continue to cool. Once a part is selected, the robot travels to the starting position of its next track and resumes deposition. This cycle continues until all tracks of all parts in the job have been completed.

\begin{algorithm}[htbp]
\caption{Offline thermal-aware order batching}
\label{alg:offline-planning}
\begin{algorithmic}[1]
\Require Parts $P$; feasible candidate jobs $J$
\Ensure Selected jobs $J^{*}$ and total production time $L^{*}$

\State Construct and calibrate the coupled multi-part
       full-order thermal model
       (Section~\ref{Multi-part WAAM thermal modeling})
\State Derive the reduced-order model by balanced truncation
       (Section~\ref{Efficient FOM and ROM with balanced truncation})

\ForAll{$j \in J$}
    \State Initialize part temperatures, deposition progress,
           and idle times
    \State Initialize elapsed time $t \gets 0$
           and track counter $n \gets 0$

    \While{any part in $j$ has an unfinished track}
        \State $\mathcal{E} \gets
            \{p \in j :
              p \text{ has an unfinished track and }
              T_{\max,p} < 300\,^{\circ}\mathrm{C}\}$

        \While{$\mathcal{E} = \emptyset$}
            \State Simulate standby cooling
            \State Recompute $\mathcal{E}$
        \EndWhile

        \State Select the longest-idle part $p \in \mathcal{E}$
        \State Simulate welding the next unfinished track of $p$
\State Simulate the robot's return to standby
        \State $n \gets n + 1$

        \If{$n = 200$}
            \State Simulate nozzle cleaning for $33\,\mathrm{s}$
            \State $n \gets 0$
        \EndIf
    \EndWhile

    \State Store job duration $\ell_j \gets t$
\EndFor

\State Solve the set-partitioning problem
       \eqref{eq:cp-sat_objective}--\eqref{eq:constraints2}
       using CP-SAT with job durations $\{\ell_j\}_{j \in J}$
\State $J^{*} \gets \{j \in J : x_j = 1\}$
\State $L^{*} \gets \sum_{j \in J^{*}} \ell_j$
\State \Return $J^{*}, L^{*}$
\end{algorithmic}
\end{algorithm}

The job production time $\ell_j$ is obtained by coupling the job execution workflow with part-scale thermal simulations. The workflow determines the sequence and duration of deposition, cooling waits, robot travel, and nozzle cleaning, while thermal simulations capture each part’s temperature evolution in response to both its deposition history and thermal interactions with other parts. These temperatures, in turn, determine when each part becomes eligible for further deposition. This coupling allows the simulation to reproduce the complete job execution and estimate its total elapsed time. Robot travel is explicitly modeled because thermal eligibility alone does not permit deposition to begin: the robot must first reach the selected track. The time assigned to each track for robot travel also includes the shielding gas pre-flow time before arc ignition. This combined time can be estimated from the standby-to-part distance, the robot’s non-welding travel speed, and the pre-flow duration, or measured during printing. In this paper, it is measured during the calibration print already required for each part and used directly in the simulations. All parts continue to cool during this movement, and their temperatures are updated accordingly. Similarly, nozzle cleaning is modeled as a periodic interruption every 200 deposited tracks, lasting 33 s based on measurements from the WAAM system used in this study, during which all parts continue to cool. Thermal evolution and machine operations therefore advance on a common timeline, capturing both the time occupied by these operations and their effects on subsequent thermal eligibility. The resulting candidate job times $\ell_j$ are supplied as cost coefficients to the Constraint Programming–Satisfiability (CP-SAT) solver \cite{perron2023cp} to solve the batching problem. Algorithm~\ref{alg:offline-planning} summarizes the offline scheduling workflow; its online implementation differs only in using in-situ thermal measurements instead of simulated temperatures. The practical feasibility of this approach, however, depends on evaluating candidate jobs at an affordable computational cost while maintaining sufficient accuracy to predict cooling intervals and production times. A fast part-scale thermal model for multi-part WAAM is therefore developed with balanced truncation applied for acceleration. The thermal model and the reduction procedure are respectively presented in Sections~\ref{Multi-part WAAM thermal modeling} and~\ref{Efficient FOM and ROM with balanced truncation}.

\subsubsection{Multi-part WAAM thermal modeling}
\label{Multi-part WAAM thermal modeling}
For each part, transient heat transfer during WAAM is described by an energy balance accounting for heat input from the welding arc, conduction within the deposited material, and heat dissipation through the boundaries. The temperature field is obtained by solving
\begin{equation}\label{govheat}
\rho c \frac{\partial u(x,t)}{\partial t} - \nabla \cdot \kappa \nabla u(x,t) = q(x,t), \quad (x,t) \quad \text{in} \; \Omega \times [0, t_N],
\end{equation}
where $u(x,t)$ denotes the temperature at time $t$ and position $x=[x_1,x_2,x_3]^T$ in Cartesian coordinates. The three-dimensional domain $\Omega$ comprises the deposited material up to the current layer. The welding heat input $q(x,t)$ is represented by a Goldak double-ellipsoid volumetric heat source moving along the deposition path, expressed as
\begin{equation}\label{govheat1}
q(x,t) =
\begin{cases}
\displaystyle\frac{6\sqrt{3}f\eta UI}{\pi^{3/2}a_f b c_h}\exp{[-3(\frac{\bar{x}_1^2}{a_f^2}+\frac{\bar{x}_2^2}{b^2}+\frac{\bar{x}_3^2}{c_h^2})]}, & \text{for front ellipsoid } \bar{x}_1\geq 0, \\
\displaystyle\frac{6\sqrt{3}(1-f)\eta UI}{\pi^{3/2}a_r b c_h}\exp{[-3(\frac{\bar{x}_1^2}{a_r^2}+\frac{\bar{x}_2^2}{b^2}+\frac{\bar{x}_3^2}{c_h^2})]}, & \text{for rear ellipsoid } \bar{x}_1< 0, 
\end{cases}
\end{equation}
where $\eta$ is the process efficiency, $U$ is the arc voltage, and $I$ is the arc current. $a_f$ and $a_r$ define the front and rear semi-axes along the deposition direction, while $b$ and $c_h$ define the transverse and vertical semi-axes, respectively. The fraction of power assigned to the front ellipsoid is denoted by $f$ \cite{gupta2025numerical}. The source is expressed in a right-handed local coordinate system centered at $x_c(t)=[x_{c_1}, x_{c_2}, x_{c_3}]^T$ and aligned with the instantaneous deposition direction, such that
\begin{equation}
 \bar{x}_1=(x_1-x_{c_1})s_x + (x_2-x_{c_2})s_y,\quad \bar{x}_2=(x_1-x_{c_1})(-s_y) + (x_2-x_{c_2})s_x,\quad \bar{x}_3=x_3-x_{c_3}, 
\end{equation}
where $(s_x,s_y)$ is the unit vector tangent to the deposition path. Heat dissipation is represented by convection and radiation from the top and side surfaces, $\Gamma_t$ and $\Gamma_s$, and conduction to the build platform through the bottom surface $\Gamma_b$. Namely,
\begin{equation}
\kappa \nabla u(x,t)  \cdot \hat n = 
\begin{cases}
\displaystyle -h(u-u_a) -\sigma_{s} \varepsilon (u^4-u_a^4),\quad x \; \text{on}\; \Gamma_t \cup \Gamma_s,   \\
 \displaystyle -\frac{1}{R_w}(u-u_b),\quad x \; \text{on}\; \Gamma_b.
\end{cases}\label{eq:heat_loss}
\end{equation}
where $\hat n$ is the outward unit normal, $h$ is the convective heat transfer coefficient, $\sigma_s$ is the Stefan–Boltzmann constant, $\varepsilon$ is the surface emissivity, and $u_a$ is the ambient temperature. The parameter $R_w$ represents the effective thermal resistance between the part and the build platform whose effective temperature is denoted by $u_b$. The build platform provides a major pathway for heat dissipation owing to its substantially larger thermal mass. Its capacity to extract heat nevertheless decreases as heat accumulates during deposition. Treating the platform as a heat sink at a fixed temperature therefore neglects a mechanism that becomes increasingly relevant during long builds: progressive platform heating reduces the temperature difference driving heat transfer from the parts and can extend the cooling intervals required before subsequent deposition. In multi-part jobs, this effect also introduces thermal interactions between parts, as heat deposited in one part can influence the cooling of the others through the shared platform.

To capture progressive platform heating without the computational cost of resolving heat transfer throughout the platform, a lumped thermal-capacitance model is adopted. For part $i$, the effective platform temperature $u_b^i$ therefore evolves according to
\begin{equation}\label{eq: buildingplatform_q}
    C_{\text{eff}}\frac{d u_b^i}{dt}=\dot Q^i_{\text{in}}-\dot Q^i_{\text{out}},
\end{equation}
where $C_{\mathrm{eff}}$ is a prescribed effective thermal capacitance that characterizes the temperature response of the local substrate region beneath each printed part. It represents the local thermal inertia within the lumped model, rather than the heat capacity of the entire build platform. The effective platform temperature beneath part $i$ evolves through the balance between heat received from the parts and heat dissipated to the ambient environment. To account for thermal interactions through the shared platform, the effective heat input combines the direct contribution from part $i$ with weighted contributions from the other parts in the job, expressed as
\begin{equation}\label{eq:multipart_heat_interaction}
    \dot Q^i_{\text{in}}=\int_{\Gamma_b} \frac{u^i(x,t)-u_b^i}{R_w}\,ds +\sum_{j\neq i}w_j \int_{\Gamma_b} \frac{u^j(x,t)-u_b^j}{R_w}\,ds.
\end{equation}
The first term accounts fully for heat transferred from part $i$ to the platform, while the second represents the influence of the remaining parts on the local platform temperature. The contribution factor $w_j$ for part $j$ is defined as a normalized sigmoid function of its track index. For a part comprising $\iota_m$ tracks, the contribution weight at track $\iota$ is $w_j(\iota)=(S(\iota)-S(0))/(S(\iota_m)-S(0))$ with $S(z)=1/(1+\exp{(\iota_0-z))}$ where $\iota_0$ denotes the midpoint of the sigmoid transition, around which the part’s thermal contribution increases most rapidly. This normalization ensures $w_j(0)=0$ and $w_j(\iota_m)=1$ by scaling each part’s contribution with deposition progress; it does not partition its heat flow among the receiving platform nodes. The coupling in Equation~\ref{eq:multipart_heat_interaction} is therefore formulated as an effective, non-conservative representation of inter-part thermal interactions. Specifically, the weighted heat-flow contribution from part $j$ is included independently in the local platform balance of every other part in the job, so the same contribution is counted in multiple balances. The weights thus describe effective thermal influence for local temperature prediction, while the coupled formulation does not enforce global energy conservation for the shared build platform. At the start of a job, each part behaves thermally almost as if printed alone. As more of a part is deposited, increasing heat transfer from that part to the build platform has a greater effect on the local platform temperature beneath other parts. The sigmoid captures this gradual contribution, with its midpoint calibrated to account for differences in part geometry, platform contact area, and track length that are difficult to describe using a universal analytical expression. For simplicity, the weighting neglects the dependence of thermal interactions on inter-part distance. Within the compact build area considered in this study, variations in part spacing are assumed to primarily affect the timing of individual tracks, with a limited impact on overall job duration. These effects are therefore neglected in the offline scheduling model, while the online scheduler accommodates the resulting local thermal variations by adapting track-selection decisions to in-situ temperature measurements. The heat loss to the ambient environment $\dot Q_{\text{out}}$ is modeled as
\begin{equation}
    \dot Q_{\text{out}}=H_{\text{env}}(u_b^i-u_a),\label{eq:Q_out}
\end{equation}
where $H_{\mathrm{env}}$ is the effective environmental thermal conductance \cite{bergman2011fundamentals}. Both $R_w$ and $H_{\mathrm{env}}$ are assumed constant within each layer and calibrated against single-part fabrication experiments. The full order model (FOM) layer evolution, calibration procedure and corresponding results are presented in \ref{FOM calibration}. For multi-part jobs, a common effective $H_{\mathrm{env}}$ is assigned to all parts and calculated as the arithmetic mean of the values calibrated from the single-part experiments. This choice assumes comparable heat-loss conditions for the effective platform regions beneath the parts, providing a consistent representation of platform heat dissipation in the multi-part model. This coupling allows heat deposited in one part to influence the cooling of the others through the shared platform. Accounting for this effect enables the model to estimate how different part combinations influence cooling demand and, consequently, job production time.

\subsubsection{Efficient FOM and ROM with balanced truncation}\label{Efficient FOM and ROM with balanced truncation}
Evaluating candidate jobs requires repeated thermal simulations over complete builds, making computational efficiency essential alongside accurate cooling predictions. To balance these requirements, the FOM of multi-part WAAM is formulated using the FEM with an adaptive tetrahedral mesh. For each part, the computational domain extends to the current deposition layer. A fine mesh is applied throughout the entire top layer to resolve the steep temperature gradients as the heat source moves along the deposition path, while a coarser mesh represents the previously deposited material below. This discretization limits the number of degrees of freedom (DoF) while retaining the spatial resolution needed to capture deposition-induced heating and heat accumulation throughout the part. For a given computational domain, let $u^n\in\mathds{R}^{n_d}$ denote the nodal temperature vector at time $t_n$, where $n_d$ is the number of DoF. The fully discretized system advances the temperature field according to
\begin{equation}\label{eq:femgovern}
A(u^{n})u^{n}=\frac{1}{\Delta t} M u^{n-1} +l(t_n)+a(t_n),
\end{equation}
where $M$ is the mass matrix, and $l(t_n)$ and $a(t_n)$ respectively represent the heat source and heat loss vectors. The thermal properties of the ER70S-6 structural steel used in this study are simplified as constant values evaluated at 693.15 $\mathrm{K}$ \cite{fabbri2024finite}. These properties, together with the Goldak double-ellipsoid heat-source parameters, adaptive mesh specifications, and other simulation settings, are summarized in Table~\ref {tab:FOM_parametersvalues}. The adaptive mesh strategy keeps the FOM dimension computationally manageable even before further acceleration, with DoF ranging across layers from 4,005 to 7,140 for part $A$, 2,712 to 3,373 for part $B$, and 4,123 to 6,622 for part $C$. 
\begin{table}[htbp]
    \centering
    \begin{threeparttable}
        \caption{Full-order thermal simulation parameters.}
        \label{tab:FOM_parametersvalues}
        \begin{tabular}{lclc}
            \toprule
            Parameter & Value & Parameter & Value \\
            \midrule
             $\rho$       &   7800 kg/m$^3$ & $\kappa$  &    42.7 W/(m K)      \\
          $c$  &      536 J/(kg K)        &  $f$                & 0.4          \\
           $\eta$           & 0.75   &  $a_f$              & 2.9 mm           \\
            $a_r$            & 5.0 mm         & $b$                & 2.9 mm        \\
            $c_h$            & 1.4 mm       & Fine mesh size\tnote{*}     & 1.4 mm       \\
            Coarse mesh size\tnote{*} & 2.8 mm       &     $\Delta t$       & 0.25 s\\
            \bottomrule
        \end{tabular}
        \begin{tablenotes}[flushleft]
            \footnotesize
            \item[*] Tetrahedral element side length in the top layer (fine mesh) and the region below it (coarse mesh). 
        \end{tablenotes}
    \end{threeparttable}
\end{table}
Detailed definitions of the FEM matrices are provided in \ref{Definitions of FEM system matrices}. The simplification of constant thermal properties leaves radiative heat loss as the only nonlinear contribution to $A(u^n)$. The linear time-invariant (LTI) state-space form of this system is then constructed by first applying a first-order Taylor expansion to the nonlinear radiation heat loss term in $A(u^{n})$,
\begin{equation}\label{eq:heatloss_linearize}
\sigma_{s} \varepsilon u^4 \approx \sigma_{s} \varepsilon u_a^4+4\sigma_{s} \varepsilon u_a^3 (u-u_a) = 4\sigma_{s} \varepsilon u_a^3 u - 3 \sigma_{s} \varepsilon u_a^4,
\end{equation}
yielding $\bar{A}$. Radiation linearization and constant thermal properties are adequate for the model’s intended purpose: predicting total job duration rather than temperature evolution details. The time-dependent terms are collected in the input vector 
\begin{equation}\label{eq:govern1}
b(t_n)=l(t_n)+a(t_n),
\end{equation}
which includes the moving heat source and the evolving effective building platform temperature. Equation~\eqref{eq:femgovern} can then be rewritten as
\begin{equation}\label{eq:iteration}
u^n = Fu^{n-1}+Bb(t_n),
\end{equation}
\begin{equation}\label{eq:iteration1}
y^n = Cu^{n},
\end{equation}
where $F=1/\Delta t \bar{A}^{-1}M$, $B=\bar{A}^{-1}$, and the observation matrix $C$ is a diagonal selection matrix that retains the nodes on the top and bottom surfaces
\begin{equation}
    C = \operatorname{diag}(c_1,\ldots,c_n),
    \qquad
    c_i =
    \begin{cases}
        1, & i \in \Gamma_t \cup \Gamma_b,\\
        0, & \text{otherwise}.
    \end{cases}
\end{equation}
The ROM is therefore designed to accurately reproduce the temperatures at both the top and bottom surfaces of the domain, as these quantities play essential roles in multi-part thermal simulations. The top-surface temperatures directly inform scheduling decisions, while the bottom-surface temperatures determine thermal interactions between parts. Accurately capturing both is thus critical to predicting the thermal evolution of the system and supporting reliable scheduling. For a fixed mesh and fixed layer-specific parameters, these matrices define an LTI system driven by $b(t_n)$. BT constructs the reduced model directly from this physics-based representation \cite{brunton2019data, lall2002subspace, moore1981principal}. This is particularly useful for evaluating jobs comprising different part geometries and deposition paths, because it avoids the need to assemble representative training datasets for a machine-learning surrogate. The reduction is instead determined by the thermal system matrices, providing a systematic basis for retaining the states that contribute most strongly to the temperature response. Changes in geometry or system parameters can be accommodated by reconstructing the corresponding reduced model. The BT projection bases are obtained from the controllability and observability Gramians, $P$ and $Q$, which satisfy the discrete Lyapunov equations 
\begin{equation}\label{eq:controllability gramian}
FPF^T-P+BB^T=0,
\end{equation}
\begin{equation}\label{eq:observability gramian}
F^TQF-Q+C^TC=0.
\end{equation}
These Gramians characterize how strongly the thermal states are excited by the inputs and reflected in the outputs. After computing Cholesky-like factorizations
\begin{equation}\label{eq:SVD}
P=Z_pZ_p^T,\quad Q=Z_q Z_q^T,
\end{equation}
the dominant input–output directions are identified through the singular value decomposition (SVD) of the product of the Gramian factors
\begin{equation}\label{eq:SVD1}
Z_q^T Z_p = U\Sigma V^T,
\end{equation}
where $\Sigma = \text{diag}(\sigma_1,\sigma_2,\cdots)$ contains the Hankel singular values (HSV) in descending order. Retaining the $r$ largest values and the corresponding singular vectors yields the projection bases
\begin{equation}\label{eq:G W}
G = Z_pV_r\Sigma_r^{-1/2},\quad W=Z_q U_r\Sigma_r^{-1/2},
\end{equation}
where $G,W\in\mathds{R}^{n_d\times r}$ and $W^TG=I_r$ up to numerical precision. The reduced system matrices follow from the biorthogonal Petrov–Galerkin projection,
\begin{equation}\label{eq:reduced matrix}
F_r=W^TFG,\quad B_r=W^TB,\quad C_r=CG.
\end{equation}
The resulting ROM advances the reduced temperature state $u_r^n\in\mathds{R}^r$ according to
\begin{equation}\label{eq:reduced model}
u_r^{n}=F_r u_r^{n-1} + B_r b,
\end{equation}
and reconstructs the nodal temperature field as
\begin{equation}\label{eq:reduced model1}
\hat{u}^{n}= Gu_r^n.
\end{equation}
Thus, thermal evolution is computed in a lower-dimensional state space while retaining access to the spatial temperature field needed to assess deposition eligibility.

For each candidate job $j$, the reconstructed temperature fields guide the simulation of fabrication under the scheduling rules defined in Section~\ref{Thermally-informed order batching optimization}. The predicted temperatures determine when each part is thermally eligible for its next deposition, while the modeled machine operations account for the remaining execution time. Together, they yield the estimated job production time $\hat \ell_j$, which serves as a cost coefficient in the batching objective given in Equation~\eqref{eq:cp-sat_objective}. By coupling reduced-order thermal predictions with simulated job execution, the approach efficiently captures how part groupings influence cooling intervals and production time, directly incorporating thermal constraints into offline batching optimization.

\subsection{Online reactive scheduler}

\begin{figure}[htbp]
    \centering
    \resizebox{\linewidth}{!}{%
        \includegraphics[height=5cm]{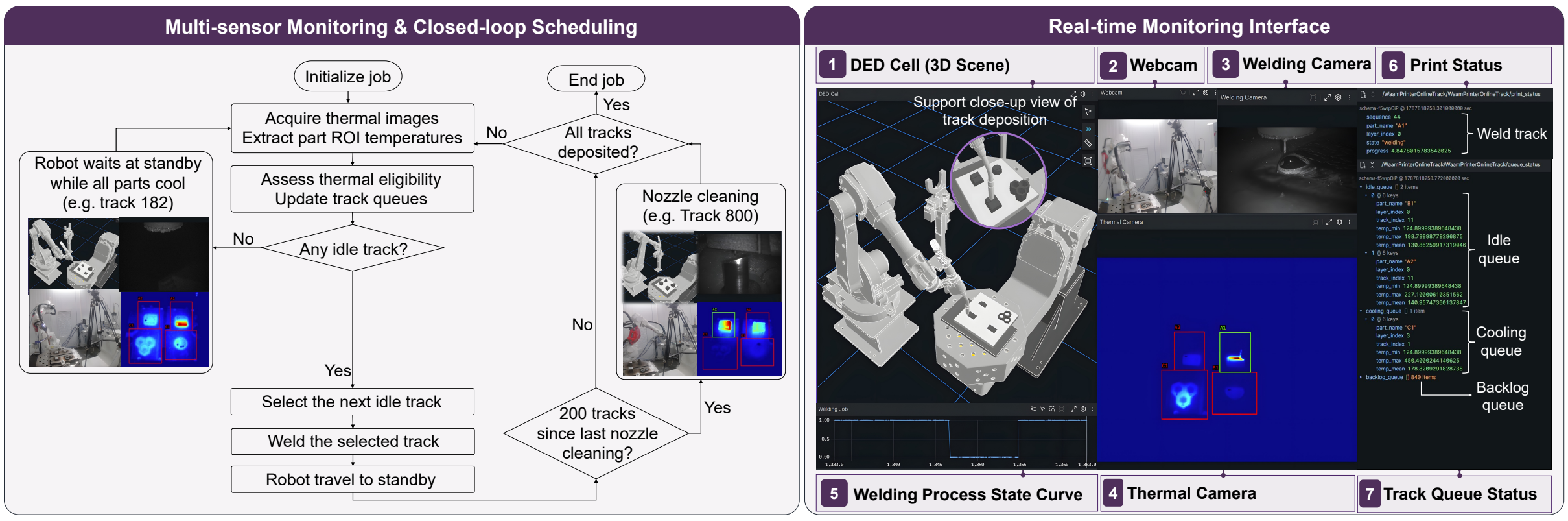}%
    }
    \caption{Online reactive scheduling with multi-sensor monitoring and closed-loop track selection. }
    \label{fig:foxglove_dashboard}
\end{figure}

The offline scheduler determines which parts should be fabricated together to minimize the predicted production time, while the online scheduler determines when each track should be deposited during fabrication. This distinction is essential because discrepancies between predicted and actual thermal behavior can accumulate over a build, reducing the suitability of a deposition sequence fixed entirely by simulation. The online scheduler retains the offline scheduler’s job composition and job-processing logic but bases its decisions on real-time thermal measurements rather than simulated temperatures. Top-surface temperatures are sampled at $2\,\mathrm{Hz}$, and scheduling decisions are made while the robot is in standby, ensuring an unobstructed thermal view of the parts. Millisecond-scale control and communication latencies are negligible relative to cooling times on the order of seconds. This closed-loop scheduling is integrated with multi-sensor monitoring within \textit{Vulcan}, a customized DT platform developed for the WAAM cell, whose system architecture is detailed in Section~\ref{Vulcan system architecture} of the Supplementary Material. Figure~\ref{fig:foxglove_dashboard} illustrates how multi-sensor monitoring and closed-loop scheduling are coordinated within the proposed framework, together with the online scheduler's interface implemented in Foxglove Studio. Comprising seven complementary panels, the interface provides a unified view of process measurements, scheduling decisions, and robotic execution, enabling real-time visualization of the entire fabrication process.

Within each part, tracks must follow a predefined toolpath sequence. The online scheduler preserves this sequence while coordinating deposition across parts to exploit their different cooling intervals. For each unfinished part, only its next prescribed track is considered as the active track for execution; subsequent tracks remain inactive until that track is completed. Each track is represented by six information fields: the part name, layer index, track index, and minimum, maximum, and mean ROI temperatures. These track entries are managed through three queues. The idle queue $Q_{\mathrm{idle}}$ contains the next tracks of parts whose maximum ROI temperatures are below 300 $^\circ\mathrm{C}$ and are therefore thermally eligible for deposition. The cooling queue $Q_{\mathrm{cooling}}$ contains the next tracks of parts whose maximum ROI temperatures have not yet fallen below the threshold. The backlog queue $Q_{\mathrm{backlog}}$ contains all subsequent tracks awaiting activation in their prescribed per-part order. This arrangement exposes at most one candidate track per part, allowing deposition to be interleaved across the parts without violating the toolpath order within any individual part. Thermal eligibility is determined from measurements obtained using a thermal camera positioned at approximately 15$^\circ$ relative to the surface normal, providing a clear view of the top surfaces of all parts. The camera uses a fixed emissivity setting of 0.9 to estimate surface temperatures. Each part’s ROI is selected to cover the whole region of the part without covering other parts in the job, with no fixed constraint on the number of pixels. The maximum temperature measured within this ROI thus approximates the simulation criterion---the maximum temperature over the finite-element top-surface nodes. Exact correspondence is limited by finite pixel resolution, viewing geometry, inconsistent emissivity, and the possible inclusion of edges or side walls in the ROI. These factors introduce uncertainty into the measured temperatures, although their effect on the inferred track cooling times and overall job durations is expected to be limited.

\begin{figure}[htbp]
    \centering
    \resizebox{\linewidth}{!}{%
        \includegraphics[height=5cm]{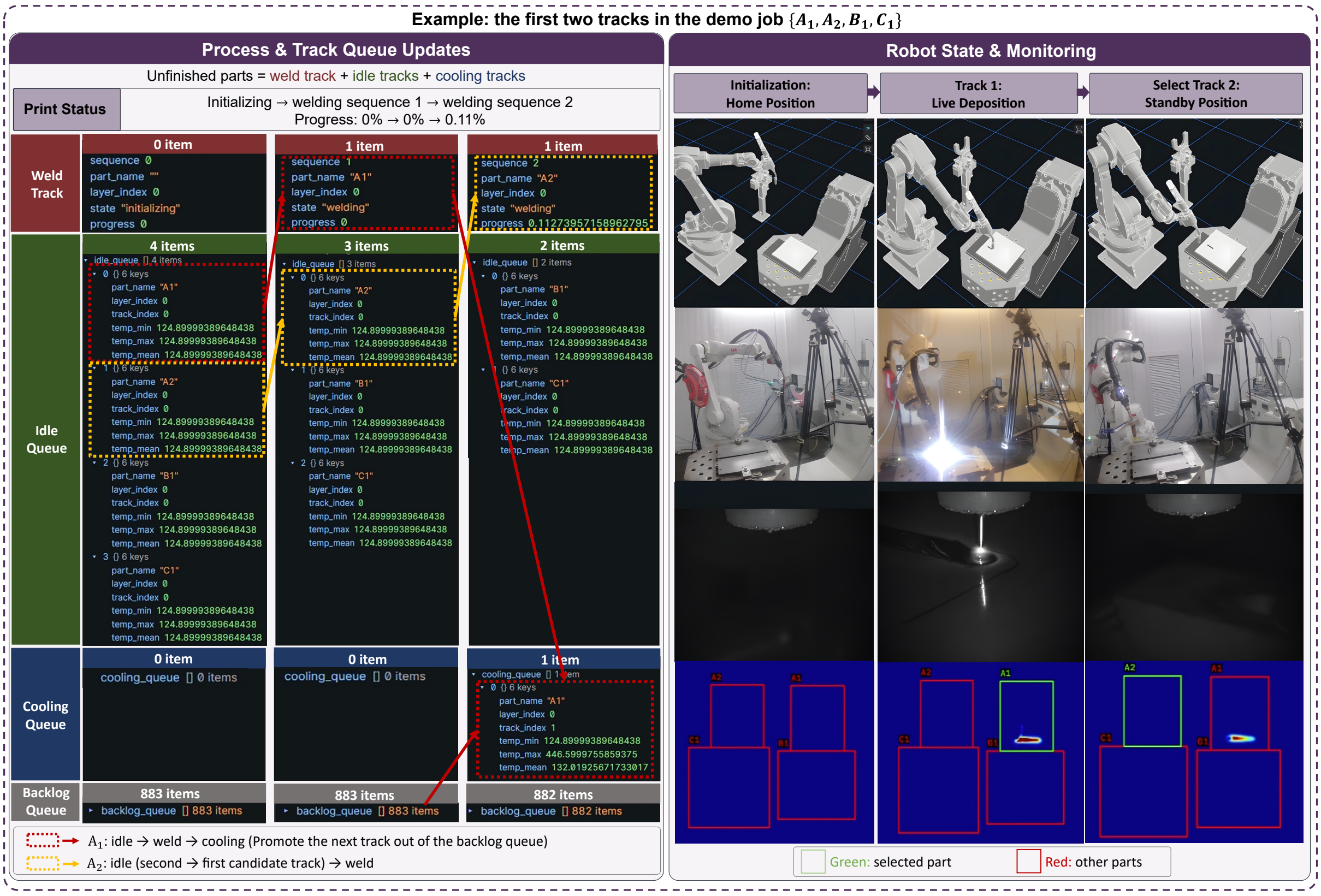}%
    }
    \caption{Track queue update example. }
    \label{fig:queue_diagram}
\end{figure}

After completing each track, the robot retracts to a predefined standby joint configuration clear of the build area. This position prevents the robot from obstructing the thermal camera's view of the parts and provides a consistent starting configuration for the next execution cycle. Once the robot is at standby, the scheduler reassesses the part ROI temperatures. The next prescribed track of the just-deposited part, if one remains, is promoted from $Q_{\mathrm{backlog}}$ and assigned to either $Q_{\mathrm{idle}}$ or $Q_{\mathrm{cooling}}$ according to its ROI temperature measurement. Tracks already in $Q_{\mathrm{cooling}}$ are transferred to $Q_{\mathrm{idle}}$ if their corresponding parts cool below the threshold. Figure~\ref{fig:queue_diagram} illustrates these queue transitions using the first two tracks of the demo job as an example. Whenever $Q_{\mathrm{idle}}$ is nonempty, the scheduler selects the track that entered it first. If no track is eligible, the robot remains at standby while thermal monitoring continues until a track becomes available. The selected track is prepared for execution by transforming its predefined toolpath waypoints according to the part’s substrate pose and current layer height. After deposition, the robot returns to standby and the feedback–selection–execution cycle repeats. The global deposition sequence thus emerges from the measured thermal readiness of the parts, while their individual track sequences remain fixed. By combining optimized job formation with feedback-driven execution, the framework uses the cooling intervals of some parts to deposit on others, reducing machine idle time while adapting the deposition sequence to the actual thermal conditions during fabrication.

\subsection{Experimental setup and evaluation procedure}

\subsubsection{WAAM system equipment}
\begin{figure}[htbp]
    \centering

        \includegraphics[width=0.6\textwidth]{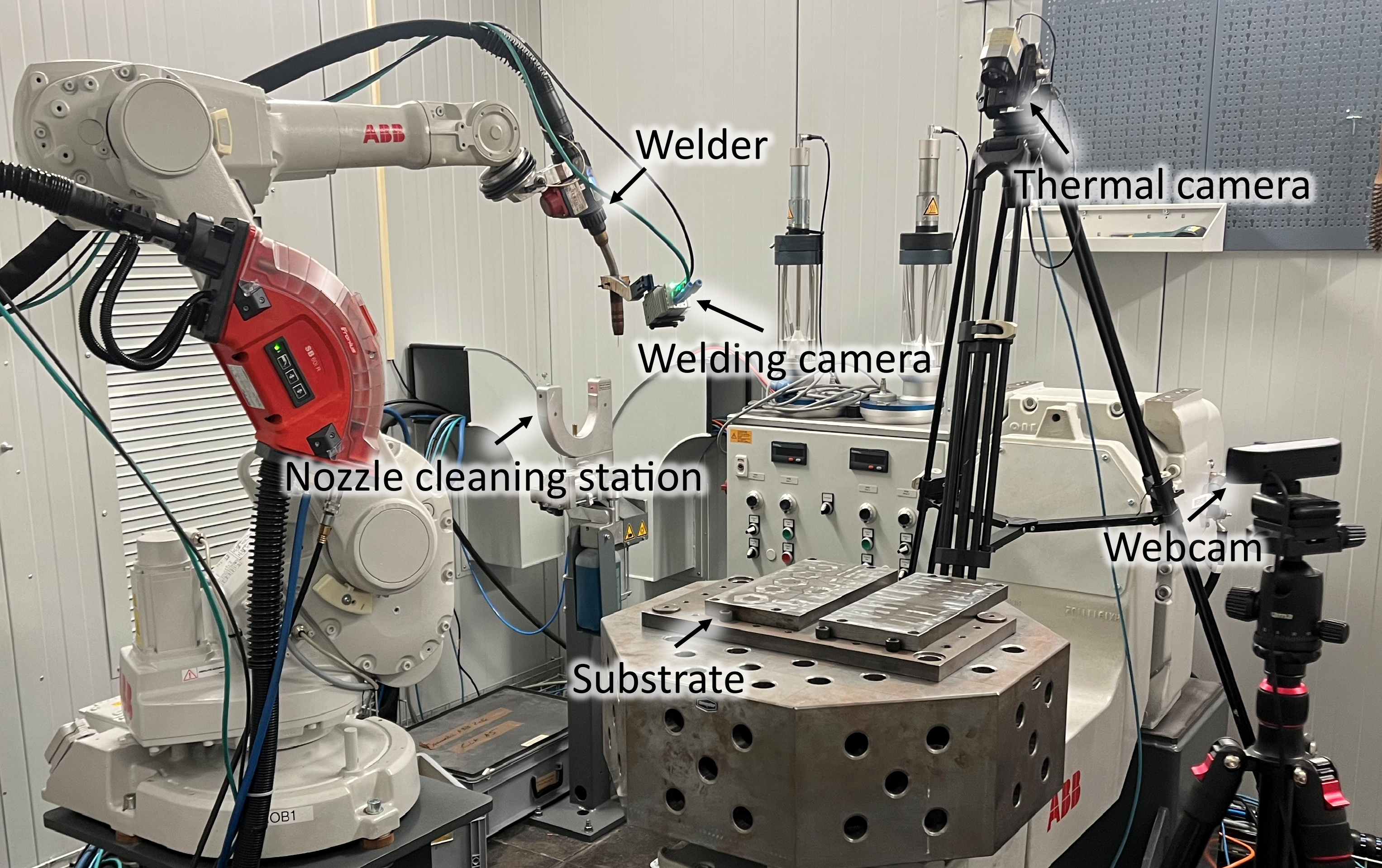}

    \caption{Experimental setup for thermal-aware production planning in WAAM with multi-sensor monitoring}
    \label{fig:experiment_setup}
\end{figure}

The experimental validation was performed in a DED cell operated via the custom-built Vulcan platform, which enables the integration and real-time coordination of the cell’s sensors and robotic systems. The WAAM cell comprises a six-axis industrial manipulator (ABB IRB 4600), a welding torch powered by a Fronius TPS 500i in CMT mode, a wire feeder, a thermal camera (Optris OPTPI640E33T900), a welding camera, a standard webcam for general cell monitoring, and an automatic nozzle-cleaning station. The experimental setup is shown in Figure \ref{fig:experiment_setup}. The thermal camera operates over a temperature range of 125--925 $^\circ\mathrm{C}$ at a sampling rate of 2 $\mathrm{Hz}$, with a resolution of $640\times480$ pixels and a thermal sensitivity of 75 $\mathrm{mK}$. The feed material is a $1.2\text{ mm}$ diameter ER70S-6 structural steel wire. The shielding gas consists of $82\%$ Ar and $18\%$ $\mathrm{CO}_2$, supplied at a flow rate of $15.0\text{ L/min}$. The nominal process parameters are summarized in Table~\ref {table:welding_parameters}.

\begin{table}[htbp]
\centering
\caption{Nominal process parameters configured for the print experiments.}
\label{table:welding_parameters}
\begin{tabular}{llll}
\toprule
Parameter & Value &
Parameter & Value \\
\midrule
Welding mode 
& CMT 
& Nominal welding voltage $U$ 
& $15.4\,\text{V}$ \\

Wire feed speed 
& $5.0\,\text{m/min}$ 
& Average power 
& $2.77\,\text{kW}$ \\

Nominal welding current $I$ 
& $176\,\text{A}$ 
& Gas pre-flow / post-flow 
& $2.0\,\text{s}$ / $2.5\,\text{s}$ \\
Substrate material
&  S235JRC+C steel
& Substrate dimension 
&  $300\times 150\times 20\,\text{mm}$\\
Welding speed
&  10\,\text{mm/s}
& Non-welding speed
&  100\,\text{mm/s}\\
Interpass temperature threshold
&  300\,$^{\circ}\mathrm{C}$
& Thermal camera emissivity
&  0.9\\
Contact tip to work distance
&   12\,\text{mm}
& Torch angle
&  90$^{\circ}$\\
\bottomrule
\end{tabular}
\end{table}

\subsubsection{Production order}
The production order used for evaluation comprises three geometries selected to capture different deposition patterns and thermal behaviors: a waisted prism ($A$), a conical frustum ($B$), and a three-cell hexagonal honeycomb ($C$). The order consists of 12 parts: two parts $A$, four parts $B$, and six parts $C$. Their key geometric and deposition parameters are summarized in Table~\ref {tab:production_order_toolpath}. The maximum job capacity is set to four parts, and a uniform layer thickness of 2.8 $\mathrm{mm}$ is used for all geometries. The waisted prism comprises 18 layers and 300 deposition tracks. Its profile first tapers inward and then expands outward, introducing an overhanging region and a deposition cross section that varies with build height. In contrast, the conical frustum comprises 23 layers and 257 deposition tracks, with its progressively narrowing cross section reducing both the number and length of tracks in successive layers. Both geometries are fabricated using a back-and-forth raster pattern with a hatch spacing of 3 $\mathrm{mm}$ and the raster orientation rotated by $90^\circ$ between successive layers. The honeycomb provides a thin-walled, hollow geometry comprising 10 layers and 30 deposition tracks. Each of its three hexagonal cells is deposited as a single continuous track per layer. Despite its relatively long individual tracks, part C requires less total production time than parts A and B. Together, these geometries span a range of deposition times, cooling times, and robot travel times, as shown in Table~\ref{tab:single_part_times}. In the single-torch multi-part WAAM system, job-level activities are mutually exclusive: welding occurs when the torch deposits material on one part, robot travel occurs when the robot moves between deposition operations, and nozzle cleaning is recorded as a separate system-level activity. Cooling-related waiting occurs only when no unfinished part is thermally eligible for deposition. Consequently, there is no separate system-level idle state: the system waits only when thermal constraints prevent deposition. Machine utilization is defined as the fraction of total job duration spent welding, travelling, or cleaning, whereas the thermal duty cycle includes welding alone. No nozzle cleaning was scheduled during the single-part fabrication experiments. For parts $A$, $B$, and $C$, machine utilization is 20.4\%, 23.5\%, and 19.4\%, respectively, with corresponding thermal duty cycles of 11.8\%, 12.4\%, and 14.8\%. These descriptors capture the parts’ thermal and deposition requirements, providing a basis for assessing WAAM system utilization and extending the analysis to different part combinations and system capacities.

\begin{table}[htbp]
    \centering
    \caption{Production order parameters.}
    \label{tab:production_order_toolpath}

    \setlength{\tabcolsep}{4pt}
    \renewcommand{\arraystretch}{0.9}

    \begin{tabularx}{\textwidth}{
        >{\centering\arraybackslash}m{0.7cm}
        >{\centering\arraybackslash}m{1.3cm}
        >{\centering\arraybackslash}m{2.3cm}
        >{\centering\arraybackslash}m{2.3cm}
        >{\centering\arraybackslash}m{\dimexpr
            \textwidth
            -0.7cm-1.3cm-2.3cm-2.3cm
            -10\tabcolsep
            \relax}
    }
        \toprule
        Part
        & Quantity
        & No. of layers
        & No. of tracks
        & Toolpath evolution \\
        \midrule

        $A$
        & 2
        & 18
        & 300
        &
        \includegraphics[
            width=\linewidth
        ]{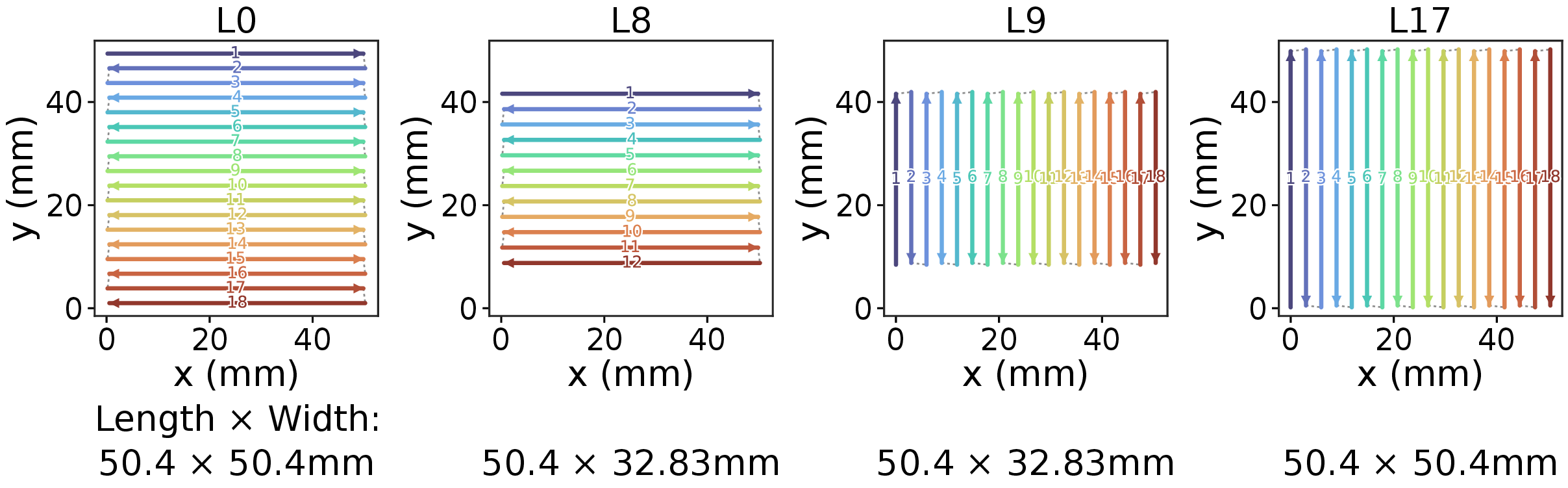}
        \\

        $B$
        & 4
        & 23
        & 257
        &
        \includegraphics[
            width=\linewidth
        ]{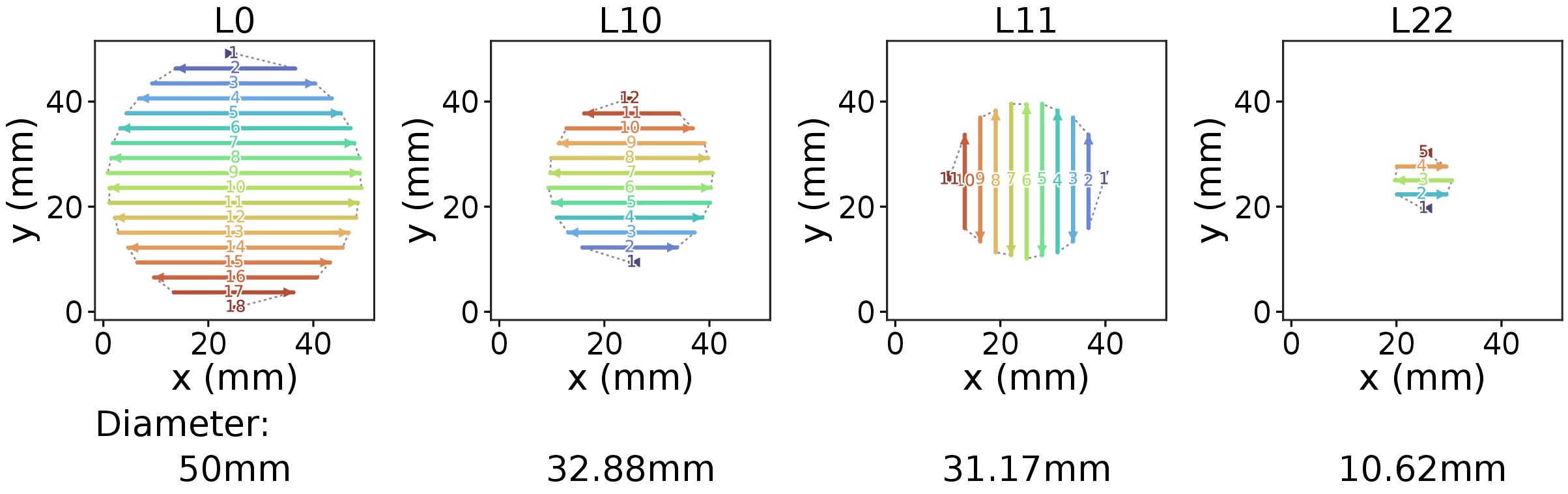}
        \\

        $C$
        & 6
        & 10
        & 30
        &
        \includegraphics[
            width=0.3\linewidth
        ]{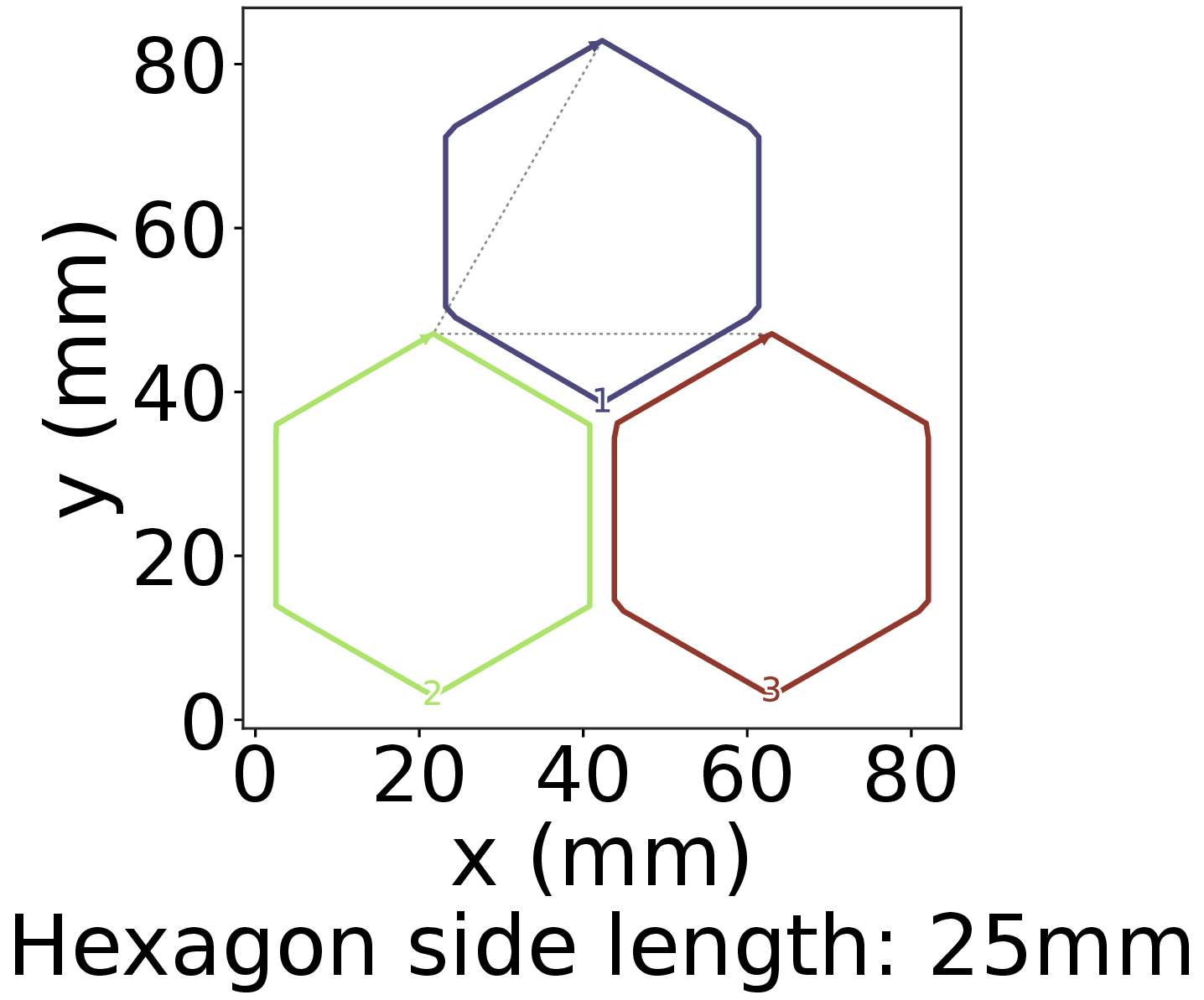}
        \\

        \bottomrule
    \end{tabularx}
\end{table}

\begin{table}[htbp]
\centering
\caption{Single-part fabrication times and thermal duty cycles.}
\label{tab:single_part_times}
\begin{tabular}{lrrrrr}
\hline
Part & Arc-on (min) & Cooling (min) & Robot travel (min) & Machine utilization (\%) & Thermal duty cycle (\%) \\
\hline
$A$  & 43.22 & 293.00 & 31.67 & 20.4 & 11.8 \\
$B$  & 27.47 & 169.05 & 24.36 & 23.5 & 12.4 \\
$C$ &  8.26 &  44.92 &  2.55 &  19.4 & 14.8 \\
\hline
\end{tabular}
\end{table}

\subsubsection{Calibration and evaluation experiments}
\label{sec:calibration_evaluation_experiments}

The experimental program comprises model calibration followed by validation of the production plan, as summarized in Table~\ref{tab:experiment_roles}. \begin{table}[htbp]
    \centering
    \caption{Experimental configurations and objectives.}
    \label{tab:experiment_roles}
    \small
    \begin{tabularx}{\textwidth}{
        @{}
        >{\raggedright\arraybackslash}p{3cm}
        >{\raggedright\arraybackslash}p{3cm}
        >{\raggedright\arraybackslash}X
        @{}
    }
        \toprule
        Configuration & Role & Objective \\
        \midrule

        $\{A\}$, $\{B\}$, and $\{C\}$
        & Calibration \& Baseline
        & Calibrate $R_w$ and $H_{\mathrm{env}}$, characterize robot travel durations, and establish a baseline for individual fabrication. \\

        $\{A_1,A_2,B_1,B_2\}$
        & Calibration
        & Identify inter-part thermal interaction parameters for a job combining geometries $A$ and $B$. \\

        $\{A_1,B_1,C_1,C_2\}$
        & Calibration
        & Extend thermal interaction calibration to a job combining all three geometries. \\

        Jobs selected by the offline scheduler
        & Validation
        & Assess production-time predictions and online execution through measured job and order durations, part dimensional deviations, and differences between simulated and executed track sequences. \\

        \bottomrule
    \end{tabularx}
\end{table}
Calibration proceeds in two stages. First, one specimen of each geometry ($A$, $B$, and $C$) is fabricated individually to characterize its thermal behaviour and execution times. The measured cooling-induced waiting times associated with the tracks in each layer are used to calibrate the bottom-surface heat-loss parameters $R_w$ and $H_{\mathrm{env}}$, as described in~\ref{FOM calibration}. \begin{figure}[htbp]
    \centering

    \begin{subfigure}[t]{0.49\textwidth}
        \centering
        \includegraphics[width=\linewidth]{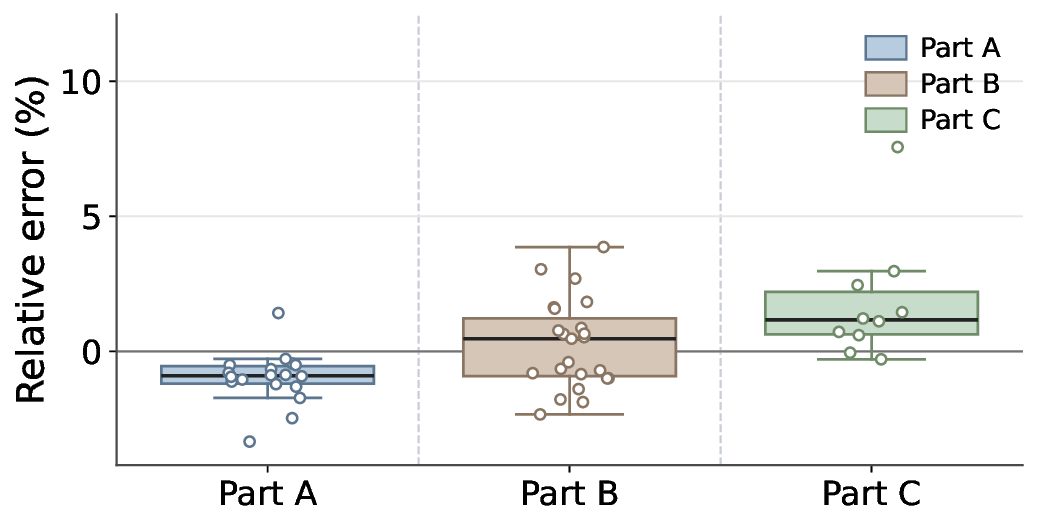}
        \caption{ Signed relative errors in total cooling time per layer}
        \label{fig:signedrelativeFOMexp}
    \end{subfigure}
    \hfill
    \begin{subfigure}[t]{0.49\textwidth}
        \centering
        \includegraphics[width=\linewidth]{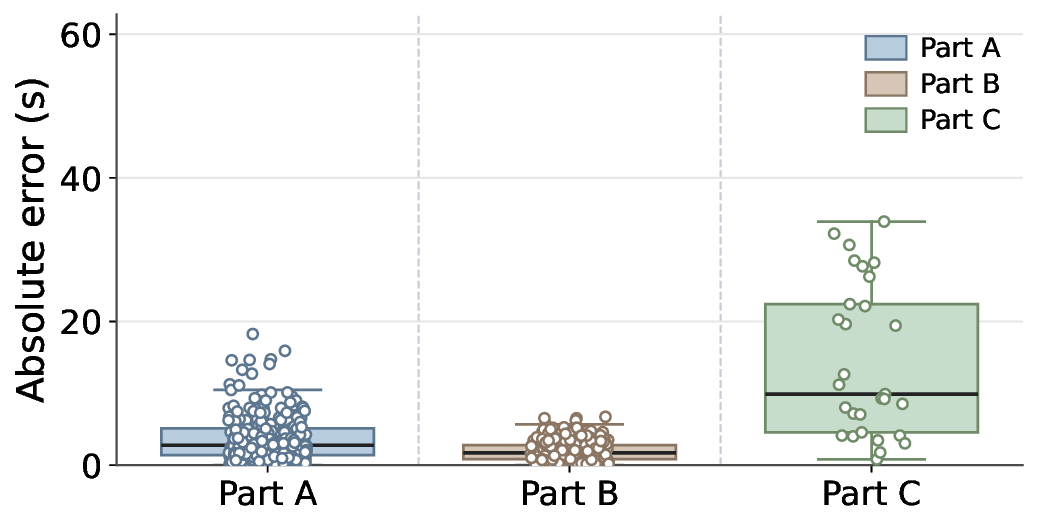}
        \caption{Absolute errors in per-track cooling time.}
        \label{fig:absoluteerror_pertrackcooling}
    \end{subfigure}

    \caption{Accuracy of FOM calibration relative to experimental measurements.}
    \label{fig:FOMvsexperiment}
\end{figure} Figure~\ref{fig:FOMvsexperiment} summarizes the FOM calibration accuracy, with signed relative errors defined based on the sum of all cooling times within each layer. For parts $A$, $B$, and $C$, the calibrated FOMs yield signed relative errors ranging from $-3.34\%$ to $1.42\%$, $-2.33\%$ to $3.86\%$, and $-0.29\%$ to $7.56\%$, respectively, with corresponding mean signed relative errors of $-0.98\%$, $0.25\%$, and $1.77\%$. Figure~\ref{fig:absoluteerror_pertrackcooling} shows the absolute errors in per-track cooling time, with maximum values of $18.26$~s, $6.73$~s, and $33.91$~s and corresponding mean values of $3.62$~s, $1.96$~s, and $14.49$~s for parts $A$, $B$, and $C$, respectively.

Robot travel times and nozzle-cleaning durations are also recorded to account for these operations in the simulated execution timeline. The measured single-part production times additionally establish a baseline for estimating the time required to complete the order through individual fabrication. This baseline is extrapolated from one build per geometry and therefore does not represent variability between repeated builds. Together, the single-part and multi-part experiments characterize the thermal behaviour and operational timing required for production-time prediction. The calibrated parameters are then held fixed, and the production order is fabricated using the job compositions selected by the offline scheduler and executed by the online scheduler. These subsequent experiments evaluate the production plan without further adjustment of the model parameters.

\section{Results}

\subsection{Offline scheduler performance}

\subsubsection{Model accuracy}\label{Model accuracy}

\begin{figure}[htbp]
        \centering
        \includegraphics[width=0.45\linewidth]{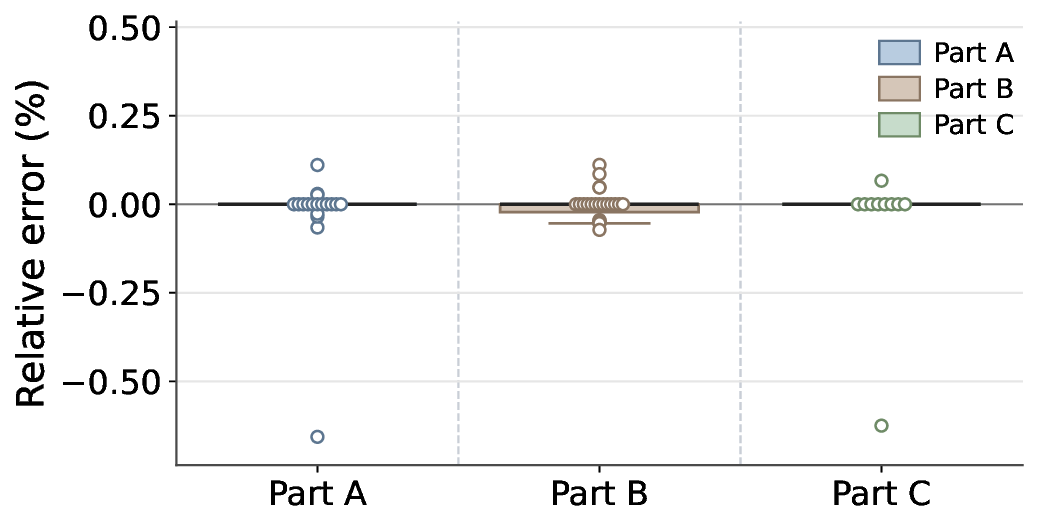}
    \caption{FOM versus ROM relative error in cooling time by layer.}
    \label{fig:relative_error_boxplot}
\end{figure}

\begin{figure}[htbp]
  \centering
  \begin{subfigure}[b]{0.73\textwidth}
    \centering
    \includegraphics[width=\linewidth]{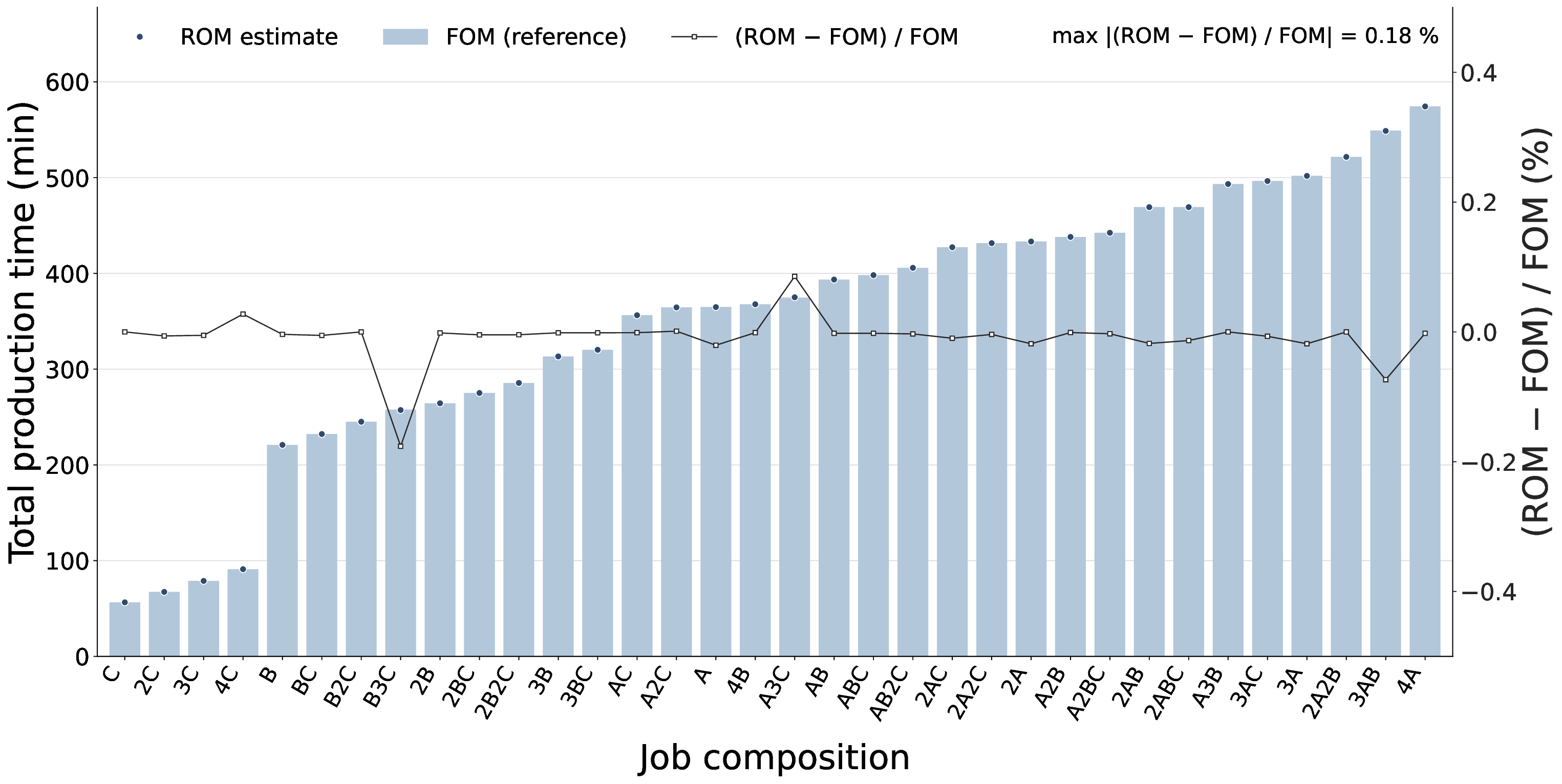}
    \caption{Production time comparison between ROM and FOM.}
    \label{fig:prod-time-jobs}
  \end{subfigure}
  \hfill
  \begin{subfigure}[b]{0.24\textwidth}
    \centering
    \includegraphics[width=\linewidth]{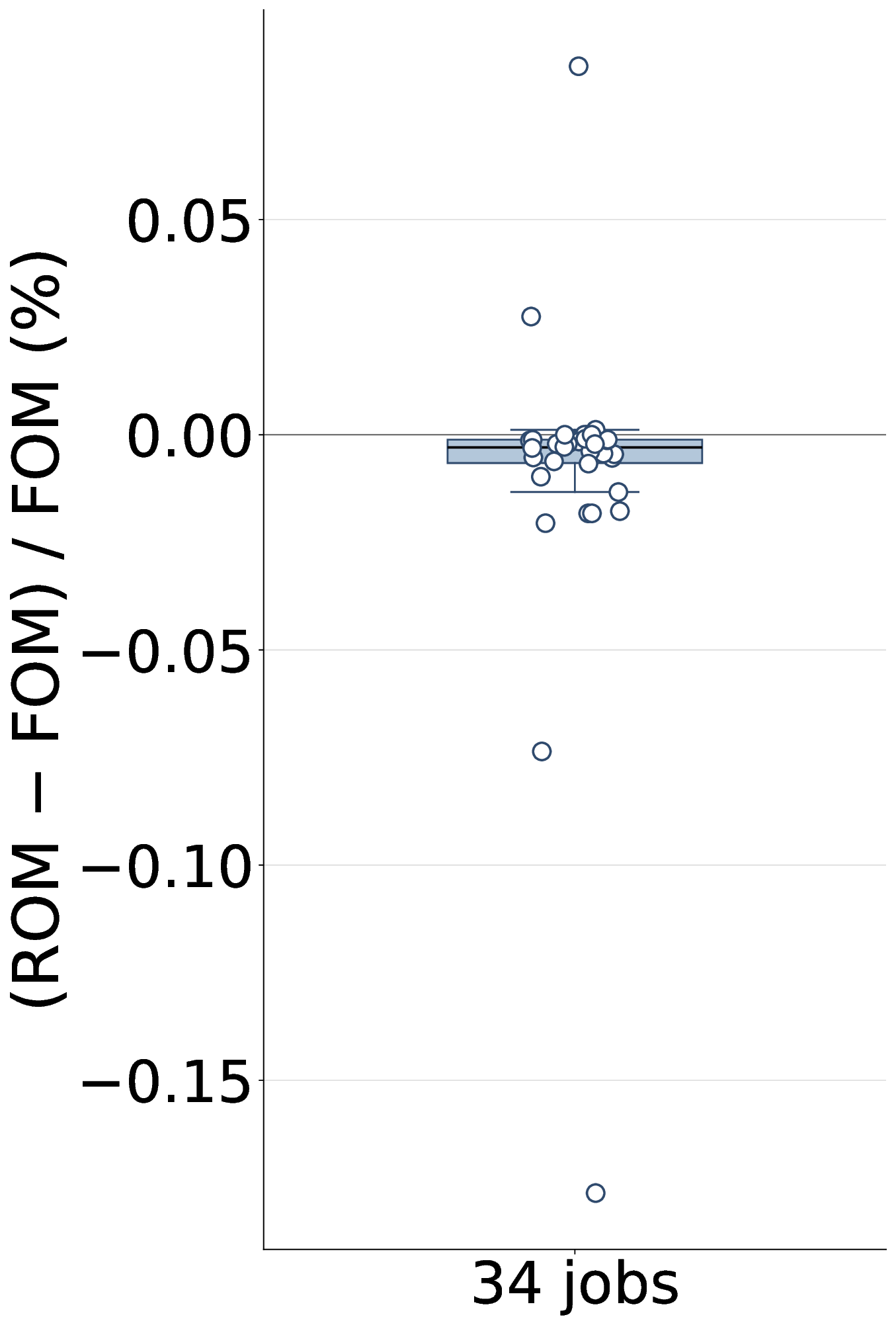}
    \caption{Signed error distribution.}
    \label{fig:prod-time-diff}
  \end{subfigure}
  \caption{Production-time comparison of ROM and FOM.
  In (a), the bars are the FOM production time and the dots are the ROM estimate. The line is the relative error between ROM and FOM. In (b), the distribution of those relative errors is shown as a boxplot.}
  \label{fig:prod-time}
\end{figure}

The single-part model accuracy is assessed by comparing the ROM’s per-layer cooling-time predictions with the calibrated FOM predictions. The signed relative ROM–FOM errors range from $-0.66\%$ to $0.11\%$ for part $A$, $-0.07\%$ to $0.11\%$ for part $B$, and $-0.63\%$ to $0.07\%$ for part $C$, as shown in Figure~\ref{fig:relative_error_boxplot}. These differences remain below $0.7\%$ in magnitude across all three parts, demonstrating that the ROM closely reproduces the FOM’s cooling-time predictions.
Total production-time predictions are less sensitive to thermal model inaccuracies than individual layer cooling-time predictions because deterministic welding and robot travel times reduce the relative contribution of cooling-time errors, while overpredictions and underpredictions across layers can partially cancel when accumulated over the full build. In the single-part experiments, welding and robot travel together account for approximately one-fifth of the total duration, reducing the relative contribution of cooling-time errors to the overall prediction error.\begin{table}[htbp]
\centering
\caption{Measured and predicted single-part production times (one build per part without replicates).}
\label{tab:production_time_accuracy}
\begin{tabular}{lrrrrr}
\hline
Part & Measured (min) & FOM (min) & ROM (min) & FOM error (\%) & ROM error (\%) \\
\hline
$A$ & 367.89 & 364.89 & 364.82 & $-0.82$ & $-0.83$ \\
$B$ & 220.88 & 220.90 & 220.89 & $0.01$  & $<0.01$  \\
$C$ &  55.73 &  56.45 &  56.45 & $1.29$  & $1.29$  \\
\hline
\end{tabular}
\end{table} As shown in Table~\ref{tab:production_time_accuracy}, both models predict single-part production times within $1.3\%$ of the measurements, with negligible differences between the ROM and FOM predictions. The assessment is extended to all 34 job compositions, subject to a maximum capacity of four parts per job, of which 30 are feasible candidate jobs drawn from the production order after excluding compositions containing more than two instances of part $A$. Jobs containing the same part combination are treated as a single candidate job, regardless of the initial part sequence, because track selection is governed primarily by thermal eligibility. To assess the influence of initial ordering, all 12 distinct permutations of the demo job comprising two part A and one each of parts B and C are simulated. The resulting production times ranged from 469.10 to 469.76 min, a spread of only 0.66 min. This limited variation supports defining candidate jobs by part combination alone in the offline scheduler, reducing the candidate search space with little effect on predicted production time. Figure~\ref{fig:prod-time} compares the ROM and FOM production-time predictions across all candidate jobs. The ROM closely reproduces the FOM’s production-time predictions, with a maximum absolute difference of 0.45~min. Relative errors range from $-0.18\%$ to $0.09\%$, with 30 of the 34 jobs falling within $\pm 0.02\%$. Together with the single-part experimental calibration, this close agreement shows that the ROM preserves the FOM’s production time predictions across different jobs, supporting its use as a surrogate for candidate job evaluation in the proposed scheduling framework.

\begin{figure}[htbp]
  \centering
  \begin{subfigure}[b]{0.35\textwidth}
    \centering
    \includegraphics[width=\linewidth]{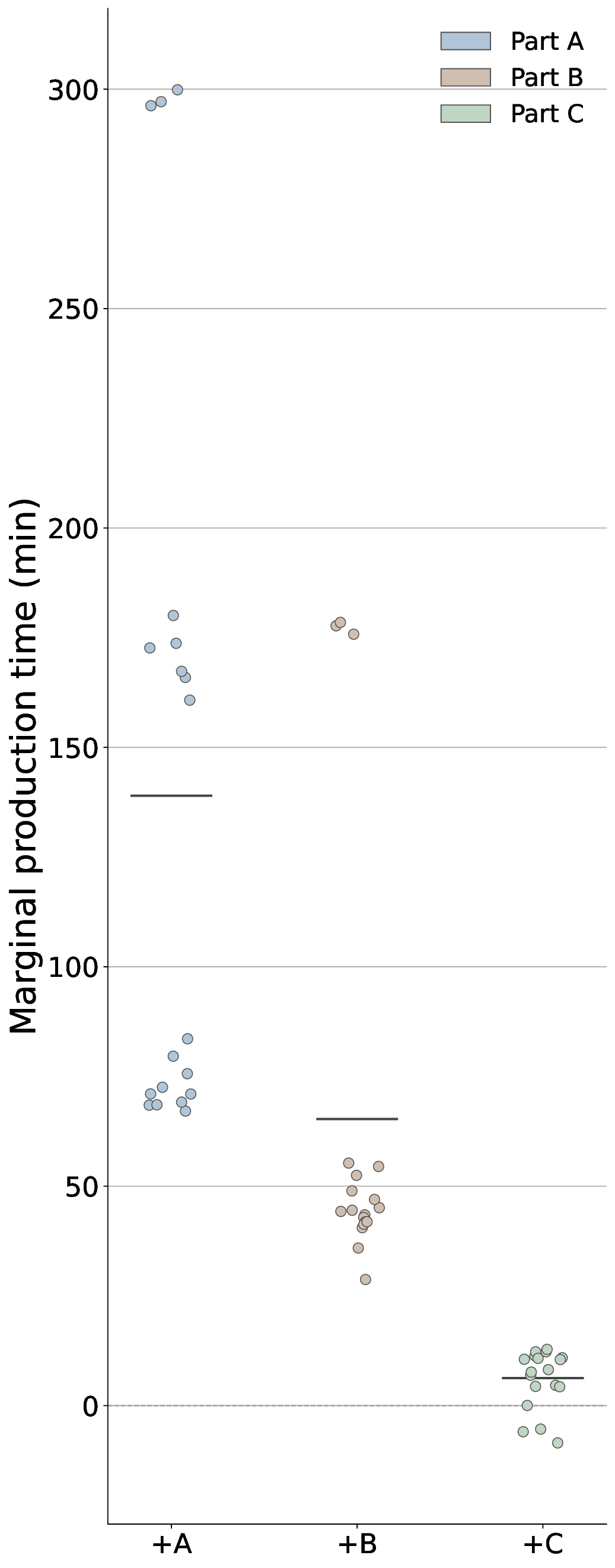}
    \caption{Distribution of marginal production time.}
    \label{fig:marginal-prod-time-distribution}
  \end{subfigure}
  \hfill
  \begin{subfigure}[b]{0.63\textwidth}
    \centering
    \includegraphics[width=\linewidth]{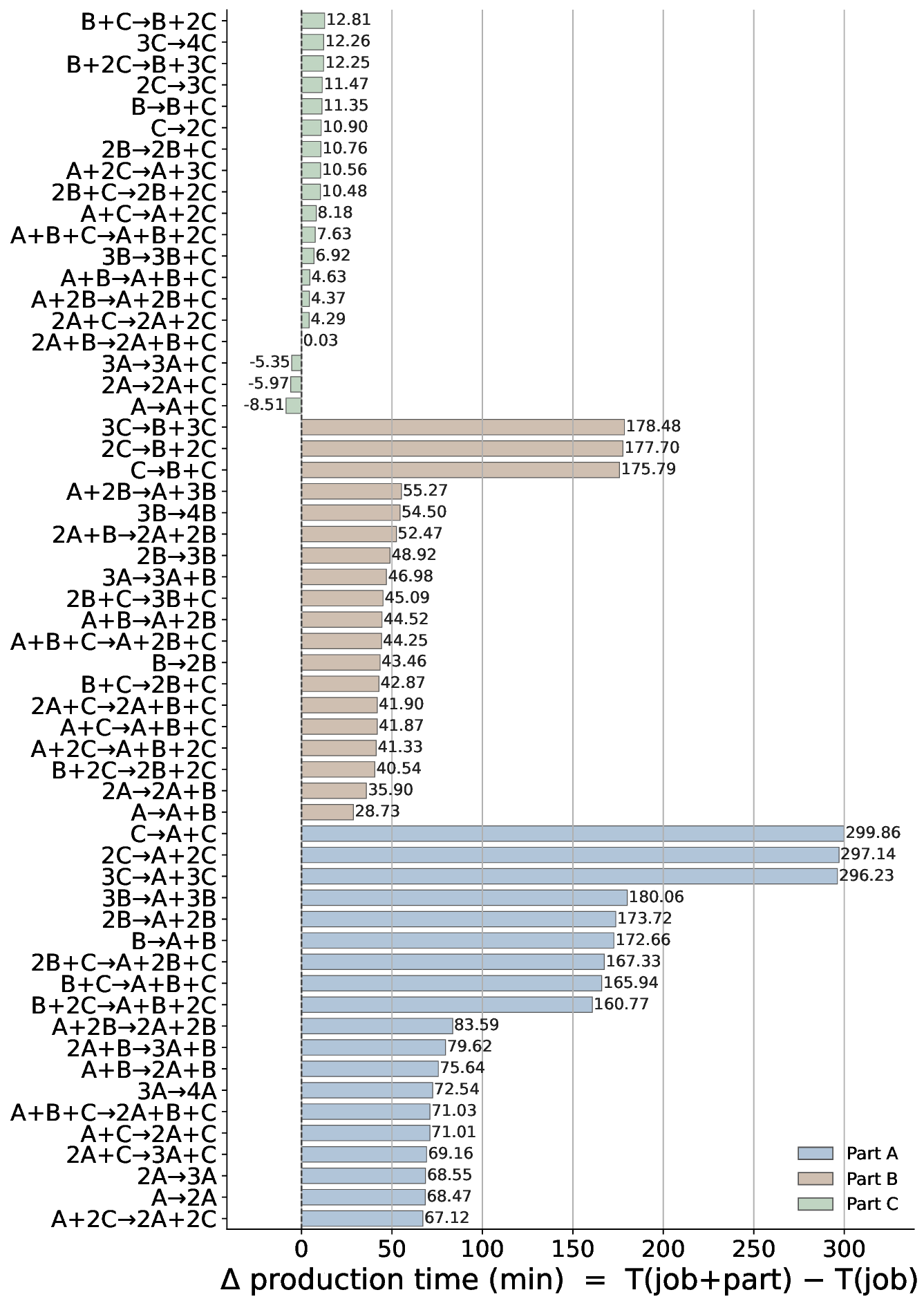}
    \caption{Marginal production time for individual job-part combinations.}
    \label{fig:marginal-prod-time-individual}
  \end{subfigure}
  \caption{Marginal production time associated with adding a part to an existing job: (a) distribution for parts A, B, and C; (b) individual job–part combinations.}
  \label{fig:prod-time_marginal}
\end{figure}

Figure~\ref{fig:prod-time_marginal} shows that the predicted marginal production time varies substantially with both the added part type and the existing job composition. Adding parts $A$ and $B$ increases the simulated job duration by 67.12--299.86 min and 28.73--178.48 min, respectively, whereas adding part $C$ produces a much smaller change of $-8.51$ to $12.81$ min. Within the model, the latter reflects a balance between the time required to deposit part $C$ and its predicted cooling contribution after completion. Part $C$ requires approximately one-sixth of the fabrication time of part $A$, allowing it to finish early while the larger parts continue to be built. The model predicts that, once part $C$ cools below the shared build-platform temperature, it draws heat from the platform and dissipates it to the surroundings, providing an additional heat-loss path. When substantial fabrication time remains, this modeled heat removal can shorten subsequent cooling waits enough to offset its deposition time, yielding a slight net reduction in job duration. However, this cooling benefit has not been independently verified experimentally. Most experimentally evaluated jobs containing part $C$ exhibit underpredicted production times, suggesting that the model may overestimate the cooling benefit associated with this part. However, the available experimental results do not allow this effect to be distinguished from other sources of prediction error. These observations highlight the importance of accurately capturing thermal interactions in job formation and suggest that a more detailed representation of the underlying heat-transfer mechanisms could further improve job-duration predictions.

To complement the accuracy assessment, additional simulations examine the sensitivity of predicted job duration to the dispatching rule, thermal-eligibility threshold, and calibrated inter-part thermal interaction parameters. For the demo job $\{A_1,A_2,B_1,C_1\}$, two alternatives to FIFO are evaluated: selecting the coolest idle track and prioritizing the part with the most remaining tracks. Compared with FIFO, these rules increase job duration by 0.38 min and reduce it by 1.87 min, respectively. Both changes are below $0.5\%$, indicating limited sensitivity to the tested dispatching rules and supporting FIFO as a simple scheduling choice for this job. The thermal-eligibility threshold has a more pronounced influence within the tested scenarios. Relative to the nominal duration of 469.22 min at $300\,^\circ\mathrm{C}$, lowering the threshold to $200\,^\circ\mathrm{C}$ increases job duration to 686.23 min ($+46.25\%$), whereas raising it to $400\,^\circ\mathrm{C}$ reduces the duration to 364.33 min ($-22.35\%$). To approximate the effects of temperature-measurement uncertainty arising from emissivity variations, two fixed interpass temperature thresholds of $270\,^\circ\mathrm{C}$ and $330\,^\circ\mathrm{C}$ are evaluated around the nominal threshold of $300\,^\circ\mathrm{C}$. The lower threshold of $270\,^\circ\mathrm{C}$ increases the job duration to 516.99 min ($+10.18\%$), whereas the higher threshold of $330\,^\circ\mathrm{C}$ reduces it to 430.31 min ($-8.29\%$). These results demonstrate that temperature-measurement uncertainty can lead to appreciable variations in job duration, with a lower threshold prolonging cooling intervals and a higher threshold allowing earlier resumption of deposition. Finally, sensitivity to the calibrated inter-part thermal interaction parameters is examined. The nominal values, $\iota_0(A,B,C)=(100,60,5)$, are calibrated using two four-part experiments, $\{A_1,A_2,B_1,B_2\}$ and $\{A_1,B_1,C_1,C_2\}$, yielding simulated durations of 521.66 and 405.82 min that closely matched the respective measured durations of 525.60 and 416.05 min. A three-level full-factorial sensitivity analysis is conducted by varying $\iota_0(A,B,C)$ by $\pm20\%$ around their nominal values. For the calibration job $\{A_1,B_1,C_1,C_2\}$, the 27 parameter combinations yield predicted job durations of 401.17–410.55 min, all within 1.17\% of its nominal prediction. The parameter for part B dominates the response, accounting for 81.49\% of the job-duration variance; increasing it from 48 to 72 reduced the mean job duration by 5.72 min. Interactions contribute only 0.33\% of the variance. These results indicate that the predicted job duration is relatively insensitive to the tested parameter variations, with most of the observed variation attributable to the parameter for part B.

\subsubsection{Simulation time cost reduction}\label{Simulation time cost reduction}

\begin{figure}[htbp]
    \centering
    \begin{subfigure}[t]{0.48\linewidth}
        \centering
        \includegraphics[width=\linewidth]
        {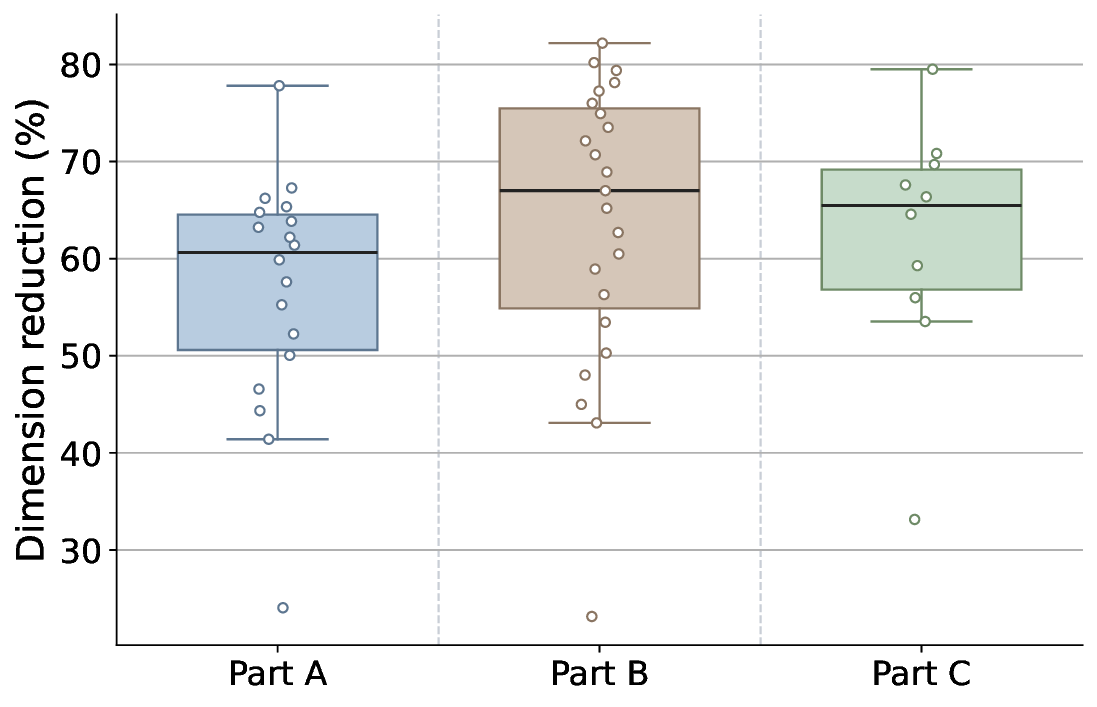}
        \caption{Model dimension reduction.}
        \label{fig:dr_boxplots}
    \end{subfigure}
    \hfill
    \begin{subfigure}[t]{0.48\linewidth}
        \centering
        \includegraphics[width=\linewidth]
        {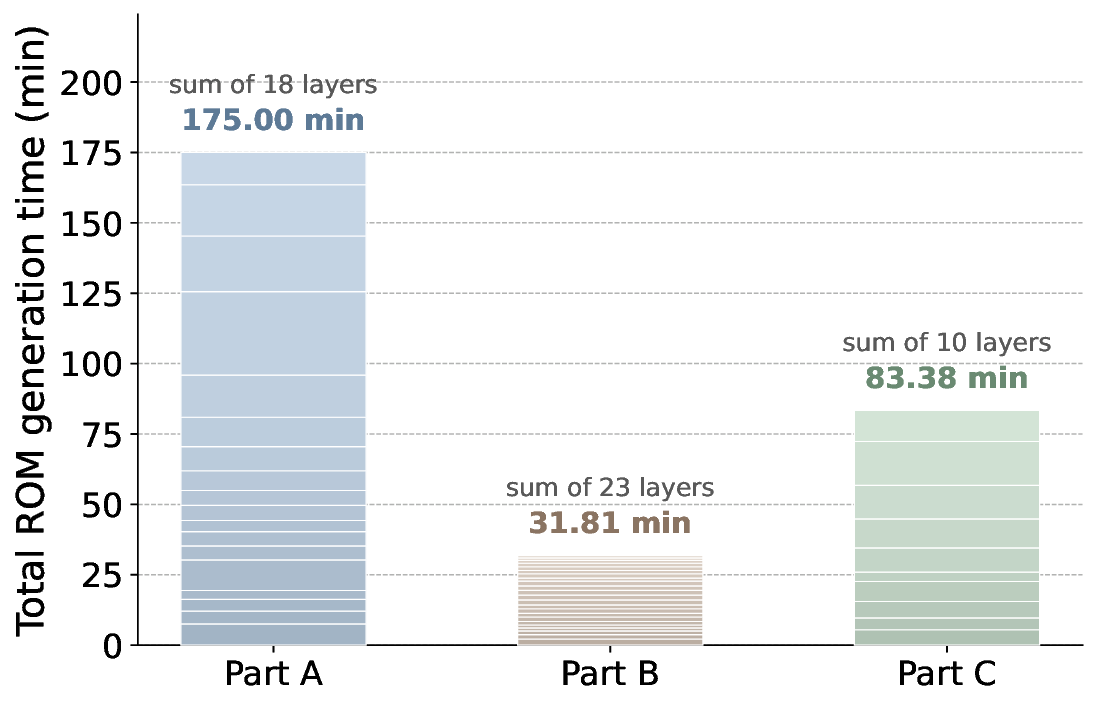}
        \caption{ROM generation time.}
        \label{fig:ROM_gentime}
    \end{subfigure}

    \caption{BT model reduction: dimension reduction percentage and ROM generation time.}
    \label{fig:dimension_reduction}
\end{figure}

All computations reported hereafter are performed on a workstation with an Intel Core i9-14900K processor (up to 6.0~GHz) and 128~GB of RAM, with simulations evaluated under both serial and four-parallel execution. Complete FOM simulations of all layers require 98.98, 25.24, and 9.32~$\mathrm{min}$ for parts $A$, $B$, and $C$, respectively, corresponding to $0.27$, $0.11$, and $0.17$ times their measured production durations. The simulations therefore run at $3.72$, $8.75$, and $5.98$ times real time, respectively. Although single-part FOM simulations are computationally feasible, evaluating a number of candidate multi-part jobs imposes a substantial cumulative computational burden on the offline scheduler. The ROM reduces repeated evaluation costs while preserving production-time accuracy by retaining 99\% of the summed HSVs through BT. 
\begin{figure}[htbp]
    \centering

        \includegraphics[width=\linewidth]
        {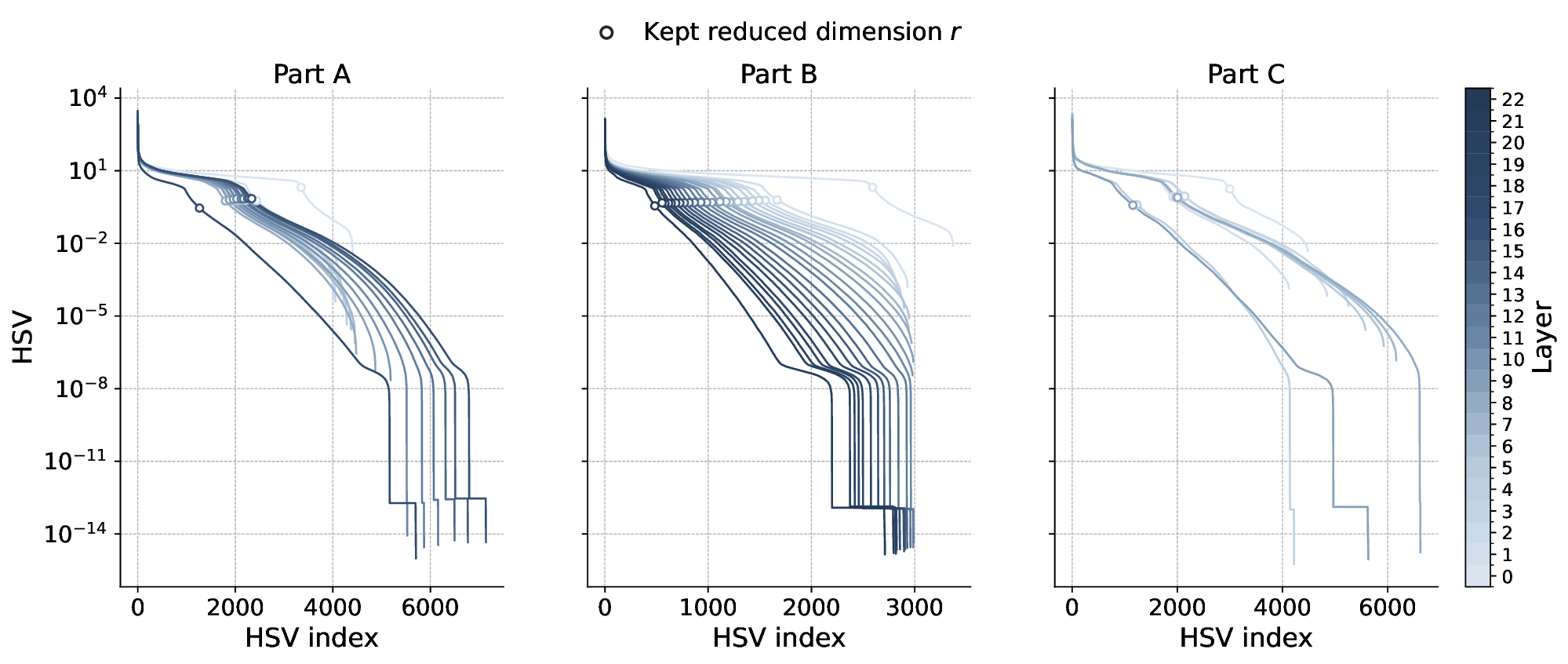}
        \caption{HSV decay.}
        \label{fig:hsv_decay}

\end{figure}
\begin{table}[htbp]
    \centering
    \caption{A priori balanced-truncation error bounds $\varepsilon_{\mathrm{BT}}(r)$
($\mathrm{K/W}$) at the retained order $r$ 
for each layer domain.}
    \label{tab:bt_apriori_error_bounds}

    \small
    \setlength{\tabcolsep}{3pt}
    \renewcommand{\arraystretch}{1.15}

    \begin{tabular}{@{}l*{12}{r}@{}}
        \toprule
        Layer & 0 & 1 & 2 & 3 & 4 & 5
              & 6 & 7 & 8 & 9 & 10 & 11 \\
        \midrule
        Part A & 633.41 & 370.14 & 353.90 & 353.73
               & 352.31 & 335.92 & 321.96 & 315.17
               & 304.93 & 339.63 & 365.76 & 387.90 \\
        Part B & 476.67 & 271.82 & 248.76 & 238.80
               & 226.61 & 213.39 & 204.40 & 191.18
               & 187.58 & 178.83 & 165.74 & 158.00 \\
        Part C & 670.09 & 455.13 & 542.89 & 559.49
               & 208.77 & 506.42 & 507.37 & 512.32
               & 514.40 & 196.40 & --- & --- \\
        \midrule
        \addlinespace[4pt]
        Layer & 12 & 13 & 14 & 15 & 16 & 17
              & 18 & 19 & 20 & 21 & 22 & \\
        \midrule
        Part A & 400.66 & 419.00 & 441.27 & 447.01
               & 455.50 & 156.77 & --- & --- & ---
               & --- & --- & \\
        Part B & 150.14 & 140.70 & 132.03 & 125.12
               & 118.17 & 111.16 & 103.69 & 101.44
               & 95.30 & 95.04 & 70.51 & \\
        Part C & --- & --- & --- & --- & --- & ---
               & --- & --- & --- & --- & --- & \\
        \bottomrule
    \end{tabular}
\end{table} Figure~\ref{fig:hsv_decay} shows their decay, and Table~\ref{tab:bt_apriori_error_bounds} reports the corresponding a priori error bounds $\varepsilon_{\mathrm{BT}}(r)=2\sum_{i=r+1}^{n}\sigma_i$, ranging from approximately 70 to 670 $\mathrm{K/W}$. These bounds represent theoretical upper limits on the input–output error gain between the FOM and ROM. This criterion yields model-dimension reductions of 24.05–77.81\% for part $A$, 23.15–82.19\% for part $B$, and 33.15–79.51\% for part $C$, as shown in Figure~\ref{fig:dr_boxplots}, with mean reductions of 56.86\%, 63.78\%, and 62.05\%, respectively. The smallest reductions occur exclusively in the first-layer domains; all subsequent domains respectively achieve reductions of at least 41.40\%, 43.09\%, and 53.53\% for parts $A$, $B$, and $C$. This first-layer limitation reflects the need to accurately reproduce temperatures at all top- and bottom-surface nodes within a single finely meshed layer, leaving less scope for dimension reduction. Generating the ROMs respectively requires an additional 175.00, 31.81, and 83.38 $\mathrm{min}$ for parts $A$, $B$, and $C$, as shown in Figure~\ref{fig:ROM_gentime}. This preprocessing cost is incurred only once, as the resulting projection bases and reduced models are reused in subsequent job simulations. Once generated, the ROMs reduce single-part simulation times, with greater computational savings for larger systems and simulations requiring more time steps, as summarized in Table~\ref{tab:simulation_times}. Dividing the generation cost by the time saved per single-part simulation gives break-even points of 2.64, 2.18, and 20.79 runs, respectively. Thus, the ROMs for parts $A$ and $B$ recover their preprocessing costs after three runs, whereas part $C$ requires 21 runs, making its computational benefit limited unless many repeated simulations are needed.

\begin{table}[htbp]
\centering
\caption{Single-part simulation times and computational savings achieved by the ROM.}
\label{tab:simulation_times}
\begin{tabular}{lrrr}
\hline
Part & FOM time (min) & ROM time (min) & Time reduction (\%) \\
\hline
$A$ & 98.98 & 32.66 & 67.00 \\
$B$ & 25.24 & 10.68 & 57.69 \\
$C$ &  9.32 &  5.31 & 43.03 \\
\hline
\end{tabular}
\end{table}

\begin{figure}[htbp]
  \centering
  \begin{subfigure}[b]{0.73\textwidth}
    \centering
    \includegraphics[width=\linewidth]{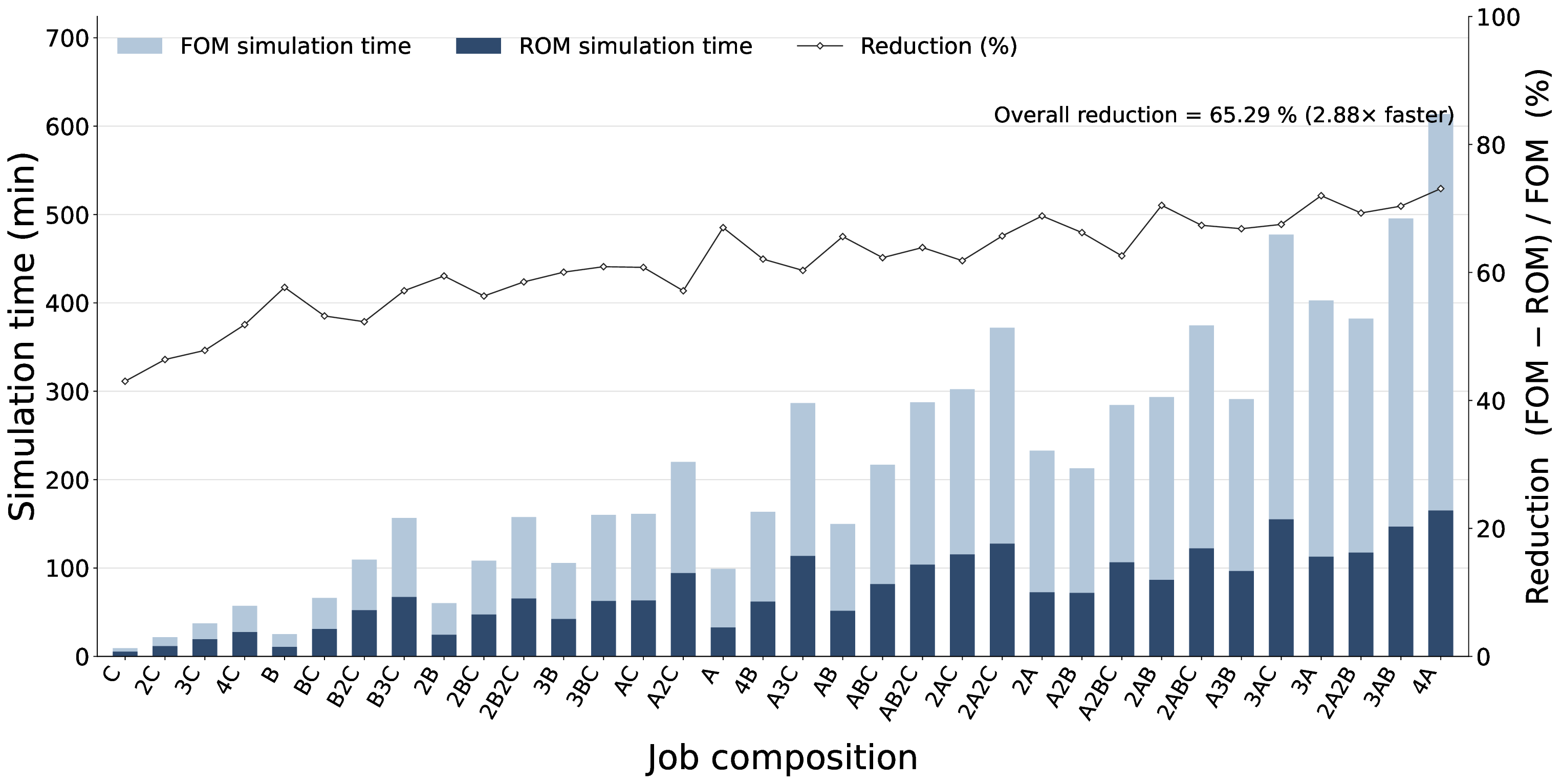}
    \caption{Serial simulation times and per-job computational savings.}
    \label{fig:sim-time-jobs}
  \end{subfigure}
  \hfill
  \begin{subfigure}[b]{0.24\textwidth}
    \centering
    \includegraphics[width=\linewidth]{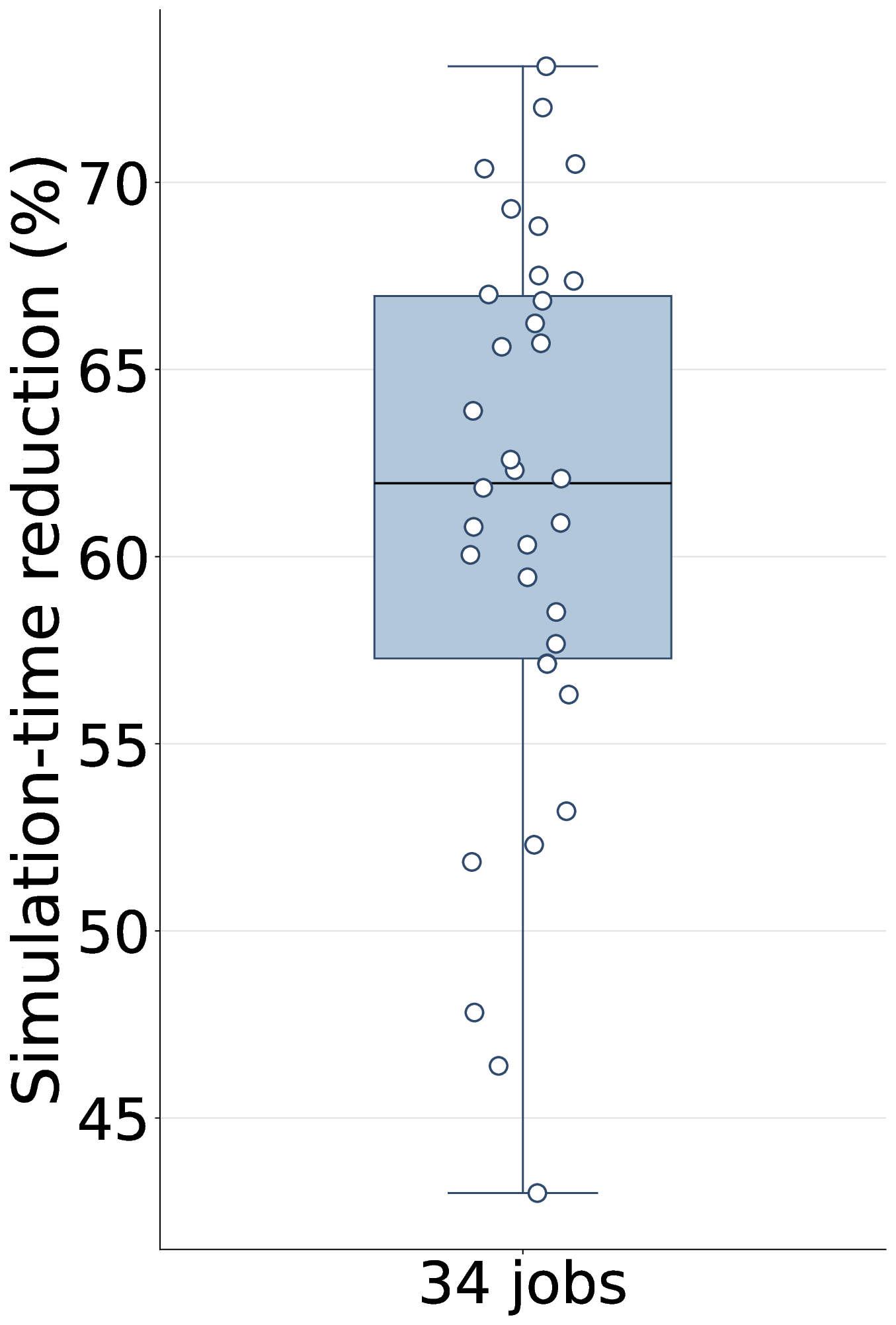}
    \caption{Distribution of serial simulation-time reductions.}
    \label{fig:sim-time-reduction}
  \end{subfigure}

  \medskip

  \begin{subfigure}[b]{0.73\textwidth}
    \centering
    \includegraphics[width=\linewidth]{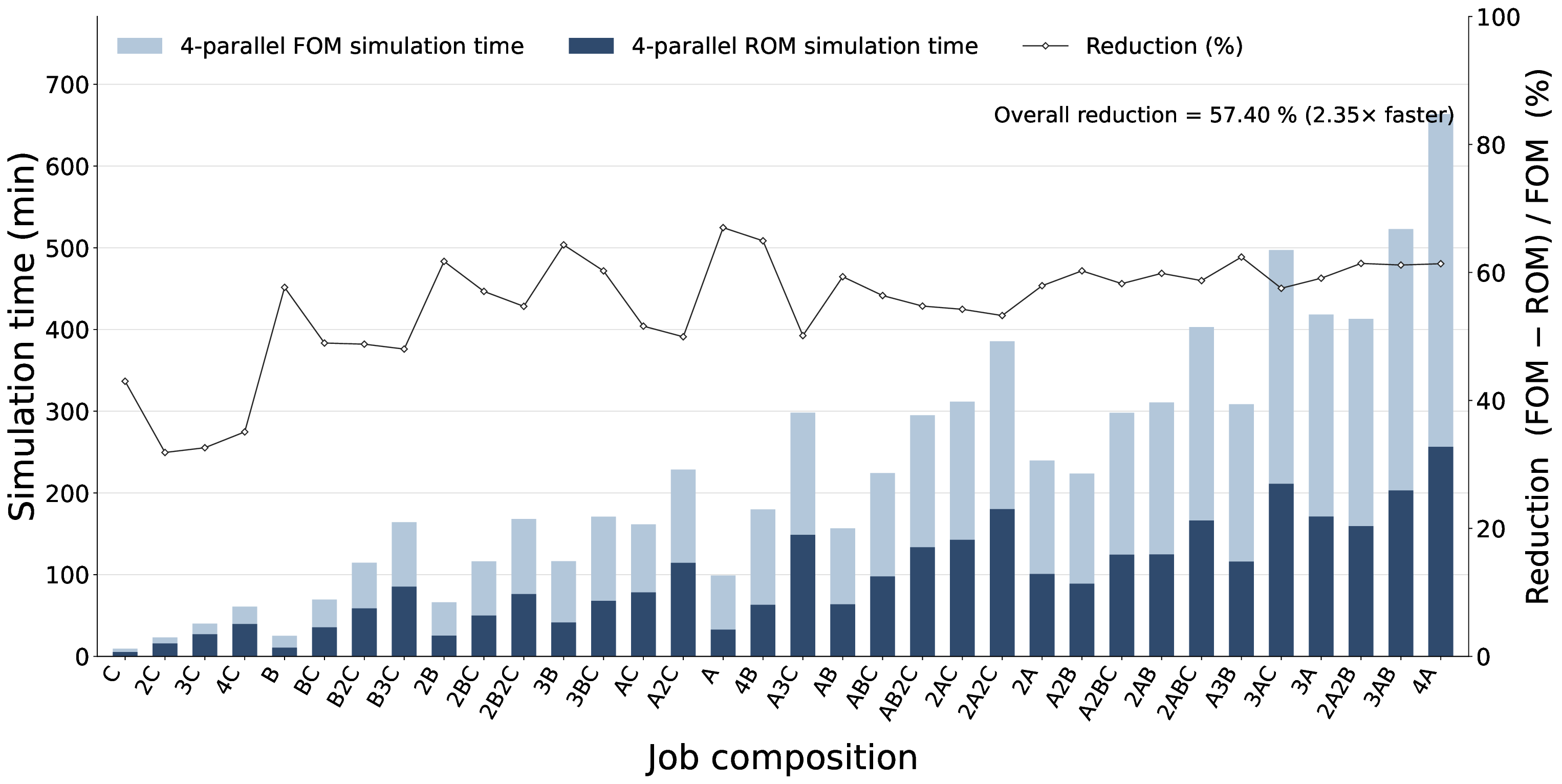}
    \caption{4-parallel simulation times and per-job computational savings.}
    \label{fig:sim-time-c}
  \end{subfigure}
  \hfill
  \begin{subfigure}[b]{0.24\textwidth}
    \centering
    \includegraphics[width=\linewidth]{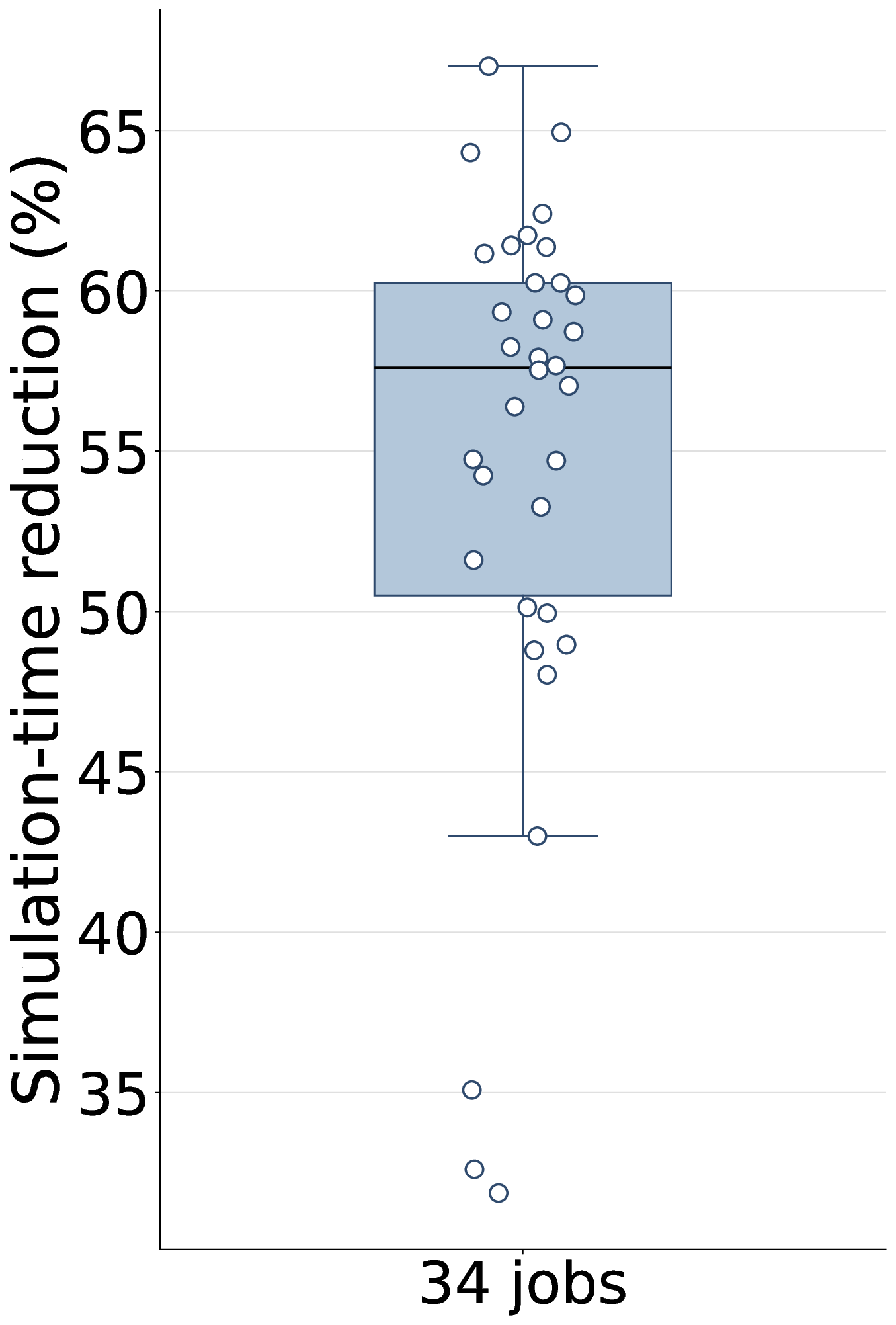}
    \caption{Distribution of 4-parallel simulation-time reductions.}
    \label{fig:sim-time-d}
  \end{subfigure}

\caption{ROM and FOM simulation times under serial and 4-parallel computation: (a, c) per-job simulation times and percentage reductions; (b, d) distributions of the corresponding reductions.}
  \label{fig:sim-time}
\end{figure}

The computational benefit of the ROM increases as more candidate jobs are evaluated, allowing its one-time generation cost to be amortized across repeated simulations. Figure~\ref{fig:sim-time} compares FOM and ROM simulation times for all 34 possible job compositions under both serial and four-parallel execution. In serial execution, per-job computation-time reductions range from 43.00\% to 73.10\%, with a median of 61.96\%. Across the complete candidate set, the ROM reduces total simulation time by 65.29\%, corresponding to a $2.88$-fold speedup. Under four-parallel execution, per-job reductions range from 31.87\% to 67.00\%, with a median of 57.60\%, while the overall reduction is 57.40\%, equivalent to a $2.35$-fold speedup. Including the one-time ROM-generation cost, the overall reductions remain 61.37\% and 53.67\% for serial and four-parallel execution, respectively, corresponding to speedups of $2.59$ and $2.16$. Although parallel execution reduces the relative speedup achieved by the ROM, the substantial computational savings under both execution settings demonstrate its effectiveness across different computational configurations. The ROM therefore delivers substantial computational savings in candidate-job evaluation, even after accounting for preprocessing, while maintaining close agreement with the FOM’s production-time predictions. The ROM’s combination of accuracy and computational efficiency is most valuable when scaling thermal evaluation to larger candidate sets or repeated offline scheduling optimizations, where accumulated simulation savings increasingly outweigh the one-time model-generation cost. 

\newpage

\subsubsection{Job formation results} \label{Job formation results}

\begin{figure}[htbp]
  \centering
  \begin{subfigure}[b]{0.59\textwidth}
    \centering
        \includegraphics[
        width=\textwidth,
        height=\textheight,
        keepaspectratio
    ]{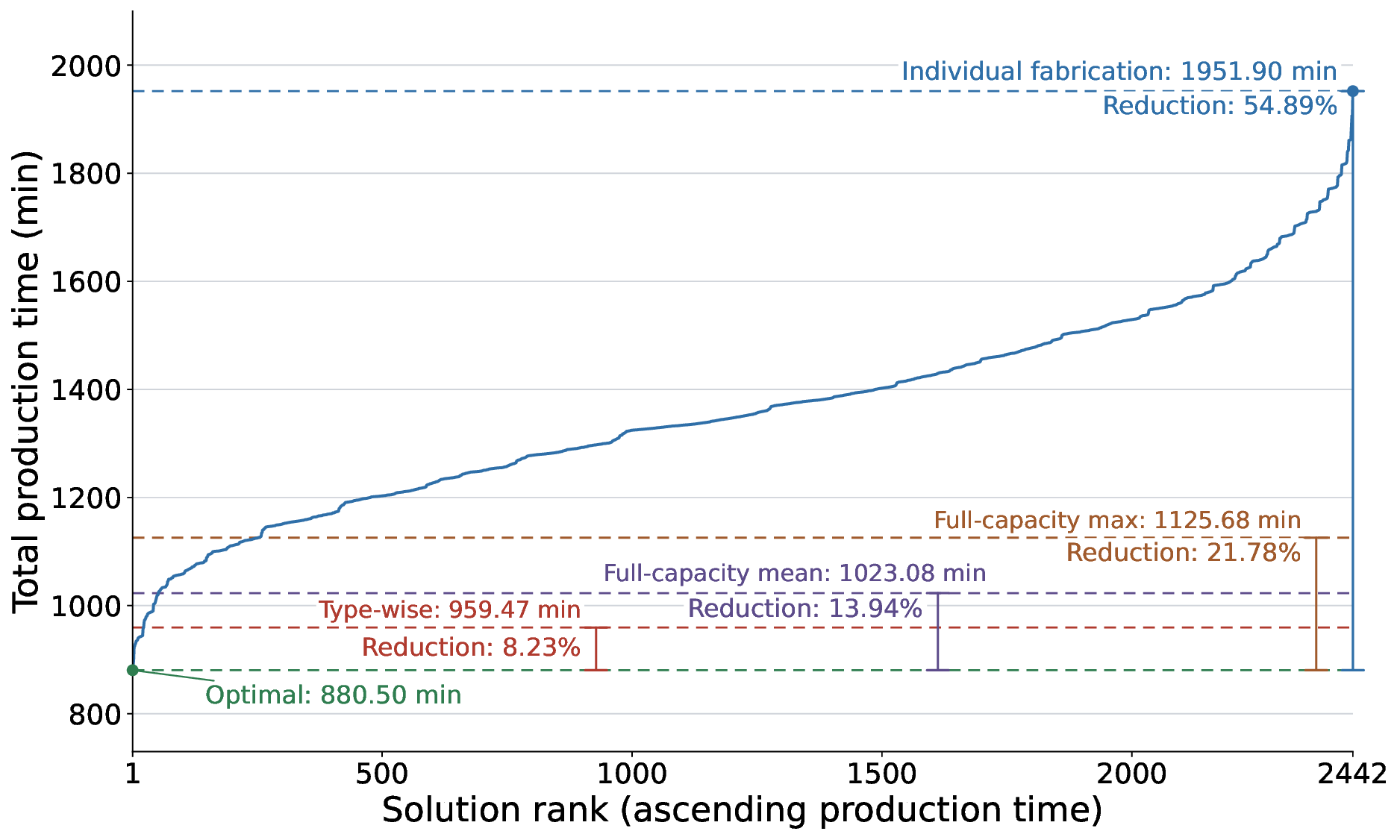}
    \caption{Ranked production times across all feasible groupings.}
    \label{fig:sorted_plot}
  \end{subfigure}
  \hfill
  \begin{subfigure}[b]{0.39\textwidth}
    \centering
  \includegraphics[
        width=\textwidth,
        keepaspectratio
    ]{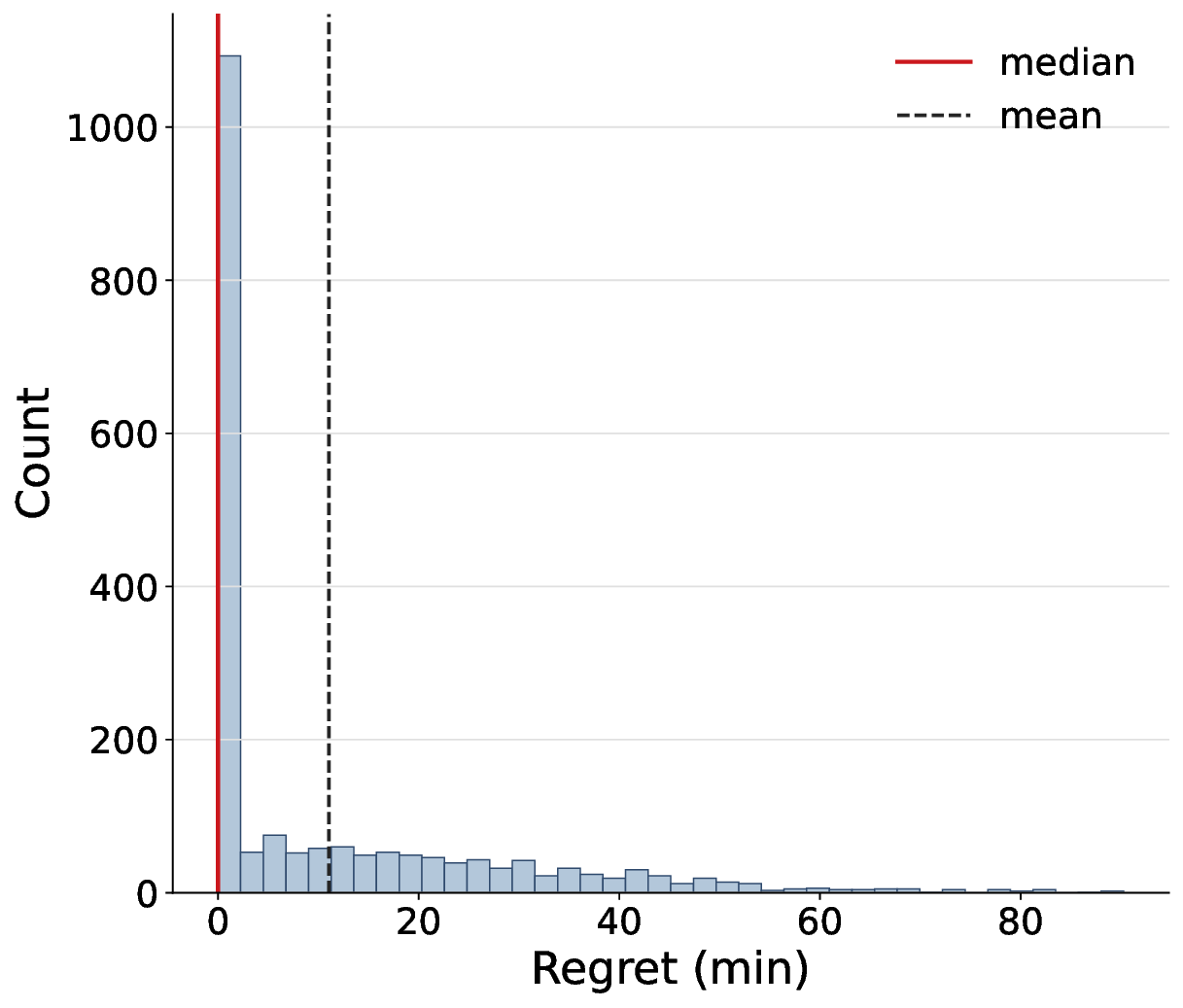}
    \caption{Regret across 2000 Monte Carlo runs.}
    \label{fig:set_partition_regret_mc}
  \end{subfigure}
  \caption{Offline WAAM batching performance and robustness.}
  \label{fig:offline_planning_and_sufficient_test}
\end{figure}

The production order in Table~\ref{tab:production_order_toolpath} represents a low-volume, high-mix WAAM scenario comprising 12 parts: two of type $A$, four of type $B$, and six of type $C$. The optimal batching solution organizes these parts into three jobs: $\{A_1,A_2,B_1,C_1\}$, $\{B_1,B_2,B_3,C_1\}$, and $\{C_1,C_2,C_3,C_4\}$. As shown in Figure~\ref{fig:sorted_plot}, this solution reduces the predicted total production time from 1952~$\mathrm{min}$ for individual fabrication to 881~$\mathrm{min}$, yielding a saving of 1071~$\mathrm{min}$ and a reduction of 54.9\%. Experimentally, the three batched jobs require 897~$\mathrm{min}$ in total. Compared with an individual-fabrication baseline of 1954~$\mathrm{min}$, estimated by scaling the measured single-part times in Table~\ref{tab:single_part_times} to the order quantities, this represents a reduction of 54.1\%. The close agreement between the predicted and experimentally derived reductions supports the substantial productivity benefit of the offline scheduler. To distinguish the benefit of batching from that of optimizing job composition, Figure~\ref{fig:sorted_plot} also compares practical batching baselines. Type-wise batching into $\{A_1,A_2\}$, $\{B_1,B_2,B_3,B_4\}$, $\{C_1,C_2,C_3,C_4\}$, and $\{C_5,C_6\}$ requires 959.47~$\mathrm{min}$, while the 15 full-capacity grouping strategies average 1023.08~$\mathrm{min}$, with a worst case of 1126~$\mathrm{min}$. Type-wise batching and the full-capacity average therefore reduce production time by 50.8\% and 47.6\%, respectively, relative to individual fabrication, capturing approximately 87–93\% of the savings achieved by the optimum. Optimizing job composition provides additional reductions of 8.2\% relative to type-wise batching and 13.9\% relative to the full-capacity average. Thus, batching delivers most of the productivity gain, while selecting thermally complementary parts provides further savings beyond simply filling jobs to capacity. Detailed Gantt charts for the three optimal jobs are provided in Section~\ref{Schedule plots for optimal jobs} in the Supplementary Material.

 To assess how uncertainty in predicted job durations affects offline batching decisions, we use the ROM predictions as nominal job costs and generate alternative cost scenarios from experimentally observed prediction errors. The relative error, defined as $e=(\ell_{\mathrm{sim}}-\ell_{\mathrm{true}})/\ell_{\mathrm{true}}$, is estimated by comparing simulated and measured durations for five jobs, including two calibration jobs and three jobs from the offline batching experiments. A normal distribution $e\sim\mathcal{N}(\hat{\mu},\hat{\sigma}^2)$ is fitted to these relative errors, with $\hat{\mu}=-0.0297$ and $\hat{\sigma}=0.0378$. For each of the $N=2000$ Monte Carlo runs, a set of job durations is generated using $\ell_{\mathrm{true}}=\ell_{\mathrm{sim}}/(1+e)$. We then evaluate the partition selected using the nominal ROM costs and re-solve the exact-cover set-partitioning problem under the same sampled durations. We define regret as the difference in order completion time between the ROM-selected partition and the optimal partition for that scenario. Across the 2000 scenarios, the nominal ROM costs closely preserve the ranking of candidate jobs by sampled duration. Spearman’s $\rho$ averages 0.987 (range 0.966–0.997), and Kendall’s $\tau$ averages 0.932 (range 0.867–0.977). At the order level, the ROM-selected partition achieves the minimum order completion time in 51.55\% of scenarios, yielding a median regret of zero. In the remaining 48.45\% of scenarios, the order completion time for the selected partition exceeds the scenario minimum by an average of 22.81~min, with a maximum regret of 90.26~min. As shown by the regret distribution in Figure~\ref{fig:set_partition_regret_mc}, the offline plan is robust in terms of order completion time under the assumed error distribution, with a mean regret of 11.05~min (standard deviation of 16.68~min), even though the optimal grouping changes in nearly half of the scenarios. While these results suggest that offline batching is relatively robust to prediction uncertainty, the analysis is based on only five measured jobs, including two calibration jobs. Moreover, the assumed independent error distribution neglects potential correlations and the observed dependence of prediction errors on part $C$ content. The findings therefore provide preliminary evidence of scheduling robustness under the assumed uncertainty model rather than a comprehensive assessment.

\begin{figure}[htbp]
    \centering
    \includegraphics[
        width=\textwidth,
        height=\textheight,
        keepaspectratio
    ]{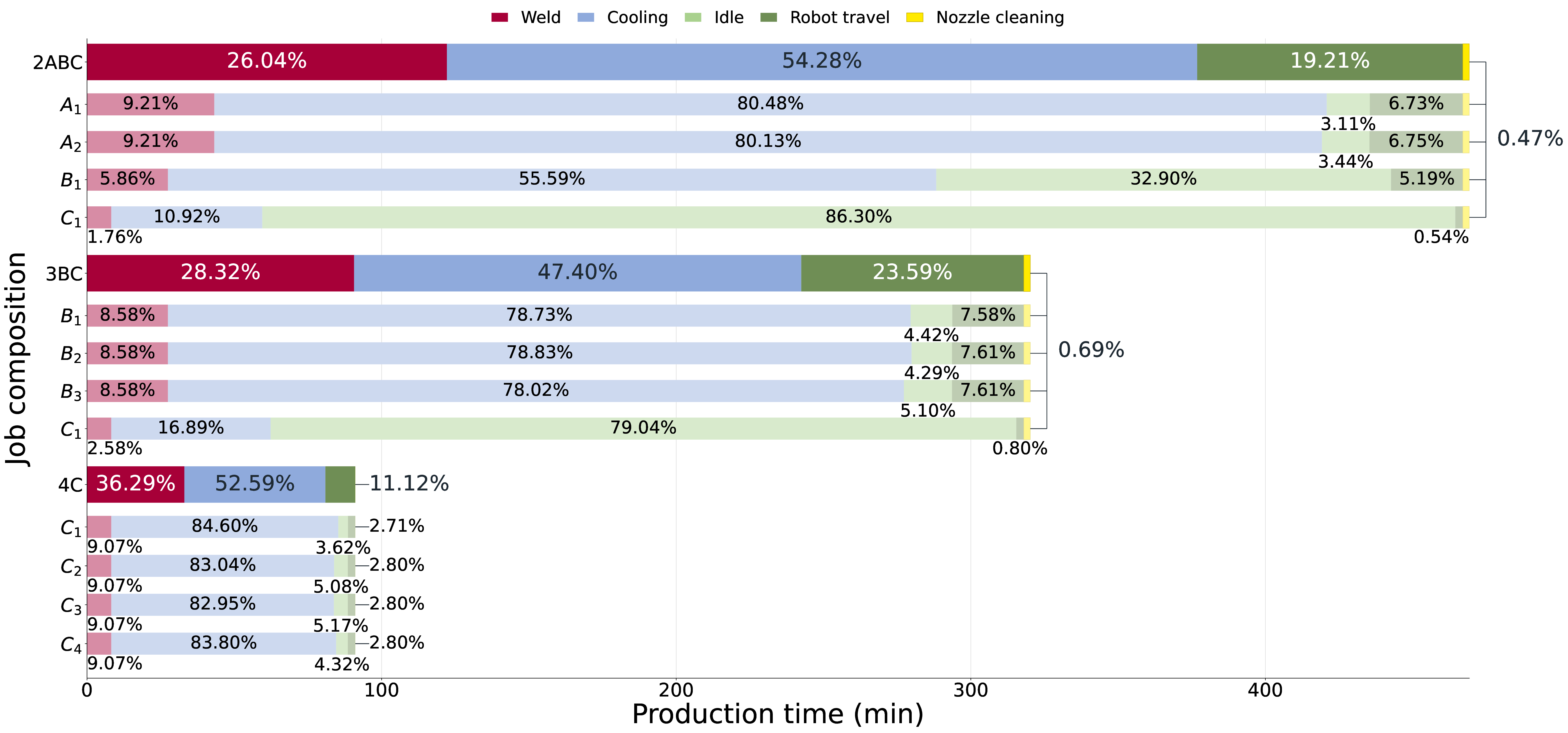}
    \caption{Activity time shares at job and part levels.}
    \label{fig:activity_time_share}
\end{figure}

\begin{figure}[htbp]
  \centering
  \begin{subfigure}[b]{0.49\textwidth}
    \centering
    \includegraphics[width=\linewidth]{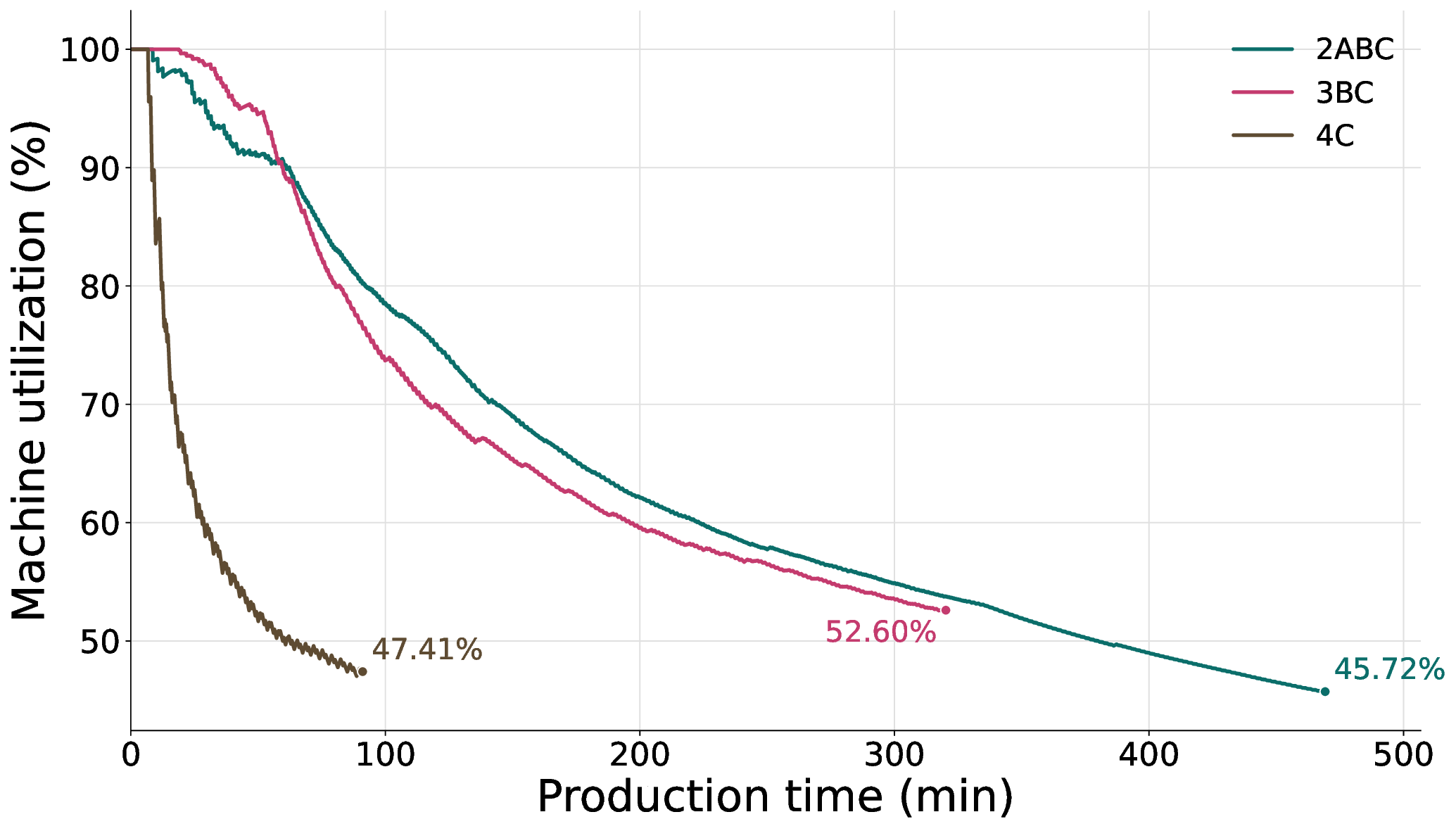}
    \caption{Machine utilization.}
    \label{fig:machine_utilization}
  \end{subfigure}
  \hfill
  \begin{subfigure}[b]{0.49\textwidth}
    \centering
    \includegraphics[width=\linewidth]{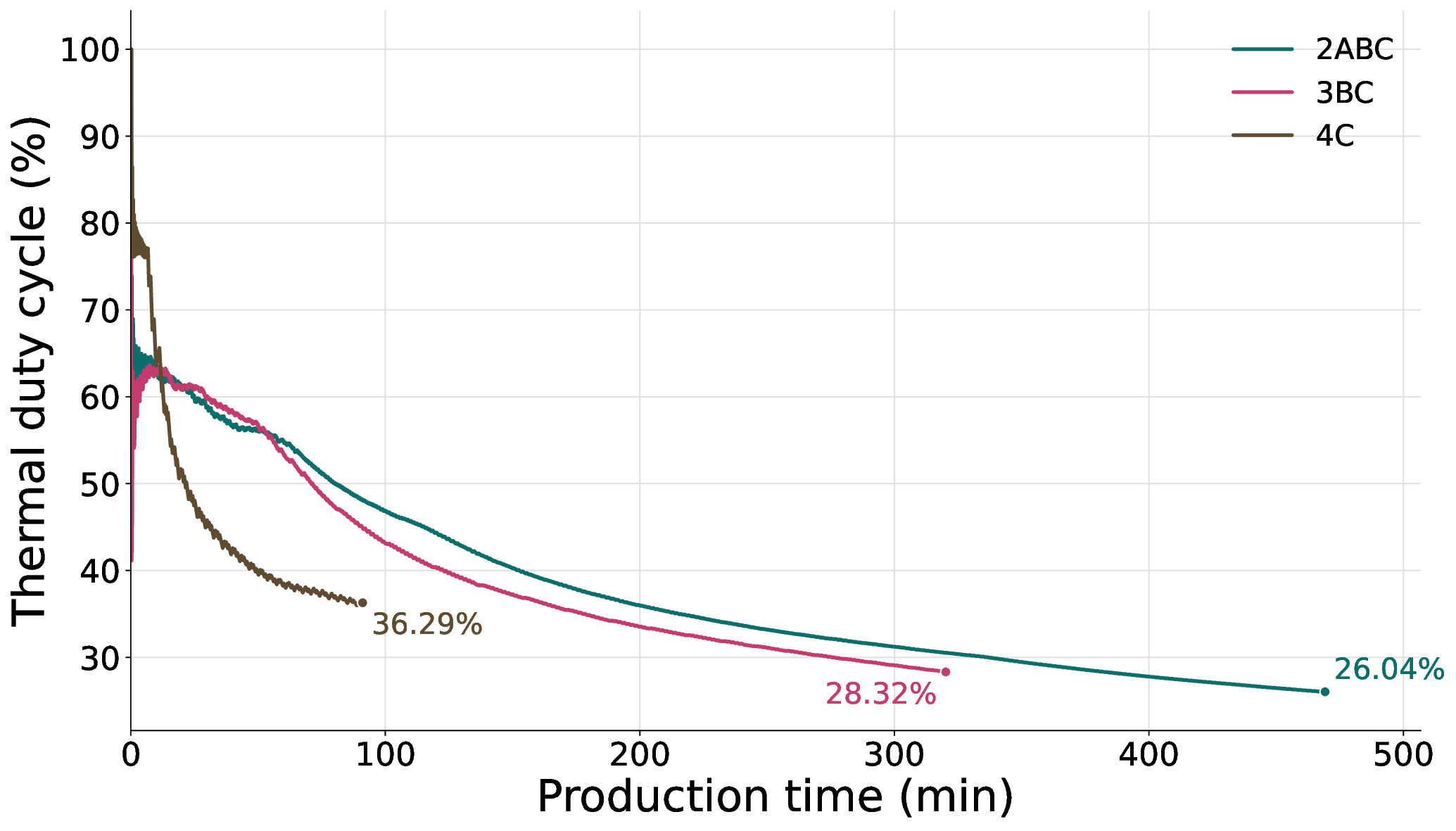}
    \caption{Thermal duty cycle.}
    \label{fig:thermal_duty_cycle}
  \end{subfigure}
  \caption{Machine utilization and thermal duty cycle across the selected jobs.}
  \label{fig:utilization_duty_cycle}
\end{figure}

Machine utilization and activity time shares are further examined for the three optimal jobs. Figure~\ref{fig:activity_time_share} presents the activity breakdown at both job and part levels, while Figure~\ref{fig:utilization_duty_cycle} shows how cumulative machine utilization and thermal duty cycle evolve throughout each job. For the selected jobs, overall machine utilization reaches 45.72\%, 52.60\%, and 47.41\%, respectively. Welding accounts for 56.96\%, 53.84\%, and 76.55\% of this utilized time, yielding thermal duty cycles of 26.04\%, 28.32\%, and 36.29\%. Welding and robot travel times are comparable for parts $A$ and $B$, whereas part $C$ has longer honeycomb deposition tracks and fewer transitions between tracks, resulting in a smaller travel-time share. Alternating welding and travel therefore produces more pronounced fluctuations in the cumulative thermal duty cycle early in a job, as shown in Figure~\ref{fig:thermal_duty_cycle}. As the elapsed job time increases, these fluctuations diminish. Using the single-part results in Table~\ref{tab:single_part_times} as a baseline, each batched job is compared with sequential fabrication of the same parts, with baseline utilization and thermal duty cycle weighted by the corresponding single-part durations. Batching increases machine utilization by a factor of 2.19–2.44 and thermal duty cycle by a factor of 2.05–2.45. These gains show that, within the four-part capacity limit, coordinated deposition more than doubles both productive machine use and the arc-on share of production time by turning one part’s cooling interval into an opportunity to deposit material on another.

\begin{figure}[htbp]
  \centering
  \begin{subfigure}[b]{0.49\textwidth}
    \centering
    \includegraphics[width=\linewidth]{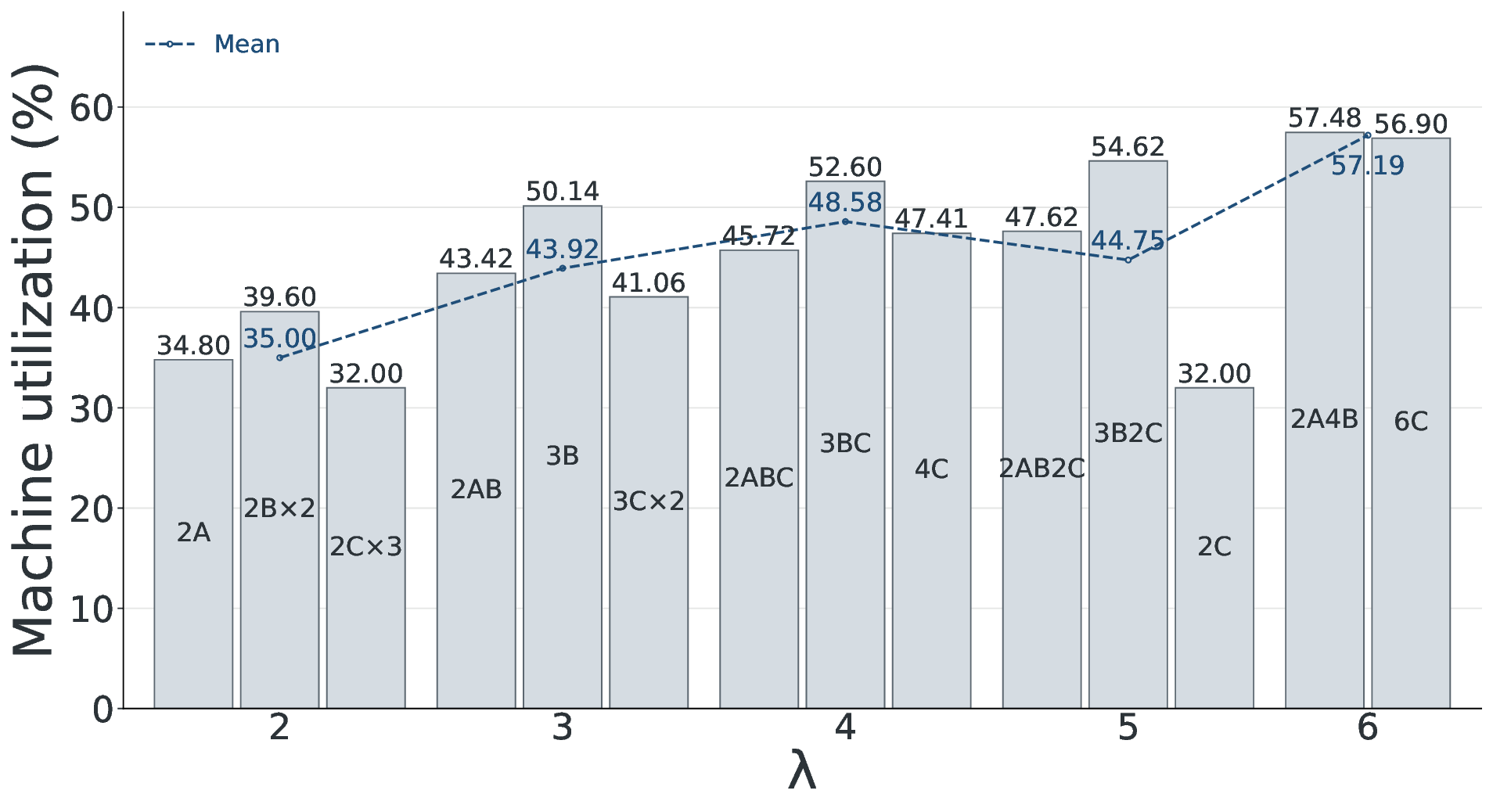}
    \caption{Machine utilization by job capacity.}
    \label{fig:machine_utilization_capacity}
  \end{subfigure}
  \hfill
  \begin{subfigure}[b]{0.49\textwidth}
    \centering
    \includegraphics[width=\linewidth]{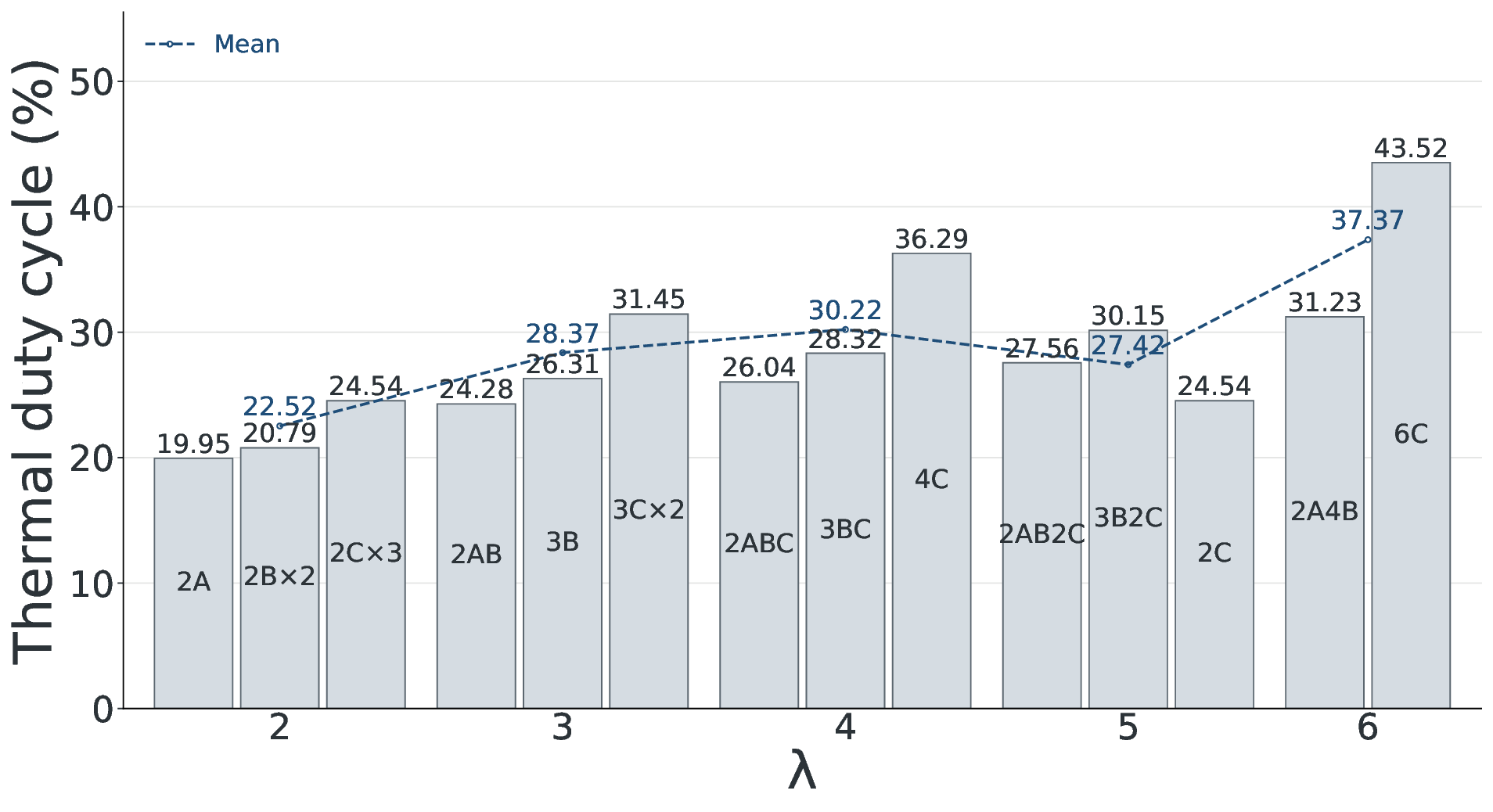}
    \caption{Thermal duty cycle by job capacity.}
    \label{fig:thermal_duty_cycle_capacity}
  \end{subfigure}
  \caption{Machine utilization and thermal duty cycle across job capacities $\lambda$ from 2 to 6.}
  \label{fig:utilization_duty_cycle_capacity}
\end{figure}  

The analysis is extended to job capacities ranging from $\lambda=2$ to $6$, as shown in Figure~\ref{fig:utilization_duty_cycle_capacity}. Across the jobs in the optimal batching solution at each capacity, mean machine utilization increases from 35.00\% to 57.19\%, while mean thermal duty cycle rises from 22.52\% to 37.37\%, demonstrating the potential of larger batches to use machine time more effectively. Both metrics exhibit an overall upward trend, interrupted at $\lambda=5$ because the optimal solution includes a two-part job whose low utilization and thermal duty cycle reduce the corresponding means. The maximum job-level machine utilization increases monotonically from 39.60\% to 57.48\%. Within the experimentally feasible range, increasing capacity from $\lambda=2$ to $3$ and subsequently to $4$ raises mean utilization by 8.92 and 4.66 percentage points, respectively. Thus, substantial gains are already achievable at moderate capacities, although further improvements remain possible beyond the four-part limit imposed by the experimental setup. For production systems that accommodate larger batches, the offline scheduler could support capacity selection by evaluating alternative capacity limits for a given production order and quantifying their benefits. This would allow batching capacity to be selected based on the expected performance gain, rather than assuming that the largest available capacity is always necessary.

\subsection{Online scheduler performance} \label{Online scheduler performance}
The online scheduler executes the three optimized jobs: $J_1=\{A_1,A_2,B_1,C_1\}$, $J_2=\{B_1,B_2,B_3,C_1\}$, and $J_3=\{C_1,C_2,C_3,C_4\}$. Table~\ref{tab:single_multi_part_geometry} compares the designed dimensions with those obtained from single-part and multi-part fabrication, with each job printed once without replication. \begin{table}[htbp]
    \centering
    \caption{Basic geometric check for the printed parts.}
    \label{tab:single_multi_part_geometry}
    \begin{tabular}{@{}clccc@{}}
        \toprule
        Part & Geometric feature & Design (mm)
             & Single-part (mm) & Multi-part (mm) \\
        \midrule
        A & Top surface
          & $50.40 \times 50.40$
          & $56.42 \times 56.49$
          & $(58.10 \pm 0.64) \times (57.42 \pm 0.31)$ \\
          & Middle cross section
          & $32.83 \times 50.40$
          & $42.99 \times 58.43$
          & $(42.54 \pm 0.35) \times (58.13 \pm 0.44)$ \\
          & Bottom surface
          & $50.40 \times 50.40$
          & $54.15 \times 58.73$
          & $(54.94 \pm 0.22) \times (58.23 \pm 0.34)$ \\
        \midrule
        B & Top surface diameter
          & $10.62$ & $19.61$ & $19.49 \pm 0.31$ \\
          & Height
          & $64.40$ & $84.05$ & $80.68 \pm 0.99$ \\
          & Bottom surface diameter
          & $50.00$ & $52.84$ & $55.38 \pm 0.43$ \\
        \midrule
        C & Side length
          & $25.00$ & $24.15$ & $24.89 \pm 1.41$ \\
          & Height
          & $28.00$ & $19.48$ & $21.30 \pm 1.68$ \\
        \bottomrule
    \end{tabular}
\end{table} The two fabrication modes produce broadly comparable dimensions, suggesting that batching does not introduce a substantial additional loss of geometric accuracy in the features examined. However, both modes exhibit notable deviations from the design, particularly in the top surface diameter and height of part B and the height of part C. These deviations indicate that satisfying the prescribed thermal constraints alone does not guarantee dimensional accuracy. Achieving dimensional accuracy also requires careful selection of process parameters and toolpath spacing to suit the dimensions and features being fabricated. It also shows the challenges of reproducing small features and thin-walled structures using WAAM. Table~\ref{tab:optimal_printed_jobs} presents the printed parts and measured production times. 
\begin{table}[htbp]
\centering
\caption{Production results for optimized jobs.}
\label{tab:optimal_printed_jobs}
\small
\setlength{\tabcolsep}{3pt}
\begin{tabular}{@{}cccccc@{}}
\toprule
Job & Printed parts &
\shortstack{Production time\\(min)} &
\shortstack{ROM prediction\\(min)} &
\shortstack{Error\\(min)} &
\shortstack{Relative error\\(\%)} \\
\midrule
$\{A_1,A_2,B_1,C_1\}$ &
\parbox[c]{4.5cm}{\centering\includegraphics[width=4.4cm]{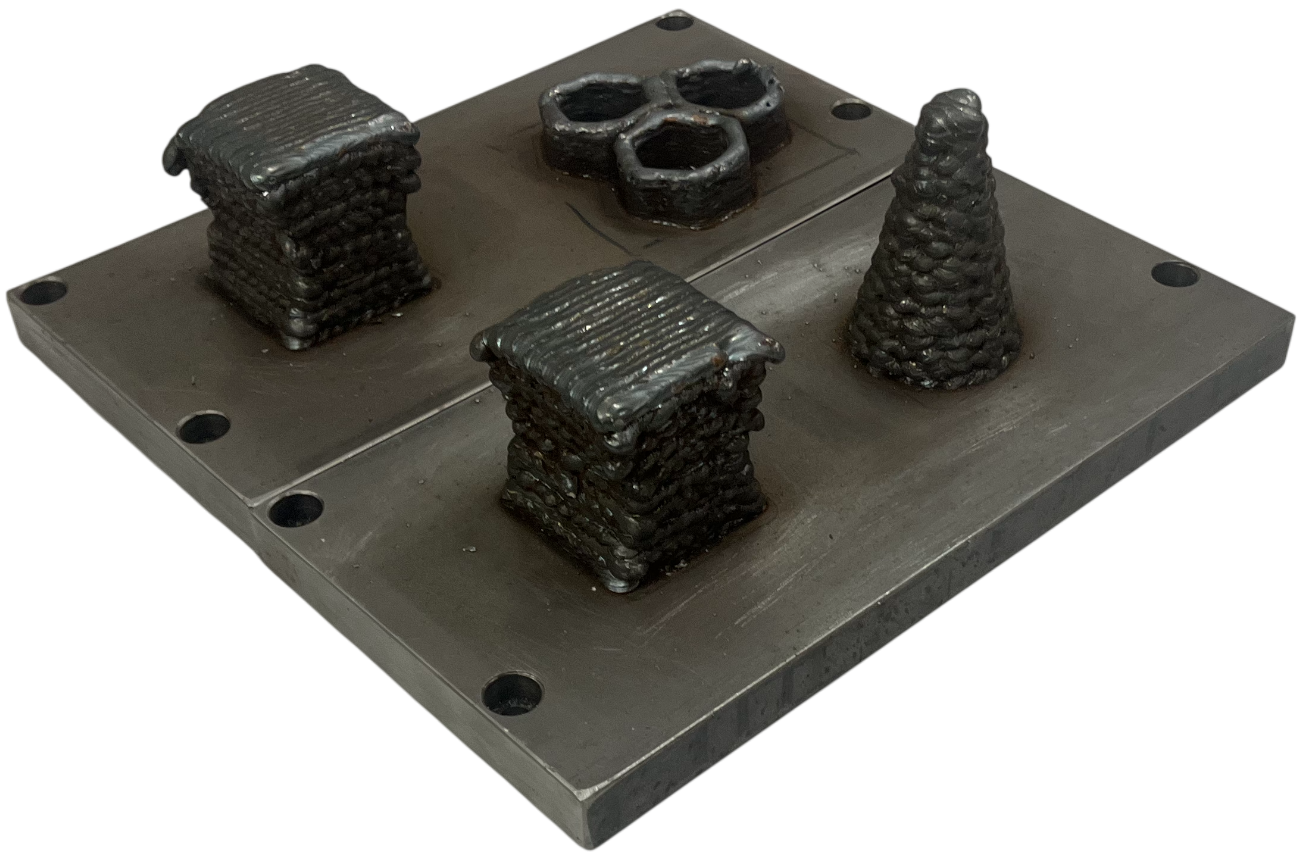}} &
467.70 & 469.22 & +1.52 & 0.32 \\

$\{B_1,B_2,B_3,C_1\}$ &
\parbox[c]{4.5cm}{\centering\includegraphics[width=4.4cm]{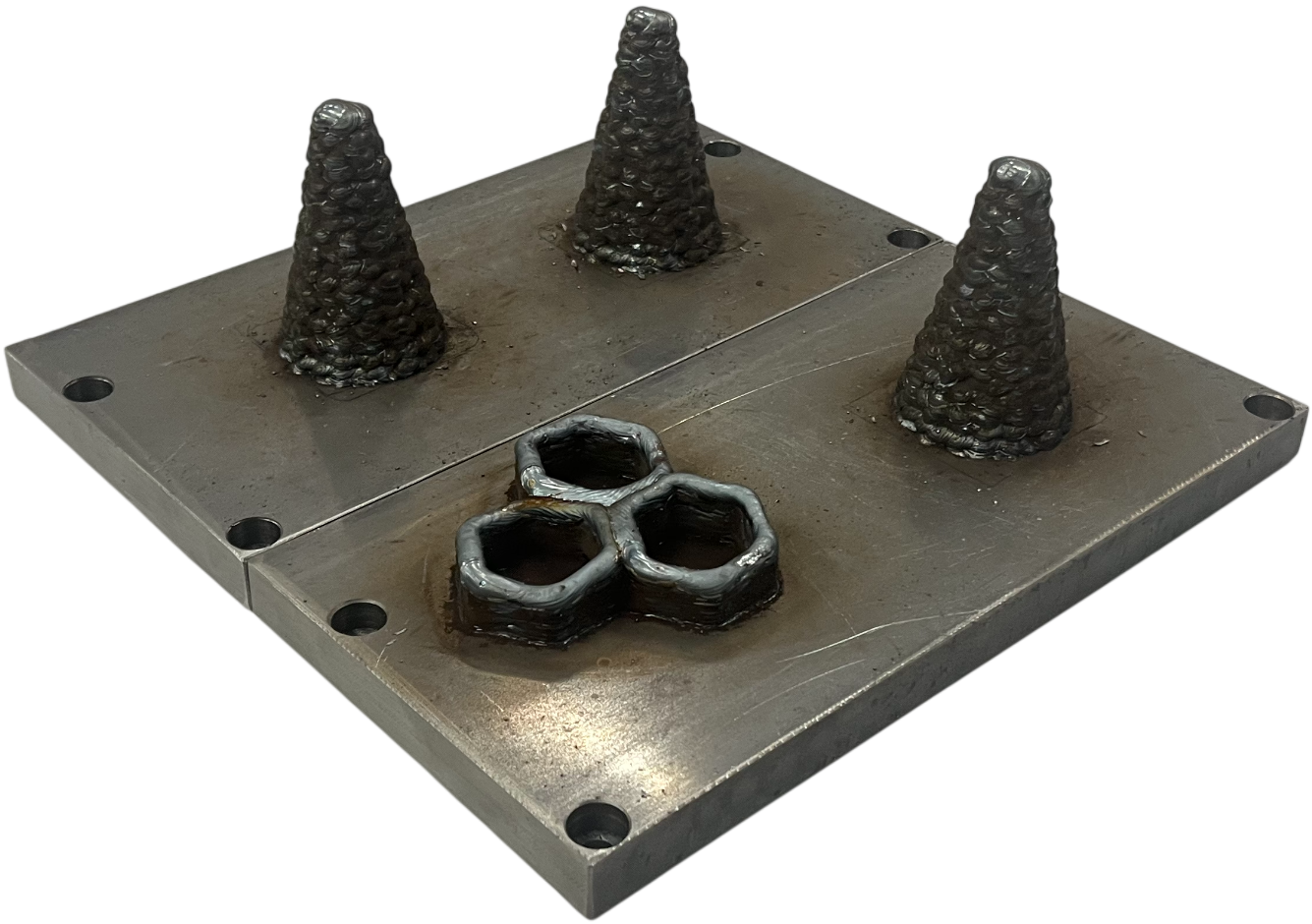}} &
328.92 & 320.20 & -8.72 & -2.65 \\

$\{C_1,C_2,C_3,C_4\}$ &
\parbox[c]{4.5cm}{\centering\includegraphics[width=4.4cm]{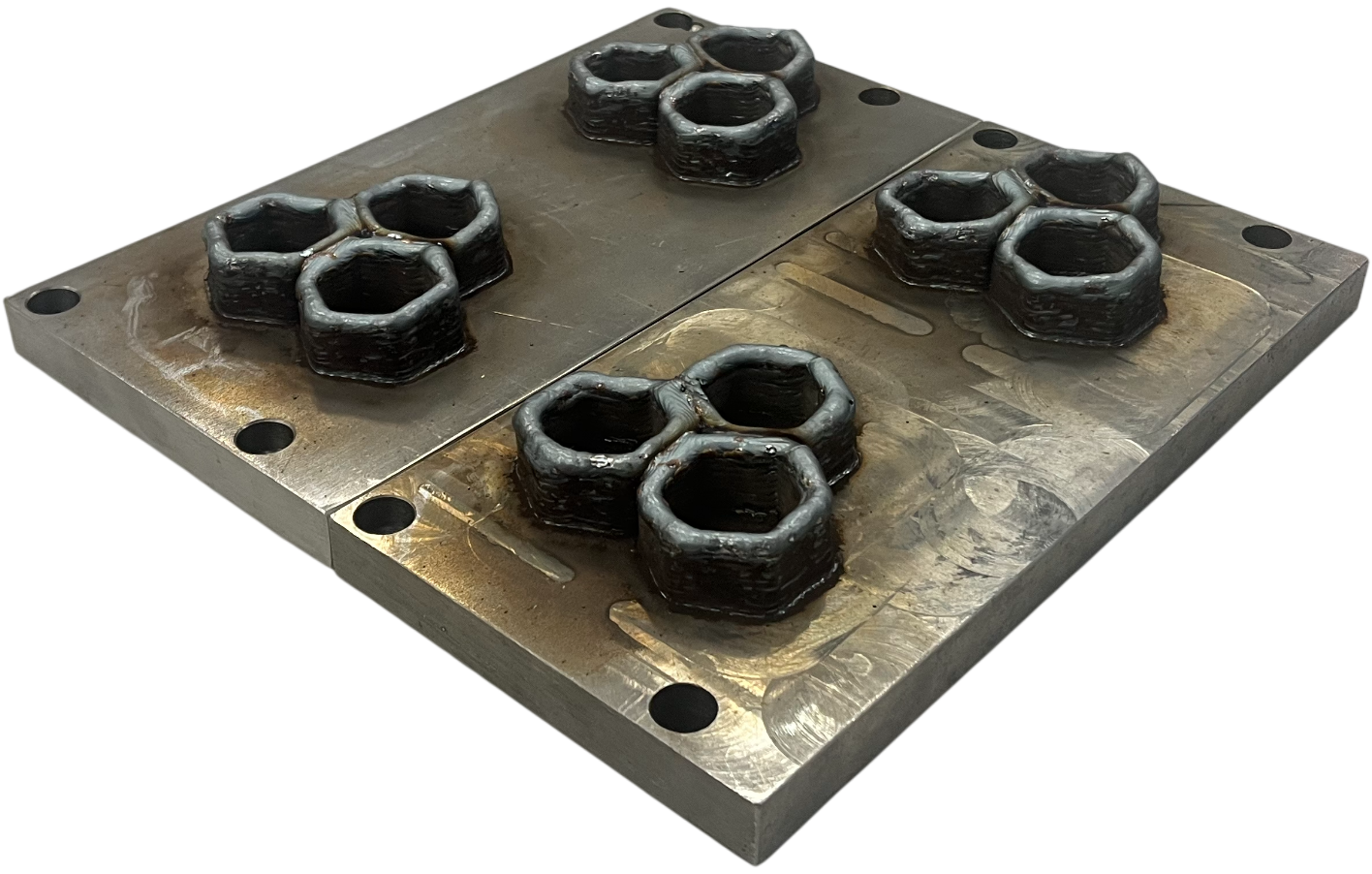}} &
100.47 & 91.08 & -9.39 & -9.35 \\
Order-total &
- &
897.09 & 880.50 & -16.59 & -1.85 \\
\bottomrule
\end{tabular}
\end{table}
The experimentally measured order completion time is 897.09 min, compared with the ROM prediction of 880.50 min, corresponding to an underestimation of 16.59 min. Across the three jobs, the mean absolute percentage error (MAPE) is 4.11\%, with a maximum absolute percentage error of 9.35\%. For $J_1$, the model slightly overestimates production time by 1.52 min (0.32\%). This close agreement is consistent with its similarity to the calibration jobs, differing from each by only one part. Prediction errors increase as the number of part $C$ honeycombs increases, suggesting two contributing factors. First, the developed thermal model is less accurate for part $C$ than the other parts, as shown in Figure~\ref{fig:signedrelativeFOMexp}. Second, part $C$'s relatively large substrate-contact area and thin-walled geometry may increase errors in the modeling of inter-part thermal interactions. Nevertheless, absolute relative errors remain below 10\% across all three jobs, supporting the ROM’s use in estimating production times for offline scheduling.
 
\begin{figure}[htbp]
    \centering

    \begin{subfigure}[b]{0.49\textwidth}
        \centering
        \includegraphics[width=\linewidth]
            {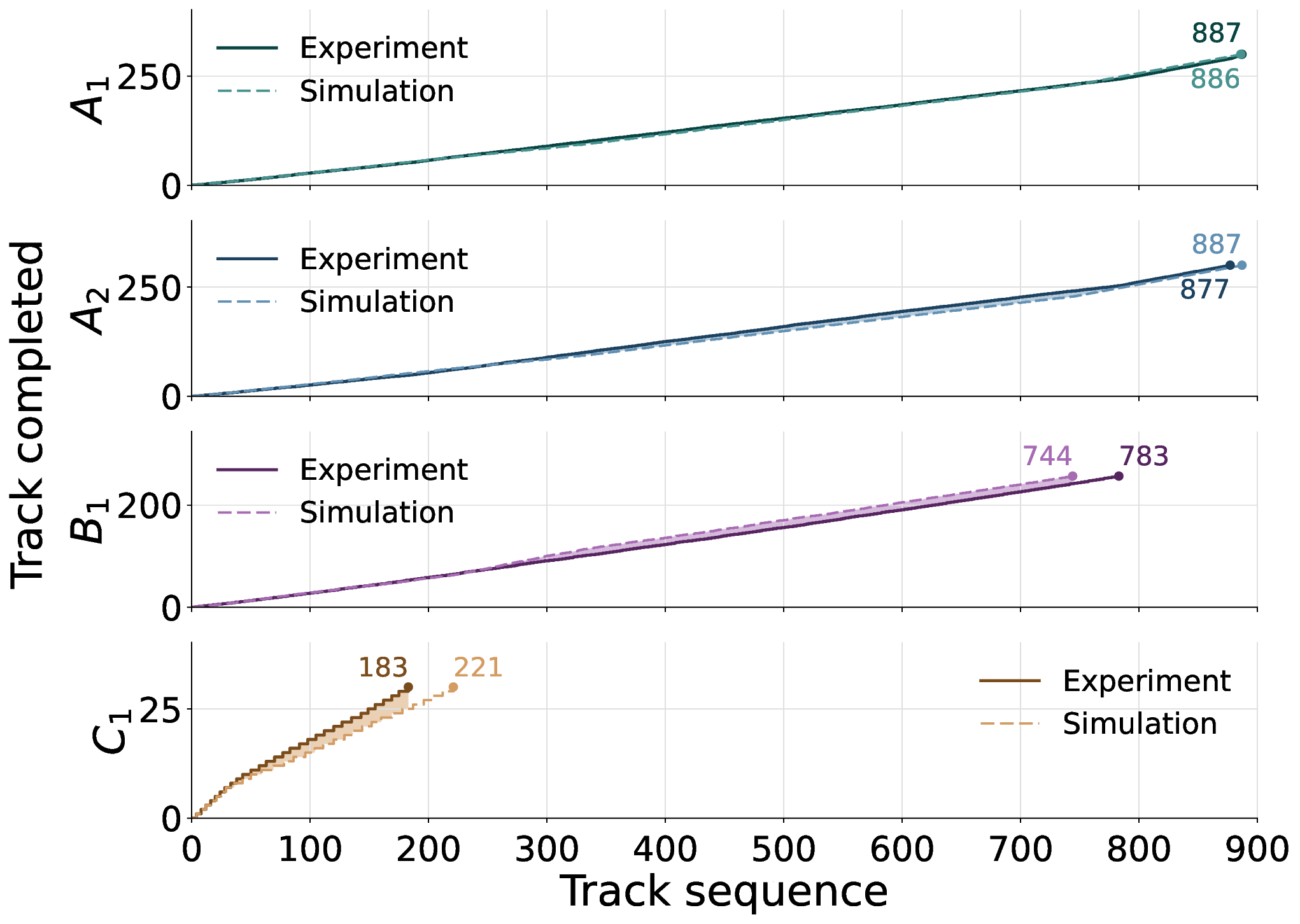}
        \caption{Cumulative track progress.}
        \label{fig:cumulative-track-progress}
    \end{subfigure}
    \hfill
    \begin{subfigure}[b]{0.49\textwidth}
        \centering
        \includegraphics[width=\linewidth]
            {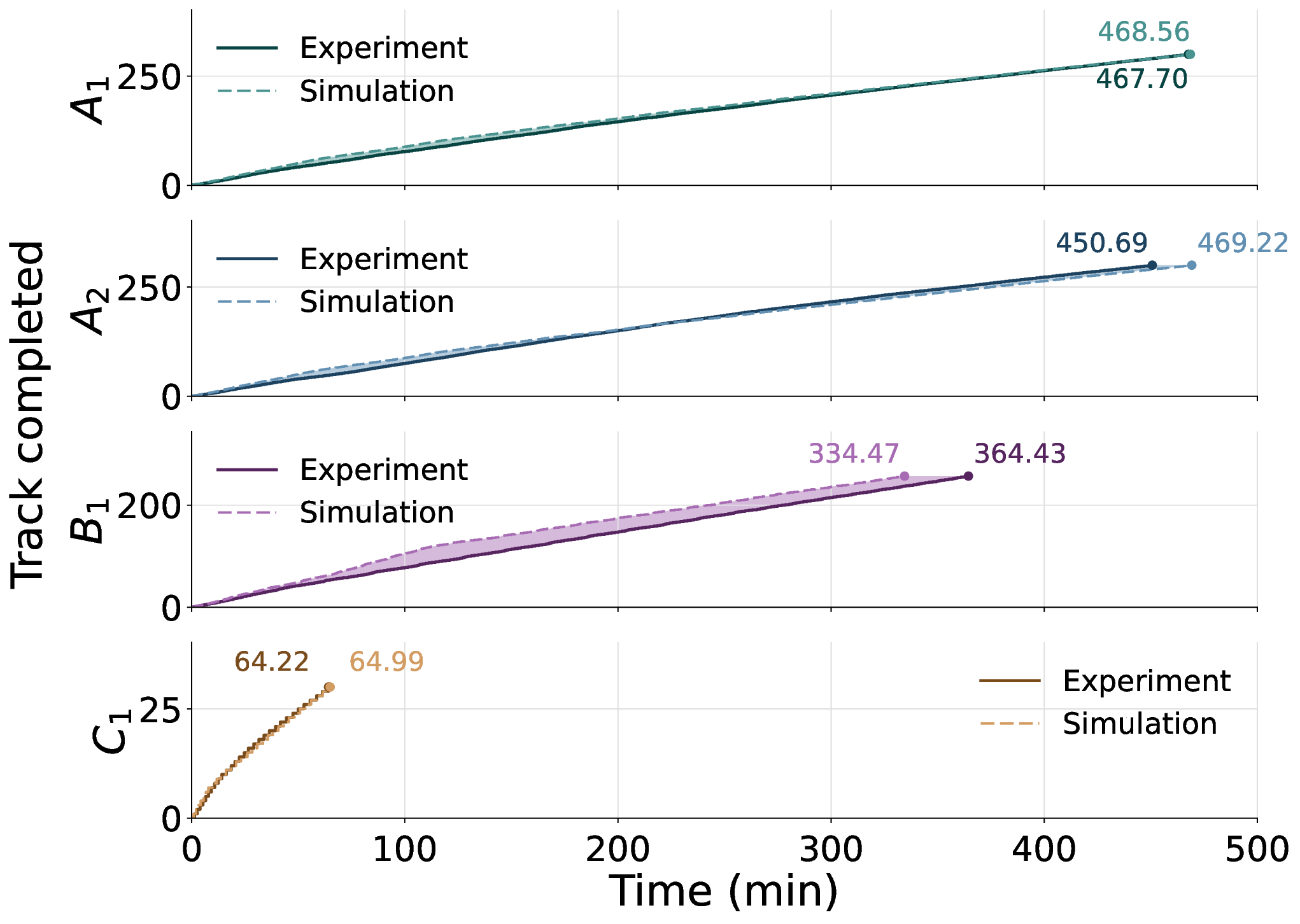}
        \caption{Cumulative track completion time.}
        \label{fig:cumulative-track-complete-time}
    \end{subfigure}

    \par\medskip

    \begin{subfigure}[b]{0.49\textwidth}
        \centering
        \includegraphics[width=\linewidth]
            {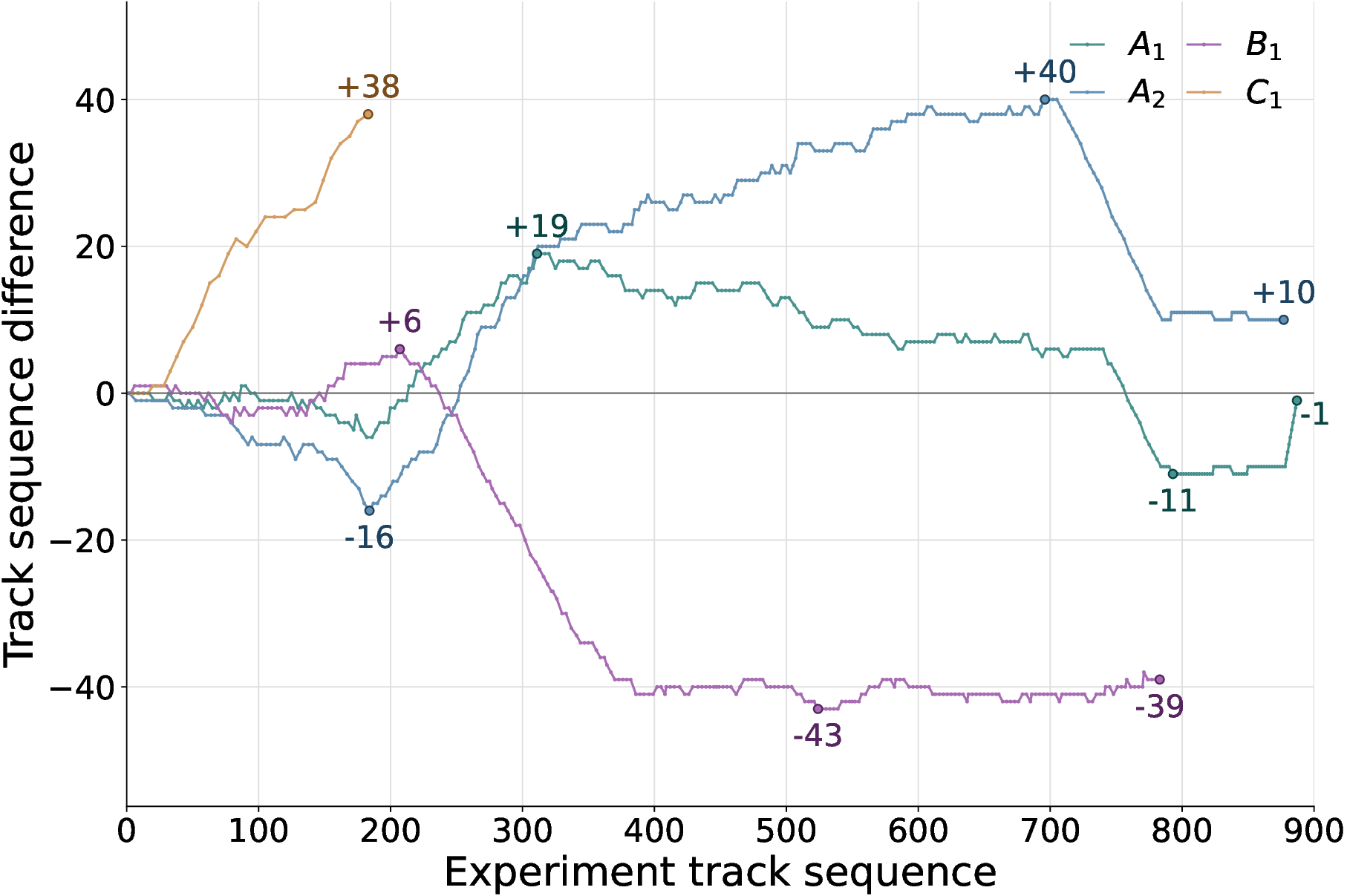}
        \caption{Differences in track sequence (simulation $-$ experiment).}
        \label{fig:track-sequence-difference}
    \end{subfigure}
    \hfill
    \begin{subfigure}[b]{0.49\textwidth}
        \centering
        \includegraphics[width=\linewidth]
            {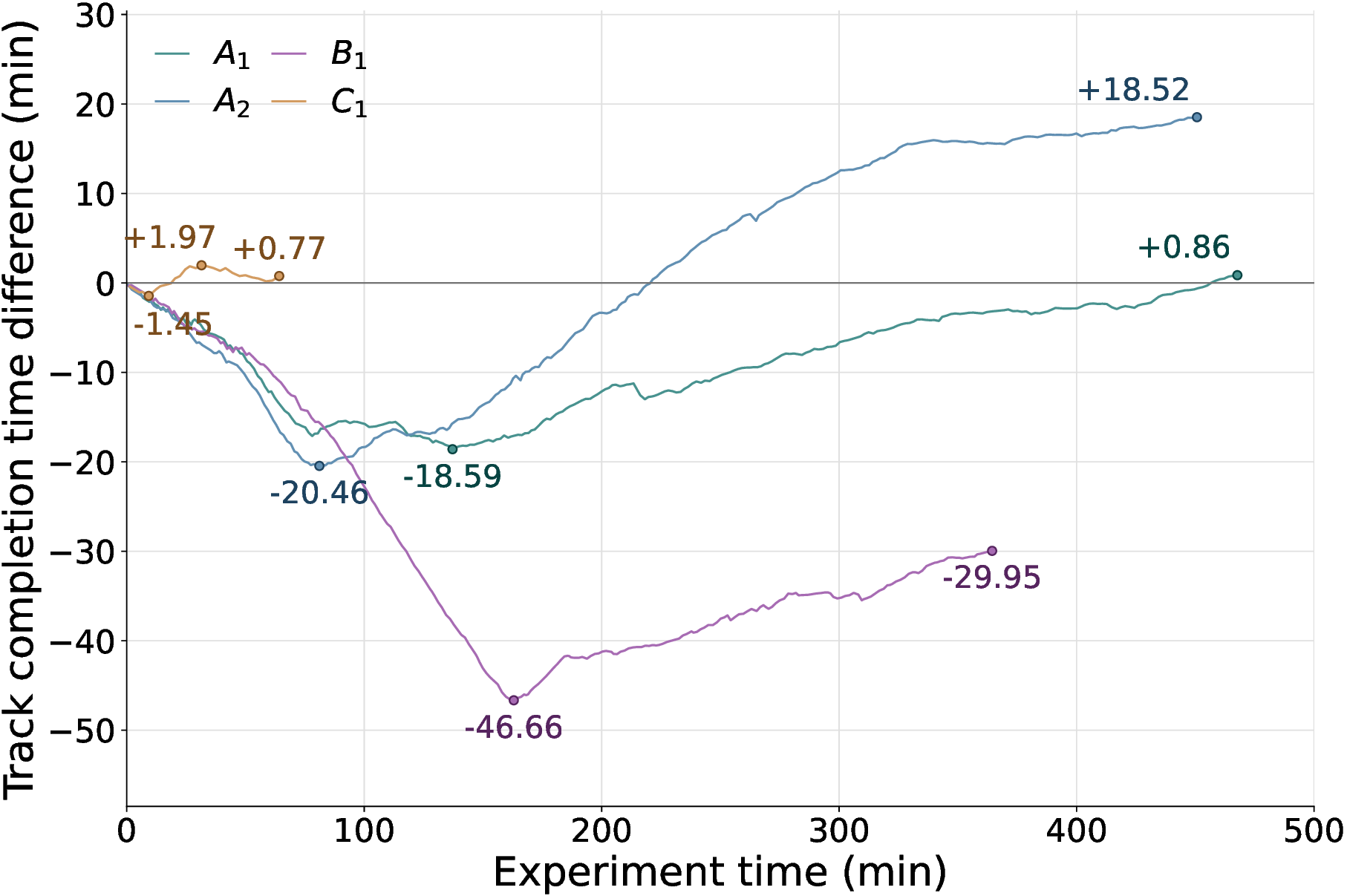}
        \caption{Differences in track completion time (simulation $-$ experiment).}
        \label{fig:track-completion-time}
    \end{subfigure}

    \caption{Comparison of track sequences and completion time between online and offline scheduling.}
    \label{fig:track-sequence-progress}
\end{figure}

Within each job, the online scheduler updates the track queue, selects eligible tracks, and coordinates robot execution using in-situ thermal feedback. Figure~\ref{fig:track-sequence-progress} compares the simulated and experimental execution histories in terms of both track sequence and elapsed time. Although the cumulative progress curves show broadly similar trends, differences emerge in the ordering and timing of individual tracks. Defining the sequence difference as the simulated position minus the experimental position, $A_1$ exhibits the closest agreement, with deviations ranging from $-11$ to $+19$ and a final difference of $-1$. For $A_2$, deviations range from $-16$ to $+40$, narrowing to $+10$ at completion. In contrast, $C_1$ is selected progressively earlier in the experiment, reaching a final difference of $+38$, whereas $B_1$ exhibits differences between $-43$ and $+6$ and ends at $-39$. The completion-time differences provide a complementary view of these scheduling deviations. Using the same simulation-minus-experiment convention, $A_1$ and $A_2$ initially complete corresponding tracks earlier in simulation, with differences reaching $-18.59$ and $-20.46$~min, respectively. These differences subsequently recover, ending at $+0.86$~min for $A_1$ and $+18.52$~min for $A_2$. For $B_1$, the simulated completion times remain earlier throughout most of fabrication, with the difference reaching $-46.66$~min before narrowing to $-29.95$~min at completion. By comparison, the completion-time difference for $C_1$ remains within $-1.45$ to $+1.97$~min and narrows to $+0.77$~min at completion, despite its substantial final sequence difference. An additional robustness test is conducted by perturbing $Q_{\text{in}}$ and $Q_{\text{out}}$ in Equation~\eqref{eq: buildingplatform_q} by $\pm20\%$. Compared with the unperturbed model, the perturbed model shifted eligible-track selections by at most two positions in the deposition sequence, while track completion times differed by no more than 0.70 min. These limited deviations suggest that the tested heat-flow perturbations have only a minor effect on the agreement between offline predictions and online execution. These results substantiate the distinction established earlier between the roles of the offline and online schedulers. Despite differences in track ordering and completion times, the close agreement in overall job duration supports the offline scheduler’s ability to evaluate candidate batches and optimize order batching. The local execution deviations, in turn, are consistent with the online scheduler adapting track selection to measured thermal conditions. The comparison thus supports the proposed separation between predicting aggregate production performance and adapting execution during fabrication.

\section{Discussion}\label{sec:discussion}
The proposed framework extends thermal-aware planning from single-part fabrication to coordinated multi-part production and closed-loop scheduling. Montevecchi et al. \cite{montevecchi2018idle} used finite element simulations to calculate layer-specific idle times that maintain a prescribed interpass temperature. Sideris et al. \cite{sideris2025scalable} combined a ROM focused on the top surface with BT and Monte Carlo tree search to optimize deposition sequences for temperature uniformity. These approaches demonstrate the value of thermal prediction for planning single-part fabrication, but neither explicitly addresses thermal interactions among parts on a shared build platform or incorporates measurement-driven decision revisions during fabrication. The present framework brings these considerations together through offline part grouping and online track selection based on measured temperatures. 

The results highlight the complementary roles of predictive planning and reactive control in thermal-aware WAAM production. Although the simulated and experimentally executed track sequences differ substantially, their total production times remain closely aligned. This suggests that agreement in every track-level decision is not a prerequisite for effective job-level planning. Within the proposed DT framework, the offline scheduler identifies suitable part groupings using predicted job durations, while the online scheduler selects deposition tracks according to measured thermal conditions. The framework therefore uses prediction to guide production planning and feedback to accommodate deviations during execution. This division of responsibilities allows both schedulers to contribute to the shared objective of minimizing order completion time.

This division of responsibilities also provides a practical basis for assessing the thermal model. Linearizing surface radiation losses and assuming constant thermal properties introduce approximation errors, but their significance for production planning depends primarily on their impact on scheduling decisions rather than on detailed thermal predictions. In the present application, heat transfer through the part–substrate interface and thermal interactions through the shared build platform play important roles in cooling, potentially limiting the influence of these approximations on predicted job durations. Geometric deviations between the designed and printed parts introduce an additional source of discrepancy. As shown in Table~\ref{tab:single_multi_part_geometry}, part B was approximately 30\% taller than designed (84.0 mm versus 64.4 mm), whereas part C was approximately 24–30\% shorter (19.5–21.3 mm versus 28 mm). The FE model uses the design geometry with a layer height of 2.8 mm. These deviations alter the heat-transfer path to the substrate and may introduce discrepancies in the thermal mass represented by the model, making geometry mismatch a plausible contributor to the larger prediction errors observed for part C. Experimental calibration of the heat-loss parameters, including $R_w$ and $H_{\text{env}}$, partially compensates for the effects of model approximations on cooling intervals and job durations, potentially absorbing some of the geometric discrepancies as well. Accordingly, the calibrated values of $R_w$ and $H_{\text{env}}$ should be interpreted as effective parameters for the investigated setup, incorporating the influence of both physical heat transfer and unresolved model discrepancies. The observed agreement between predicted and measured job durations supports the model’s suitability for this purpose. At the same time, the simplifying assumptions enable the FOM to be expressed in LTI form and reduced using BT, providing the computational efficiency required for candidate-job evaluation.

The larger simulation errors consistently observed for honeycomb part $C$ further suggest that the effects of these simplifications may depend on part geometry and deposition characteristics. The deposition tracks of part $C$ reach 150~$\mathrm{mm}$, compared with a maximum of approximately 50~$\mathrm{mm}$ for parts $A$ and $B$. These longer tracks may increase the influence of accumulated thermal history, while the thin-walled geometry may increase sensitivity to approximations in surface heat losses, including linearized radiation. Part $C$ also exhibits distinct thermal behavior when produced alongside other parts. Its large substrate-contact footprint, thin walls, and relatively short fabrication time may allow substantial additional cooling after its deposition is complete, particularly in jobs where the remaining parts require much longer to finish. Consequently, its thermal response depends on the composition and duration of the job in which it is included. Although the simulation captures this cooling effect, more detailed physical modeling may be needed to predict its magnitude accurately for such geometries. Together, these effects offer a plausible explanation for the larger discrepancies between simulated and measured results and suggest that geometry-specific simulation and validation criteria may be required to improve offline prediction accuracy. The platform heat-flow sensitivity analysis in Section~\ref{Online scheduler performance} provides further insight into these discrepancies. Perturbing $Q_{\text{in}}$ and $Q_{\text{out}}$ by $\pm20\%$ results in only minor deviations in the simulated deposition sequence and track completion times, with maximum differences of two track positions and 0.7 min, respectively. These changes are substantially smaller than the experimental deviations of up to 43 positions and 47 min. These findings suggest that the tested perturbations in platform heat flow alone cannot fully explain the observed track-level discrepancies. Uncertainties in thermal-camera measurements may also contribute, particularly differences between the actual surface emissivity and the camera’s emissivity setting. Furthermore, the camera’s oblique viewing angle may cause ROIs intended to capture the top surfaces to partially include the underlying sidewalls, introducing additional uncertainty into the temperature measurements used for track-selection decisions. Despite these track-level discrepancies, the relevant requirement for production planning remains sufficient accuracy in candidate-job durations, which serve as cost coefficients for grouping decisions.

The demonstrated productivity gains must also be considered alongside part quality. Quality assessment in this study is limited to basic geometric measurements, leaving the effects of interpass temperature thresholds and scheduling decisions on geometric accuracy and microstructure insufficiently understood. A more comprehensive evaluation would establish whether the observed time savings can be achieved while maintaining the required quality. It would also provide a basis for selecting temperature thresholds and scheduling parameters that balance productivity with quality requirements, strengthening the framework’s applicability to production.

Beyond the deposition and cooling times evaluated here, multi-part batching offers an additional operational benefit through fewer setup and changeover operations. For the 12-part order investigated here, individual fabrication requires 12 job setups, whereas full-capacity grouping requires only three. Each changeover involves removing the preceding substrates, installing new substrates, defining the thermal-imaging RoIs, and updating the corresponding pixel coordinates in the online scheduler. These activities contribute to the elapsed time required to complete an order. Their exclusion means that the reported time savings do not capture the full operational benefit of batching. Accounting for these operations would further increase the productivity advantage of full-capacity multi-part fabrication over individual fabrication in the investigated workflow.

A further opportunity concerns the interaction between part placement and scheduling. Inter-part spacing can affect thermal eligibility by changing heat transfer through the shared build platform. Its influence is neglected in this study because the experiments use a compact build area and approximately consistent spacing across jobs. For larger platforms accommodating more parts, however, spatial arrangement may become an important planning variable. Greater separation may reduce thermal interactions and local platform temperatures, potentially shortening the cooling intervals required before deposition can resume. These gains must be balanced against the additional robot travel time between parts. Jointly optimizing part placement, batching, and deposition scheduling could explicitly balance thermal interactions against robot travel time while accounting for platform dimensions, the number and geometry of parts, and temperature evolution. Extending the predictive-reactive framework in this direction would support its application to a broader range of practical WAAM production settings.

\section{Conclusion}
\label{sec:concl}
This study presents a predictive–reactive DT framework that connects process-level thermal modeling with system-level production planning and adaptive execution for multi-part WAAM. By interleaving deposition across parts, it converts cooling intervals into productive manufacturing time while respecting thermal constraints. Real-time multi-sensor monitoring and reactive track scheduling support the execution of the selected jobs. Experimental validation using a high-mix production order comprising 12 parts across three geometries provides evidence relevant to all three research questions.

Regarding RQ1 (Prediction): The multi-part thermal model predicts all three out-of-sample jobs with relative errors below $10\%$. The ROM reproduces FOM predictions to within 0.5 min while reducing computation time by approximately 60\%. Monte Carlo analysis further suggests that the ROM-based planning decisions are relatively robust under the assumed prediction-error model, with the selected partition remaining optimal in 52\% of scenarios and yielding a mean regret of 11 min.

Regarding RQ2 (Planning): The offline scheduler reduces total order completion time by 55\% compared with individual part fabrication. While non-optimized batching captures 87--93\% of the achievable time savings, optimized job formation further reduces completion time by 8--14\% relative to these batching strategies. At a four-part capacity, machine utilization and thermal duty cycle are more than doubled. Increasing capacity continues to improve utilization, but much of the benefit is already realized at moderate capacities, even though utilization has not yet saturated at six parts.

Regarding RQ3 (Execution): Experimental order completion time agrees with the simulation to within 2\%, despite feedback-driven differences in track-level decisions. For the demo job, the maximum differences in track sequence position, track completion time, and individual part completion time are 43 positions, 47 min, and 30 min, respectively. These results demonstrate the online scheduler's ability to adapt fabrication decisions to measured thermal conditions while maintaining overall production times close to offline predictions. They also highlight the complementary roles of predictive planning and feedback-driven execution.

Together, these findings demonstrate how the proposed DT links thermal constraints to production planning and execution through efficient prediction and feedback-driven scheduling. It enables effective part grouping and predictable order completion while adapting fabrication decisions to measured thermal conditions. Beyond WAAM, this predictive--reactive architecture offers a foundation for manufacturing DTs that integrate process physics with production-level planning and control. Future work could extend the framework to multi-torch WAAM cells, enabling simultaneous deposition and multi-material fabrication through coordinated torch operation, job formation, and scheduling. Integrating measured thermal feedback into model-based online re-planning could further extend this adaptability by enabling dynamic revisions of production plans during fabrication. Finally, investigating how interleaved deposition affects microstructure and resulting material properties would help assess whether the demonstrated productivity gains can be achieved while maintaining part quality.
\section*{Acknowledgments}
The authors gratefully acknowledge Christian Schürch for his valuable technical assistance in the experimental campaign.

\appendix

\counterwithin{figure}{section}
\counterwithin{table}{section}

\renewcommand{\thefigure}{\Alph{section}.\arabic{figure}}
\renewcommand{\thetable}{\Alph{section}.\arabic{table}}

 \section{FOM layer evolution and calibration}\label{FOM calibration}

For each layer, the part geometry is truncated at the current layer height and discretized with an adaptive mesh. The initial temperature field is then constructed separately for the previously deposited region and the newly added top layer. Within the previously deposited region, the temperature is transferred from the preceding layer-domain mesh by locating the tetrahedral element containing each node of the new mesh and evaluating the temperature at that node using the element’s shape functions. Nodes in the newly added top layer are initialized to the mean temperature of the preceding domain’s top surface. This procedure preserves the accumulated thermal history across successive layer domains while providing a consistent initial temperature for the new layer.

\begin{figure}[htbp]
  \centering
  \begin{subfigure}[b]{0.49\textwidth}
    \centering
    \includegraphics[width=\linewidth]{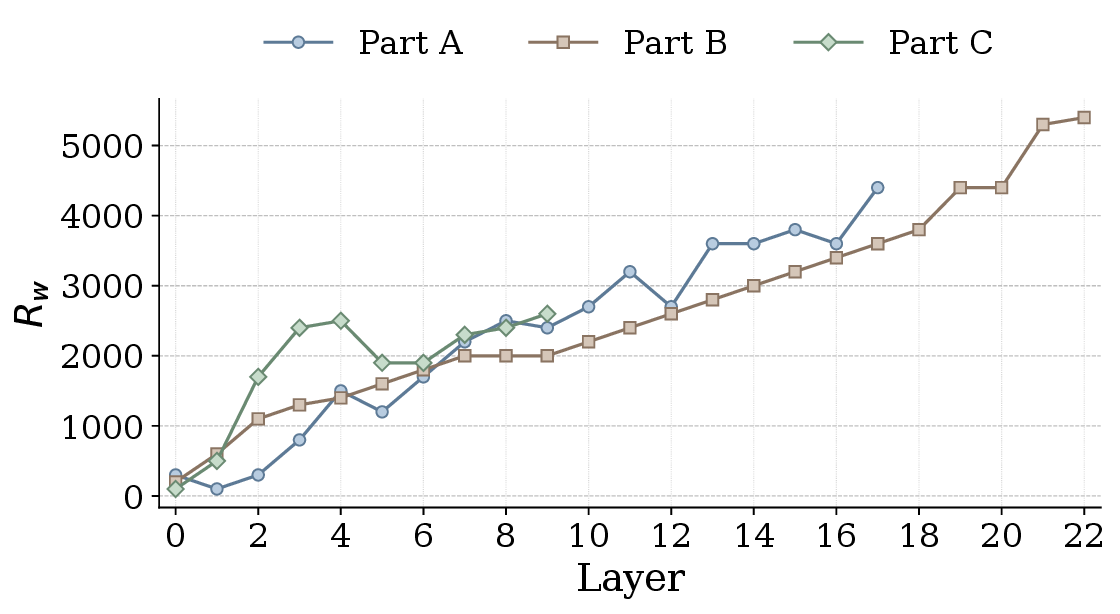}
    \caption{Calibrated effective bottom-surface thermal resistance $R_w$.}
    \label{fig:calibration_rw}
  \end{subfigure}
  \hfill
  \begin{subfigure}[b]{0.49\textwidth}
    \centering
    \includegraphics[width=\linewidth]{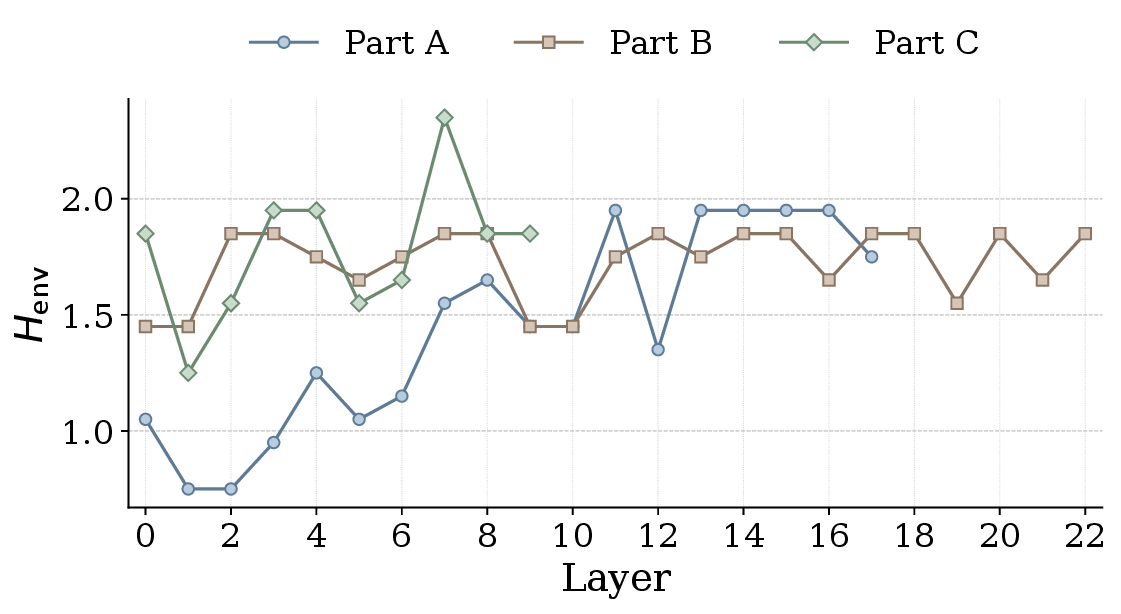}
    \caption{Calibrated effective environmental thermal conductance $H_{\text{env}}$.}
    \label{fig:calibration_henv}
  \end{subfigure}
  \caption{Bottom surface heat loss parameter calibration}
  \label{fig:calibration}
\end{figure}

Two parameters are calibrated: the effective bottom-surface thermal resistance $R_w$ in Equation~\eqref{eq:heat_loss} and the effective environmental thermal conductance $H_{\text{env}}$ in Equation~\eqref{eq:Q_out}. The effective thermal capacitance $C_{\mathrm{eff}}$ in Equation~\eqref{eq: buildingplatform_q} is fixed at $10\,\mathrm{J/K}$ for all parts and simulations. This value is treated as an effective model parameter, and its influence on the predicted thermal response is partially compensated by adjustments to $R_w$ and $H_{\mathrm{env}}$. The calibrated values of these two parameters are conditional on the prescribed $C_{\mathrm{eff}}$ and should not be interpreted as uniquely identified physical properties. For each layer, these parameters are jointly identified through a grid search with increments of $\Delta R_w=200~\text{mm}^2\text{K/W}$ and $\Delta H_{\text{env}}=0.1~\text{W/K}$. The calibration targets track-wise cooling times in each layer, which directly determine deposition eligibility and thus influence production duration. Specifically, for a layer containing $n$ tracks, let $\mathbf{t}^{\mathrm{sim}}=[t^{\mathrm{sim}}_1,\ldots,t^{\mathrm{sim}}_n]^T$ and $\mathbf{t}^{\mathrm{meas}}=[t^{\mathrm{meas}}_1,\ldots,t^{\mathrm{meas}}_n]^T$ denote the simulated cooling times and the corresponding measurements from the single-part fabrication experiment, respectively. The selected parameter pair minimizes the Euclidean distance between these vectors:
\begin{equation}
    (R_w^*,H_{\text{env}}^*)
    =\underset{(R_w,H_{\text{env}})\in\mathcal{G}}{\arg\min}
    \left[
    \sum_{i=1}^{n}
    \left(t_i^{\mathrm{sim}}(R_w,H_{\text{env}})
    -t_i^{\mathrm{meas}}\right)^2
    \right]^{1/2},
\end{equation}
where $\mathcal{G}$ denotes the grid of candidate parameter pairs. The calibrated values of both parameters for each layer of each part are shown in Figure~\ref{fig:calibration}. Future work could develop physically motivated relationships describing how these parameters evolve with increasing layer number, enabling their estimation as the build progresses and reducing reliance on empirical calibration.

\section{Definitions of FEM system matrices}\label{Definitions of FEM system matrices}

The FEM system matrices used in Equation \eqref{eq:femgovern} are listed in Table \ref{tab:FOM_parameters}.

\begin{table}[htbp]
    \centering
    \caption{FEM matrix dimensions and definitions.}
    \label{tab:FOM_parameters}
    \begin{tabular}{lcc}
        \toprule
        Symbol & Size & Definition ($i,j=1,\cdots,n_d$)  \\
        \midrule
        $A$                 & $\mathds{R}^{n_d\times n_d}$     & $K+\frac{1}{\Delta t}M+ Q_c$   \\
        $K$                 & $\mathds{R}^{n_d\times n_d}$     & $K_{ij}=\int_{ \Omega} \kappa  \nabla \phi_i\cdot \nabla \phi_j\mathrm{d}x$   \\
         $M$                 & $\mathds{R}^{n_d\times n_d}$     & $M_{ij}=\int_{ \Omega} \rho c \phi_i\phi_j\mathrm{d}x$   \\
        $Q_c$                    & $\mathds{R}^{n_d\times n_d}$   & $Q_{c_{ij}}=\int_{ \Gamma_t \cup \Gamma_s} (h+4\sigma_s\varepsilon u_a^3)\phi_i \phi_j\mathrm{d}s+\int_{ \Gamma_b} \frac{1}{R_w}\phi_i \phi_j\mathrm{d}s$                \\
         $l(t_n)$                  & $\mathds{R}^{n_d}$          & $l_i(t_n)=\int_{ \Omega} q(x,t) \phi_i\mathrm{d}x$           \\
        $a(t_n)$                 & $\mathds{R}^{n_d}$          & $a_i(t_n)=\int_{ \Gamma_t \cup \Gamma_s} (h u_a +4\sigma_s\varepsilon u_a^4) \phi_i\mathrm{d}s + \int_{ \Gamma_b} \frac{1}{R_w}u_{b}(t_n)\phi_i \mathrm{d}s$           \\

        \bottomrule
    \end{tabular}
\end{table}

\section*{Data Availability}
The processed data supporting the findings of this study are included in the paper. The raw data will be available upon reasonable request.

\section*{Declaration of Generative AI and AI-assisted technologies in the manuscript preparation process}

During the preparation of this manuscript, the authors used ChatGPT to improve readability and language quality. The authors subsequently reviewed and edited the content as needed and take full responsibility for the content of the publication.

\clearpage
\bibliography{Bibliothek}

\clearpage
\setcounter{page}{1}
\section*{Supplementary Material}

\setcounter{section}{0}
\renewcommand{\thesection}{S\arabic{section}}

\counterwithin{figure}{section}
\counterwithin{table}{section}

\renewcommand{\thefigure}{\thesection.\arabic{figure}}
\renewcommand{\thetable}{\thesection.\arabic{table}}

\section{\textit{Vulcan} system architecture}\label{Vulcan system architecture}

 Built around a Python domain-specific language (DSL) and a modular digital--physical architecture, \textit{Vulcan} decouples high-level process orchestration ($10\text{--}100\text{ Hz}$) from low-level hardware drivers. These components exchange typed, Pydantic-serialized messages through a Zenoh-based communication bus, \texttt{VulcanBus}. The platform interfaces with the ABB IRC5 controller (RobotWare 6.x) over $1\text{ Gbps}$ Ethernet using two raw TCP/IP sockets: one transmits binary-framed motion and welding commands to a RAPID server task, while the other returns execution states and joint telemetry. Welding is coordinated through the IRC5 controller, which operates the Fronius TPS 500i power source over its industrial fieldbus interface. In response to commands from \textit{Vulcan}, the RAPID task executes native ABB ArcWare instructions, including \texttt{ArcLStart}, \texttt{ArcL}, and \texttt{ArcLEnd}, to coordinate arc ignition and extinction, gas pre- and post-flow, wire feeding, and cold metal transfer (CMT) job selection. Across the $1\text{ Gbps}$ LAN, \texttt{VulcanBus} achieves round-trip latencies of a few milliseconds for control and state messages and approximately $2\text{ ms}$ for thermal image frames. A $50\text{ Hz}$ safety heartbeat monitors connectivity, while a $500\text{ ms}$ controller trajectory lookahead buffer supports continuous motion execution. 

\begin{figure}[htbp]
    \centering
    \includegraphics[
        width=\textwidth,
        height=0.85\textheight,
        keepaspectratio
    ]{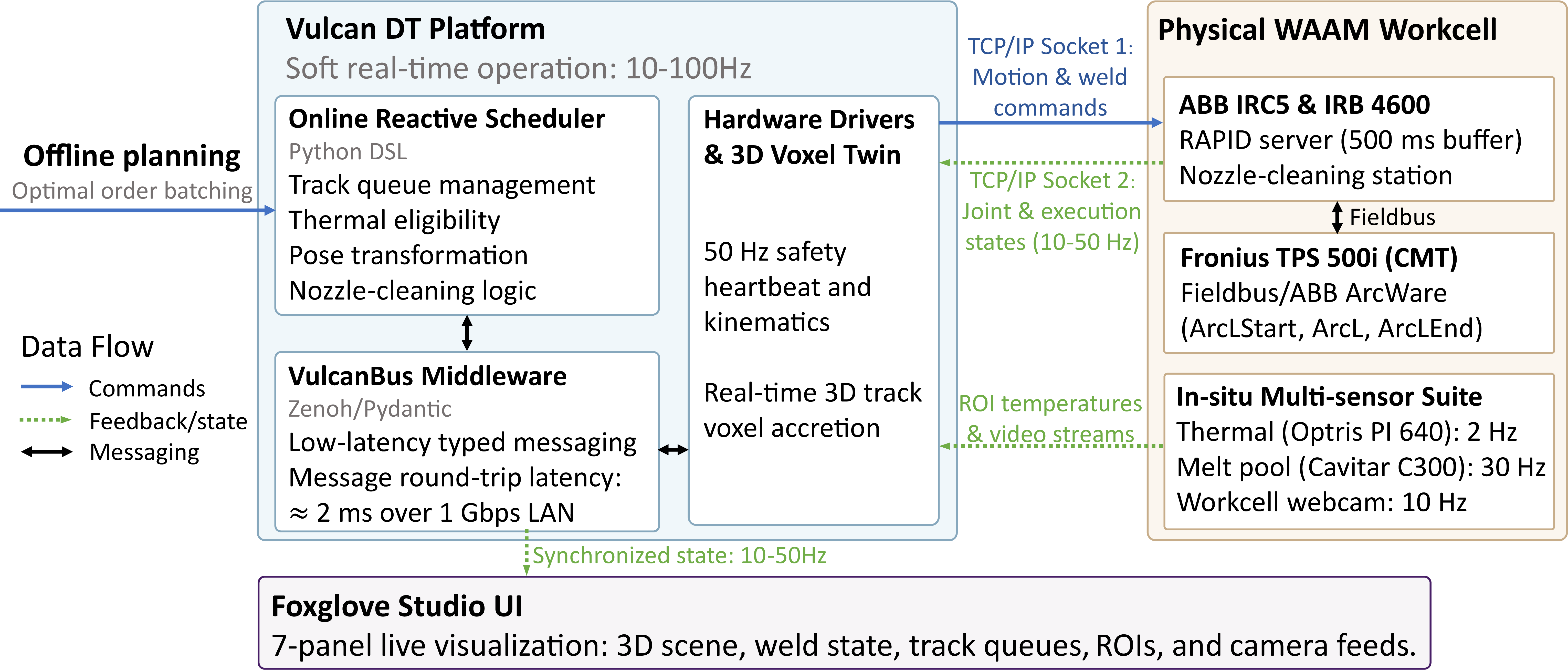}
    \caption{Vulcan system architecture diagram.}
    \label{fig:vulcan_diagram}
\end{figure}

 The Foxglove Studio dashboard integrates these control and communication capabilities with complementary sensing and visualization streams. Top-surface temperature frames from the Optris PI 640 thermal camera are supplied at $2\text{ Hz}$ to assess track eligibility and update the scheduling queue. Melt-pool imagery from the Cavitar C300 welding camera is streamed at $30\text{ Hz}$ via GigE Vision, and a USB webcam provides an overview of the cell at $10\text{ Hz}$. Robot joint states, binary welding status, and the evolving 3D voxel representation of the build are published at $10\text{--}50\text{ Hz}$. The system architecture of \textit{Vulcan} is illustrated in Figure~\ref{fig:vulcan_diagram}.

The Foxglove Studio dashboard comprises seven complementary panels: (1) an interactive 3D workcell view displaying robot and torch motion, track-by-track part buildup, and the nozzle-cleaning station; (2) a live webcam providing an overview of the physical workcell; (3) a welding-camera view showing the melt pool and deposition process; (4) a thermal-camera view displaying temperature distributions and part regions of interest (ROIs), with the selected ROI outlined in green and the others in red; (5) a welding-state time series distinguishing welding (1) from non-welding (0) intervals; (6) a print-status panel indicating the selected part, layer, track, process state, and deposition progress; and (7) a track-queue panel displaying the idle, cooling, and backlog queues, together with track identifiers and ROI temperature statistics (minimum, maximum, and mean). Together, these panels make the connection between sensing, decision-making, and execution explicit: thermal measurements determine which tracks are eligible for deposition, queue updates reveal the scheduler's response, and the camera views and 3D scene show the corresponding physical progress. \textit{Vulcan} thus provides a coherent interface for monitoring how measured thermal conditions shape the deposition sequence throughout the build.

 \section{Schedule plots for optimal jobs}\label{Schedule plots for optimal jobs}

\begin{figure}[htbp]
    \centering
    \includegraphics[
        width=\textwidth,
        height=\textheight,
        keepaspectratio
    ]{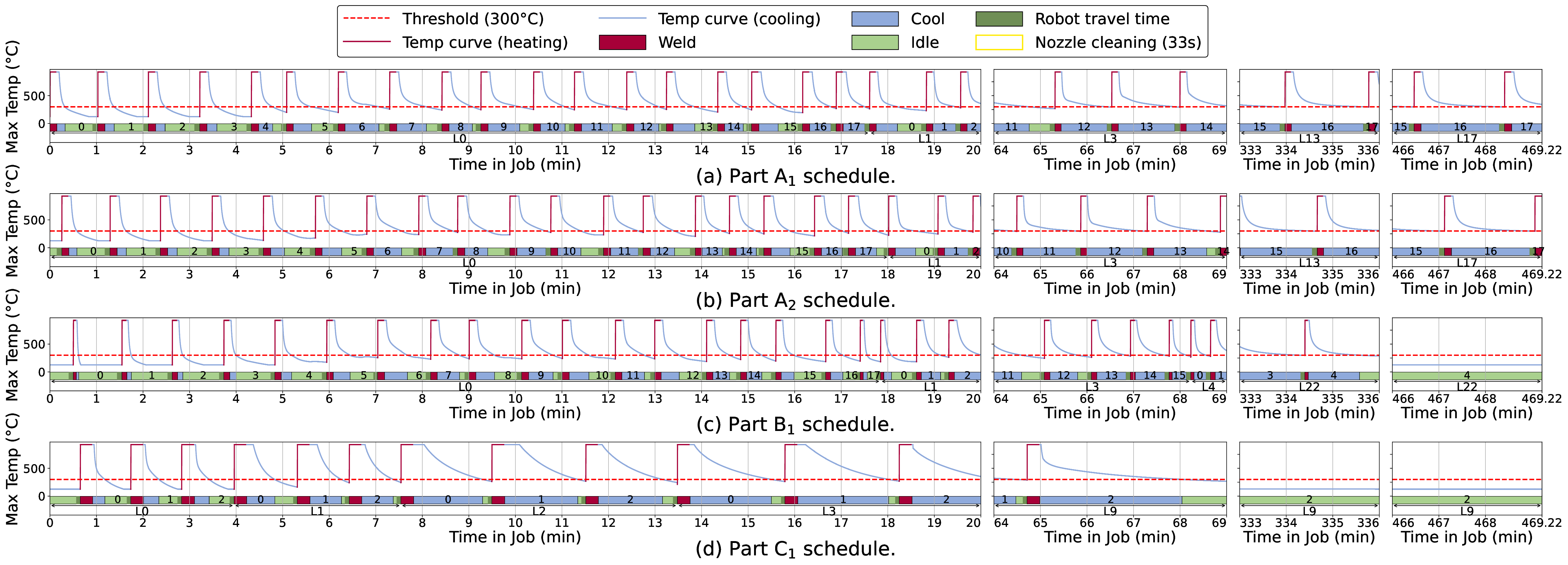}
    \caption{Demo job schedule simulation: initial 20 min and part completions.}
    \label{fig:overal_demo_simulation}
\end{figure}

\begin{figure}[H]
    \centering
    \includegraphics[
        width=\textwidth,
        height=0.75\textheight,
        keepaspectratio
    ]{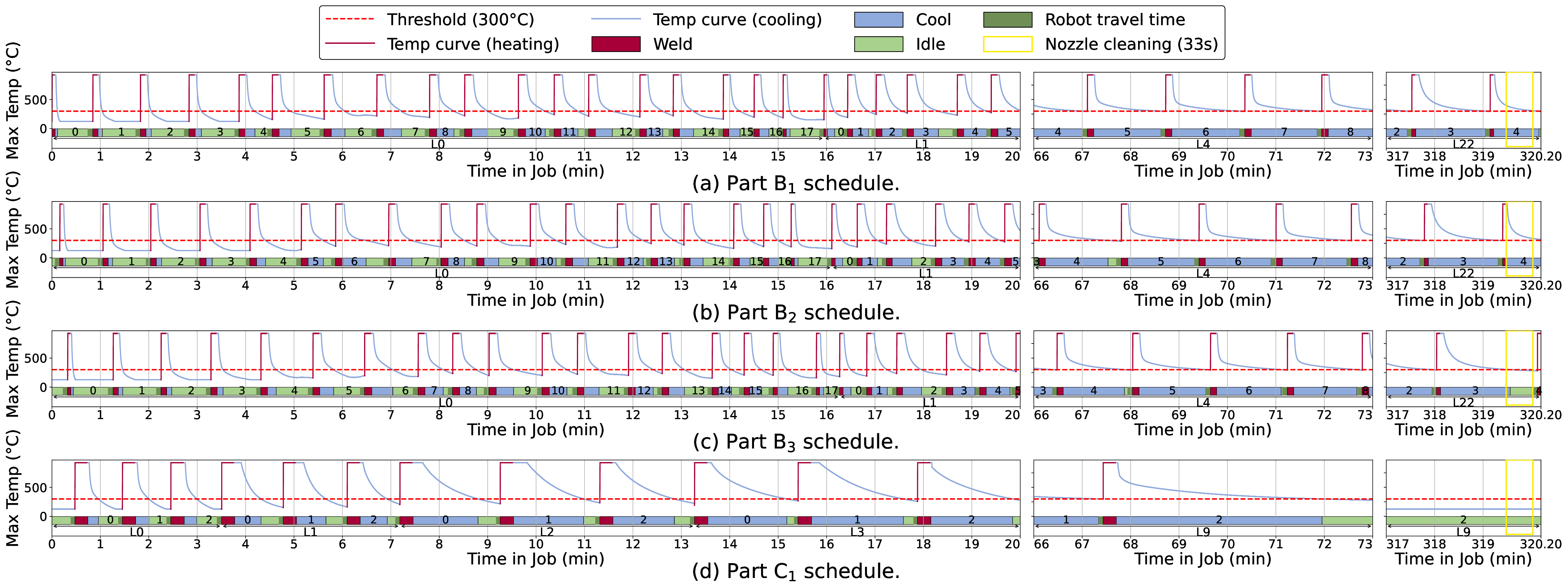}
    \caption{Job $\{B_1,B_2,B_3,C_1\}$ schedule simulation:
    initial 20 min and part completions.}
    \label{fig:overal_demo_simulation_j2}
\end{figure}

\begin{figure}[H]
    \centering
    \includegraphics[
        width=\textwidth,
        height=0.75\textheight,
        keepaspectratio
    ]{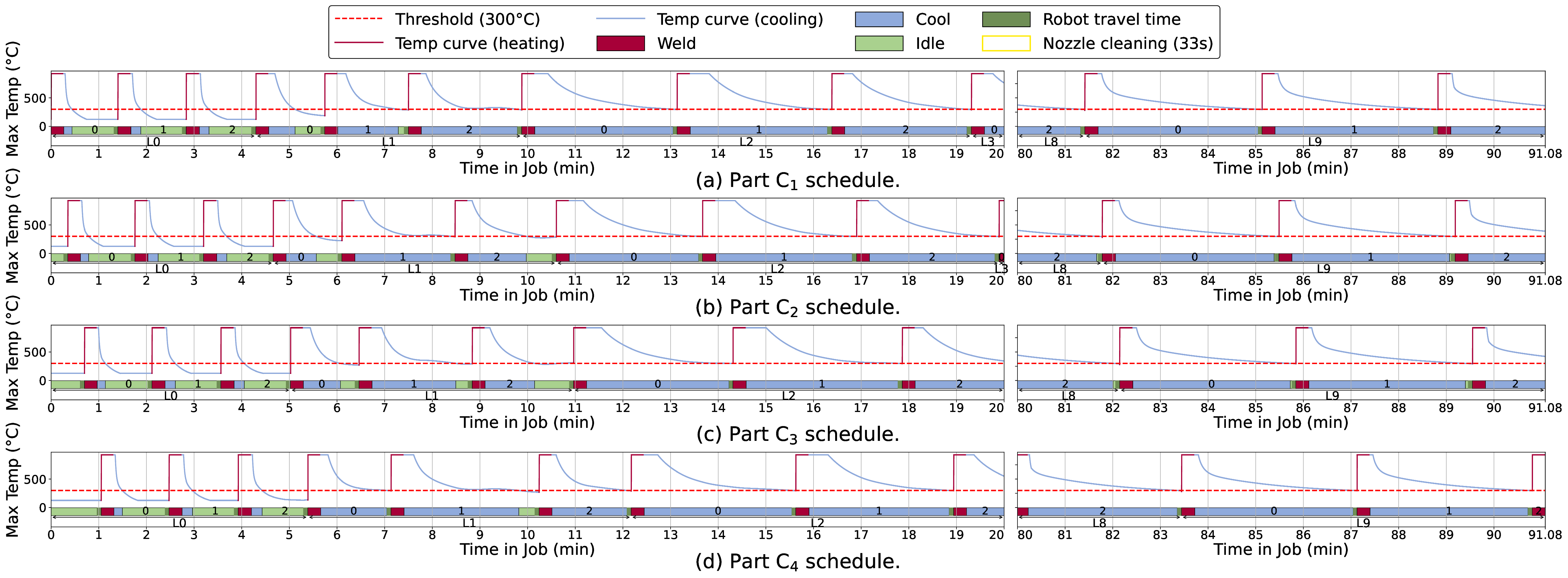}
    \caption{Job $\{C_1,C_2,C_3,C_4\}$ schedule simulation:
    initial 20 min and part completions.}
    \label{fig:overal_demo_simulation_j3}
\end{figure}

\begin{figure}[htbp]
    \centering
    \includegraphics[
        width=0.65\textwidth,
        height=\textheight,
        keepaspectratio
    ]{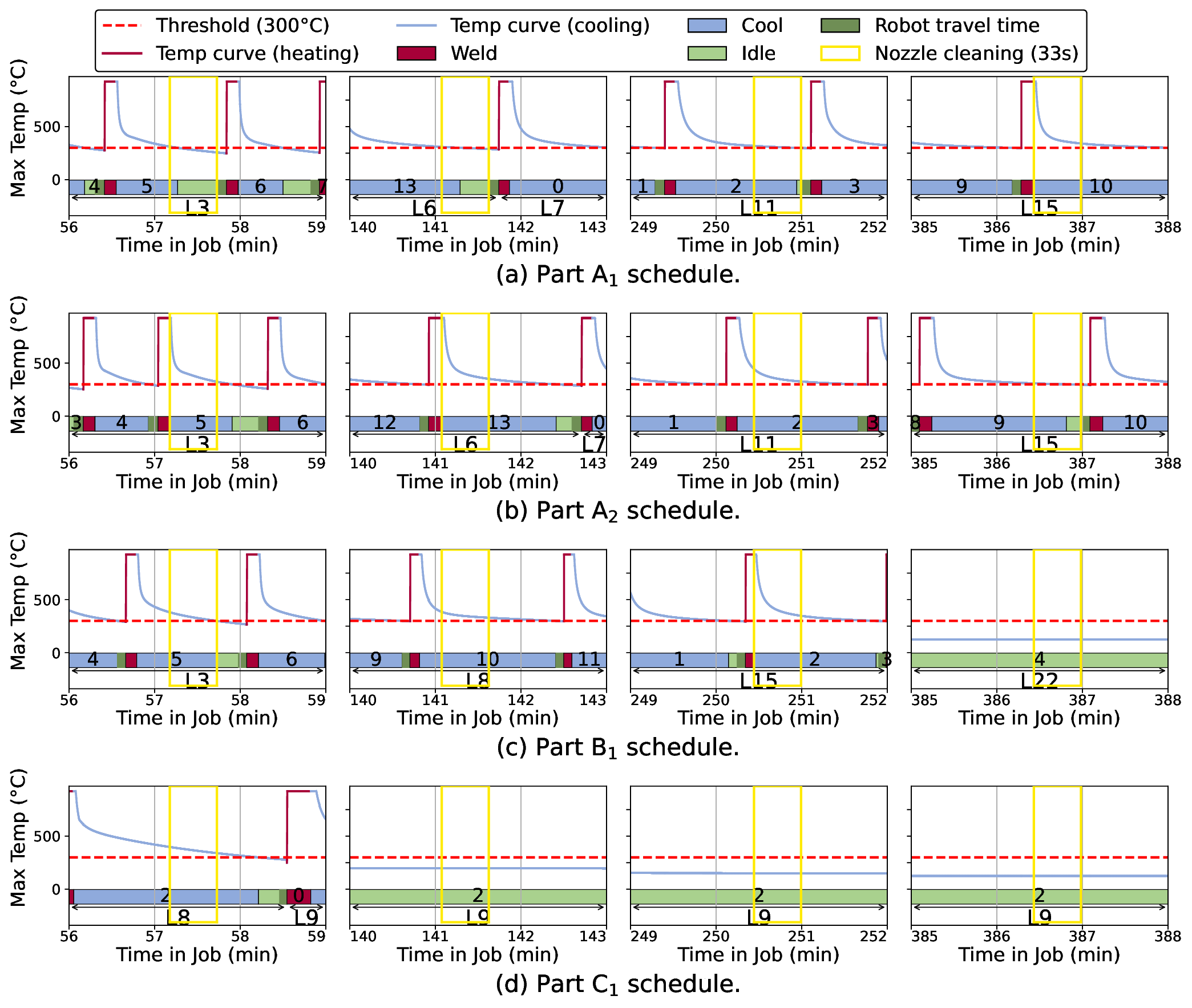}
    \caption{Demo job schedule simulation: four nozzle-cleaning interruptions.}
    \label{fig:demo_simulation_nozzle_cleaning}
\end{figure}

The simulated schedule for the demo job $\{A_1, A_2, B_1, C_1\}$ is illustrated in Figures~\ref{fig:overal_demo_simulation} and ~\ref{fig:demo_simulation_nozzle_cleaning}. Figure~\ref{fig:overal_demo_simulation} presents selected time windows of the simulated schedule, including the first 20 min of the job and the intervals surrounding the completion of individual parts and the entire job. The figure combines a track-level Gantt chart with the simulated maximum top-surface temperature of each part, revealing how thermal evolution and machine operations jointly determine the deposition sequence and job production time. The temperature curves are displayed within the thermal camera’s measurement range of $125$--$925~^\circ\mathrm{C}$. Red curve segments indicate heating during deposition, whereas blue segments indicate subsequent cooling. In the Gantt chart, welding, cooling, and idle states are respectively shown in red, blue, and green. Dark green specifically denotes the robot-travel interval after a part has been selected for its next deposition. This distinction captures an operational constraint: satisfying the temperature threshold does not permit deposition to begin immediately, because the robot must first reach the selected track while all parts continue to cool. Figure~\ref{fig:demo_simulation_nozzle_cleaning} highlights the four nozzle-cleaning interruptions in the demo job using yellow rectangular frames. A 33 s nozzle-cleaning operation is performed after every 200 deposited tracks. During this period, all parts continue to cool, and track selection is suspended regardless of their thermal eligibility. Once cleaning is complete, the scheduler selects the next track, and the robot travels to its starting position before resuming deposition. The simulation thus explicitly accounts for both the mandatory cleaning interruption and the subsequent robot-travel time, while continuously updating the thermal state of each part. By resolving these thermal and operational processes on a common timeline, the simulation accounts for both the productive use of cooling intervals through interleaved deposition and the unavoidable delays associated with robot travel and nozzle cleaning. The simulated schedules for the other two selected jobs, $J_2: \{B_1,B_2,B_3,C_1\}$ and $J_3: \{C_1,C_2,C_3,C_4\}$, are shown in Figures~\ref{fig:overal_demo_simulation_j2} and~\ref{fig:overal_demo_simulation_j3}, respectively.

\end{document}